\pdfoutput=1
\documentclass[11pt,a4paper]{amsart}
\usepackage[T1]{fontenc}
\usepackage[utf8]{inputenc}
\usepackage{lmodern,microtype}
\usepackage[margin=27mm]{geometry}
\usepackage{amsmath,amssymb,mathtools,mathrsfs}
\usepackage{booktabs,tabularx,array}
\usepackage[dvipsnames]{xcolor}

\usepackage[colorlinks=true,linkcolor=blue,citecolor=ForestGreen,urlcolor=cyan,linktoc=page]{hyperref}
\usepackage[capitalise,noabbrev]{cleveref}
\hypersetup{pdftitle={BV-BFV Geometry and Donaldson-Thomas Theory},pdfauthor={Nima Moshayedi},pdfsubject={Derived Lagrangian intersections, BV quantization, and Donaldson-Thomas invariants},pdfkeywords={BV-BFV, Donaldson-Thomas, shifted symplectic geometry, vanishing cycles, Tyurin degenerations, toric degenerations}}
\newtheorem*{theoremA}{Theorem A}
\newtheorem*{theoremB}{Theorem B}
\newtheorem*{theoremC}{Theorem C}
\newtheorem{theorem}{Theorem}[section]
\newtheorem{proposition}[theorem]{Proposition}
\newtheorem{corollary}[theorem]{Corollary}
\newtheorem{lemma}[theorem]{Lemma}
\theoremstyle{definition}
\newtheorem{definition}[theorem]{Definition}
\newtheorem{example}[theorem]{Example}
\newtheorem{conjecture}[theorem]{Conjecture}
\theoremstyle{remark}
\newtheorem{remark}[theorem]{Remark}
\numberwithin{equation}{section}
\newcommand{\C}{\mathbb C}
\newcommand{\Q}{\mathbb Q}
\newcommand{\A}{\mathbb A}
\newcommand{\PP}{\mathbb P}
\newcommand{\cO}{\mathcal O}
\newcommand{\cF}{\mathcal F}

\newcommand{\cP}{\mathcal P}

\newcommand{\bL}{\mathbb L}
\newcommand{\bT}{\mathbb T}
\newcommand{\mM}{\mathfrak M}
\newcommand{\mZ}{\mathfrak Z}
\newcommand{\mB}{\mathfrak B}
\newcommand{\mL}{\mathfrak L}
\newcommand{\Crit}{\operatorname{Crit}}
\newcommand{\dCrit}{\operatorname{dCrit}}
\newcommand{\Perf}{\operatorname{Perf}}
\newcommand{\RHom}{\mathbf R\!\operatorname{Hom}}

\newcommand{\RG}{\mathbf R\Gamma}
\newcommand{\Ext}{\operatorname{Ext}}
\newcommand{\End}{\operatorname{End}}
\newcommand{\Sym}{\operatorname{Sym}}
\newcommand{\tr}{\operatorname{tr}}
\newcommand{\Fib}{\operatorname{Fib}}

\newcommand{\DT}{\operatorname{DT}}
\newcommand{\PV}{\operatorname{PV}}

\newcommand{\rk}{\operatorname{rank}}
\newcommand{\dd}{\mathrm d}
\newcommand{\h}{\hbar}

\newcommand{\timesR}{\mathbin{\times^{\mathbf R}}}
\newcommand{\tensorR}{\mathbin{\otimes^{\mathbf L}}}
\newcommand{\phip}{\phi^{\mathrm p}}
\newcommand{\Hilb}{\operatorname{Hilb}}
\newcommand{\perf}{\mathrm{perf}}
\newcommand{\cW}{\mathcal W}
\newcommand{\cZ}{\mathcal Z}
\newcommand{\cH}{\mathcal H}
\newcommand{\Tt}{\widetilde T}

\DeclareMathOperator{\Spec}{Spec}
\DeclareMathOperator{\Cone}{Cone}

\title[BV--BFV Geometry and Donaldson--Thomas Theory]{BV--BFV Geometry and Donaldson--Thomas Theory}
\author{Nima Moshayedi}
\address{Institut f\"ur Mathematik, Universit\"at Z\"urich, Winterthurerstrasse 190, CH-8057 Z\"urich, Switzerland}
\email{nima.moshayedi@math.uzh.ch}
\date{24 November 2026}
\begin{document}
\begin{abstract}
We relate BV--BFV boundary geometry to Donaldson--Thomas theory via oriented derived Lagrangian intersections. For a Tyurin-type union $Y_0=X_0\cup_D X_1$ of two smooth threefolds along a smooth anticanonical surface, we show that the derived moduli stack of perfect complexes on $Y_0$ is the derived Lagrangian intersection of the restriction maps $\mM_{X_i}\to\mM_D$, and hence carries a $(-1)$-shifted symplectic structure. The Behrend-weighted counts of perfect zero-dimensional subschemes of $Y_0$ have generating series $M(-q)^{\chi(X_0)+\chi(X_1)-2\chi(D)}$, which agrees with the degree-zero DT series of every semistable smoothing with Calabi--Yau fibres (e.g.\ $M(-q)^{-200}$ for the quintic). For torus-equivariant degenerations we extend this to all curve classes: the equivariant DT series of the smoothing counts perfect torus-fixed subschemes of $Y_0$, without expanded degenerations. Locally, exact cotangent charts identify boundary matching with a critical-locus BV complex and its DT vanishing cycles, and a normalized Gaussian pushforward gives a finite-dimensional part of quantum gluing. Compatibility with pushforwards in a specified BV--BFV field theory remains conjectural.
\end{abstract}
\maketitle
\setcounter{tocdepth}{2}
\tableofcontents

\section{Introduction}

Donaldson--Thomas theory associates virtual counts to moduli spaces of sheaves on Calabi--Yau threefolds. Their deformation complexes carry the degree $-1$ symplectic structure characteristic of the BV formalism. For a theory with boundary, the corresponding BFV phase space has symplectic degree zero, and bulk solutions determine Lagrangian boundary data. Derived Lagrangian intersection provides a common geometric description of boundary matching and the symmetric obstruction theory underlying DT invariants.

Let $(B,\omega_B)$ be a degree-zero symplectic space and let $L_0,L_1\to B$ be Lagrangian morphisms. Their \emph{derived} intersection
\begin{equation}\label{eq:intro-intersection}
  \mZ=L_0\timesR_B L_1
\end{equation}
has a canonical $(-1)$-shifted symplectic structure. Thus the symplectic degree drops by one when boundary data are glued. This is the same degree shift that separates BFV boundary geometry from BV bulk geometry.

In a cotangent chart $B=T^*U$, write the two Lagrangians as
\[
 L_0=\operatorname{graph}(\dd f_0),\qquad
 L_1=\operatorname{graph}(\dd f_1).
\]
The derived intersection is the derived critical locus of $W=f_1-f_0$. The resulting local relation is
\begin{equation}\label{eq:bridge}
\begin{gathered}
 \text{exact reduced boundary data}
 \ \longrightarrow\ \dCrit(W)
 \ \longrightarrow\ \text{oriented vanishing cycles},\\
 \text{orientation-valued BV quantization}
 \ \longrightarrow\ (\Omega_U^\bullet[[\h]],\h\dd+\dd W\wedge)[\dim U].
\end{gathered}
\end{equation}
At an isolated critical point, the rank of the quantum complex and the local DT weight both equal the Milnor number. The vanishing-cycle construction also applies to nonisolated critical loci, where a local rank alone is insufficient.

For a smooth anticanonical divisor $D\subset X$ in a threefold, the moduli stack of perfect complexes on $D$ is $0$-shifted symplectic, and restriction from $X$ is Lagrangian. We use this relative moduli problem as the algebraic boundary datum. Its realization by a BV--BFV field theory requires an off-shell field space, an action, a boundary one-form, and compatible cohomological vector fields.

\subsection{Main results}
DT theory was motivated by a Calabi--Yau threefold degenerating to two threefolds glued along an anticanonical surface \cite{Thomas,Tyurin}. Let $Y_0=X_0\cup_DX_1$ be such a union: $X_0,X_1$ are smooth projective threefolds whose scheme-theoretic intersection $D$ in $Y_0$ is a smooth connected surface, anticanonical in both (\cref{def:tyurin}). Write $\mM_Y=\operatorname{Map}(Y,\Perf)$ for the derived moduli stack of perfect complexes.

\begin{theoremA}[\Cref{thm:tyurin-gluing}]
Derived restriction is an equivalence of derived stacks
\[
 \mM_{Y_0}\xrightarrow{\ \sim\ }\mM_{X_0}\timesR_{\mM_D}\mM_{X_1}.
\]
Consequently $\mM_{Y_0}$ carries a $(-1)$-shifted symplectic structure, namely the derived Lagrangian intersection structure of the bulk restriction maps $\mM_{X_i}\to\mM_D$.
\end{theoremA}

In BV--BFV language, gluing the bulk moduli along the boundary phase space $\mM_D$ computes the moduli of the glued singular threefold. This is not formal: $Y_0$ is the pushout of $X_0\hookleftarrow D\hookrightarrow X_1$ among schemes, but not among derived stacks (\cref{rem:not-formal}). The proof uses descent of perfect complexes along Milnor squares \cite{SAG}. In the same setting Kryczka--Sheshmani prove full faithfulness of restriction and give an effectivity criterion \cite{KrS}. Theorem A gives the equivalence for all gluing data and in families.

\begin{theoremB}[\Cref{thm:degree-zero} and \Cref{cor:degeneration}]
Let $\nu_n$ be the Behrend function of the scheme $\Hilb^n_{\perf}(Y_0)$ of length-$n$ subschemes with perfect structure sheaf, and let $M(q)=\prod_{k\geq1}(1-q^k)^{-k}$. Then
\[
 \sum_{n\geq0}\chi\bigl(\Hilb^n_{\perf}(Y_0),\nu_n\bigr)q^n=M(-q)^{\chi(X_0)+\chi(X_1)-2\chi(D)}.
\]
If $Y_0$ is the central fibre of a semistable degeneration with Calabi--Yau fibres $Y_t$, this is the degree-zero DT series $\sum_n\DT_n(Y_t)q^n$.
\end{theoremB}

The right side is the product of the bulk series $M(-q)^{\chi(X_i\setminus D)}$, so in degree zero the boundary sector contributes trivially. The mechanism is a torus symmetry normal to $D$: no torus-fixed punctual subscheme supported on the double locus is perfect (\cref{lem:boundary-torus}), although perfect subschemes on $D$ exist (\cref{ex:length-two}). If $H^1(\cO_{Y_0})=0$, then $\Hilb^n_{\perf}(Y_0)$ is an open part of the glued moduli stack and inherits its d-critical structure (\cref{prop:hilb-dcrit}). Theorem B is then a DT-type count of the derived Lagrangian intersection in Theorem A. The perfect Hilbert schemes are not proper, so the agreement with the smoothing is not a consequence of deformation invariance. For the Tyurin degeneration of the quintic threefold into a quartic threefold and a blow-up of $\PP^3$, the series is $M(-q)^{-200}$ (\cref{ex:quintic}).

In positive curve classes perfectness imposes a matching condition along $D$. With a torus action this condition can be analysed completely. A \emph{toric two-component degeneration} (\cref{def:toric-degeneration}) is a smooth toric fourfold $\cW$ with a toric morphism $\pi\colon\cW\to\A^1$ whose central fibre is a reduced transversal union $Y_0=X_0\cup_DX_1$, subject to a properness condition. The three-dimensional torus $T=\ker(\Tt\to\mathbb G_m)$ acts on all fibres. For a $T$-invariant proper subscheme $Z$ with perfect ideal sheaf write $e(\RHom(I_Z,I_Z)_0)$ for the equivariant Euler class of the virtual representation $\RG(\RHom(I_Z,I_Z)_0)$, and let $\beta_Z$ be its degree class.

\begin{theoremC}[\Cref{thm:toric-gluing} and \Cref{cor:toric-cy}]
Let $\pi\colon\cW\to\A^1$ be a toric two-component degeneration with general fibre $Y=\pi^{-1}(1)$ and central fibre $Y_0=X_0\cup_DX_1$. Specialization is a bijection from the $T$-fixed points of $\Hilb(Y)$ onto the $T$-fixed subschemes of $Y_0$ with perfect ideal sheaf, and these are exactly the $T$-fixed subschemes crossing $D$ straight. The bijection preserves $\chi(\cO_Z)$, $\beta_Z$ and the virtual tangent space $-\chi_T(\RG(\RHom(I_Z,I_Z)_0))$. Hence the equivariant DT series of $Y$ is
\begin{align*}
 Z^T(Y)&=\sum_{Z\in\Hilb_{\perf}(Y_0)^T}q^{\chi(\cO_Z)}Q^{\beta_Z}\,e\bigl(\RHom_{Y_0}(I_Z,I_Z)_0\bigr)\\
 &=\sum_{\xi\in\Hilb(D)^T}q^{-\ell(\xi)}\,e\bigl(T_\xi\Hilb(D)\bigr)\,Z^\pitchfork(X_0,D;\xi)\,Z^\pitchfork(X_1,D;\xi),
\end{align*}
where $Z^\pitchfork(X_i,D;\xi)$ is the localization sum over torus-fixed subschemes of $X_i$ normal to $D$ with intersection $\xi$. If $\omega_\cW$ is equivariantly trivial up to a character that is primitive on $T$, then $\DT_{n,\beta}(Y)$ is the number of $T$-fixed perfect subschemes $Z\subset Y_0$ with $\chi(\cO_Z)=n$ and $\beta_Z=\beta$, counted with the sign $(-1)^{\dim\Ext^1_{Y_0}(I_Z,I_Z)_0}$.
\end{theoremC}

Theorem C extends the comparison of Theorem B to all curve classes, equivariantly, in the presence of a torus. The boundary sector enters only through the fixed-point basis $\xi$ of $\Hilb(D)$, with weight $e(T_\xi\Hilb(D))$, which is the localized form of the boundary pairing; no expanded degenerations or rubber occur. The mechanism again sits on the double locus. A torus-fixed subscheme that does not cross $D$ straight is an isolated point of the torus-fixed relative Hilbert scheme over $0$, whereas the perfect ones lie on unique \'etale branches over the base (\cref{prop:etale}). Virtual tangent spaces are then constant by base change (\cref{prop:tangent-invariance}). For the resolved conifold degenerating into two log Calabi--Yau caps, the signed count of perfect subschemes of $Y_0$ is $M(-q)^2\prod_k(1-(-q)^kQ)^k$ (\cref{ex:conifold}). In the toric case the numerical content of Theorem C can also be checked by vertex calculus (\cref{rem:vertex}); what is new is its formulation and proof on $Y_0$ and the gluing formula without rubber. We do not know whether the corresponding Behrend-weighted statement holds for Tyurin degenerations without a torus action (\cref{rem:toric-scope}).

\subsection{Background and contribution}
Thomas's holomorphic Casson construction motivates the Calabi--Yau threefold count and the interpretation of an anticanonical divisor as a complex boundary \cite{Thomas}. The foundations of classical and perturbative quantum BV--BFV theory are due to Cattaneo--Mnev--Reshetikhin \cite{CMRclassical,CMRquantum}; \cite{CMintro} provides an introduction. We also discussed DT theory and relative partition functions in a broader gauge-theoretic setting in \cite{Moshayedi}.

The geometric ingredients used below come from shifted symplectic geometry \cite{PTVV}, relative boundary structures \cite{Calaque,BD}, and the local Darboux and d-critical descriptions \cite{BBJ,Joyce}. Oriented vanishing-cycle sheaves are constructed in \cite{BBDJS}. The passage to numerical DT invariants uses Behrend's microlocal formula \cite{Behrend}. The BV interpretation of Lagrangian intersections already appears in \cite{BF}. The connection between BV quantization and DT vanishing cycles is developed by Safronov--Williams \cite{SW}, with formal microlocal comparison supplied by Sabbah--Saito \cite{SS}. Pridham constructs shifted quantizations and their vanishing-cycle comparison \cite{Pridham,PridhamExact}. Gunningham--Safronov identify quantized holomorphic Lagrangian pairings with DT sheaves \cite{GS}. Hennion--Holstein--Robalo study the Darboux stack and gluing of local DT-type invariants, including matrix-factorization categories \cite{HHR1,HHR2}. Khan--Kinjo--Park--Safronov construct perverse pullbacks for relatively exact $(-1)$-shifted symplectic morphisms and prove base-change, product, and duality properties \cite{KKPS}. Kryczka--Sheshmani study Tyurin degenerations, derived Lagrangians and categorified DT invariants, including a local BV model on the special fibre \cite{KrS}. DT degeneration formulas using expanded degenerations are due to Li--Wu \cite{LW}, and degree-zero DT series of smooth threefolds were computed in \cite{BFHilb,Li06,LP}. Torus localization for the DT theory of toric threefolds and its vertex formalism are due to Maulik--Nekrasov--Okounkov--Pandharipande \cite{MNOP1}.

In addition to Theorems A and B, we give a detailed local comparison between exact Lagrangian boundary data, the BV complex of a critical locus, and DT vanishing cycles. In addition to the isolated rank calculation, we construct an explicit normalized formal Gaussian chain map, prove that it is a quasi-isomorphism without an isolated-critical-point hypothesis, and prove its factorization under successive split integrations. These are standard finite-dimensional Koszul and Wick constructions, consistent with the pushforward calculus in \cite{CMRquantum}; we do not claim them as new DT invariants. More general quasi-isomorphism results for BV pushforwards are established in \cite{CMPush}. The global geometric comparisons used here are explicitly attributed. Section~\ref{sec:flat-boundary} proves a necessary qualification: local anomaly-free quantum modules with the same classical support can give different global cohomological states, even on a degree-one DT quiver chart. The difference is an extra flat boundary coefficient system, which need not be an orientation twist. This standard local-system mechanism is made explicit by a contracting homotopy; it is not presented as a new classification or a new numerical DT invariant. The remaining field-theoretic comparison is a research problem, formulated in \cref{sec:global}, rather than a consequence of the local calculations alone.

\subsection{Logical dependencies}
The results of \cite{PTVV,Calaque,BD,TV,BBJ,BBBBJ,BBDJS,Behrend,BFHilb,GS,PridhamExact,SAG,MNOP1,CGP} are external inputs. In particular we do not reproduce the general shifted intersection theorem, the global isotropic structure on restriction, the gluing of perfect modules along Milnor squares, the d-critical truncation, the weighted Euler characteristics of Hilbert schemes of smooth threefolds, or the construction and descent of DT sheaves. For Theorems A and B our proofs supply the reduction to Milnor squares and its globalization in families, the deformation comparison for perfect ideal sheaves, the torus argument on the double locus, and the stratification of perfect Hilbert schemes. For Theorem C we use from \cite{MNOP1} only the definition of the equivariant series, the absence of zero weights and the Calabi--Yau specialization on the smooth fibres; the classification of torus-fixed perfect subschemes, the equivariant deformation theory over the base, the invariance of virtual tangent spaces and the gluing formula are proved here. For the local sections they supply the Koszul, determinant, Euler-characteristic, completion, splitting, and Gaussian calculations used to apply those inputs. Tangent-space nondegeneracy is explicitly distinguished from closed shifted-form data, and an equality of numerical ranks is explicitly distinguished from a monodromic sheaf comparison.

\subsection{Conventions and scope}\label{sec:intro-conventions}
We work over $\C$. Complexes have cohomological grading, with
$H^i(V[k])=H^{i+k}(V)$. A commutative differential graded algebra, or cdga, is concentrated in nonpositive degrees unless stated otherwise. Its differential has degree $+1$.

An $n$-shifted symplectic form on a derived stack $\mM$ gives a nondegenerate map
\begin{equation}\label{eq:shifted-nondeg}
 \bT_{\mM}\simeq\bL_{\mM}[n].
\end{equation}
All derived stacks under consideration have perfect tangent complexes at the points where the formulas are used. Statements involving a virtual degree are restricted to proper moduli schemes with the indicated symmetric perfect obstruction theory. Statements involving constructible sheaves are made on their complex analytic spaces, using rational coefficients. Orientations are explicit hypotheses.

We call the weighted Euler characteristic of an abstract oriented critical locus a \emph{DT-type} count. It is a sheaf-theoretic DT invariant when the critical locus and its obstruction theory are identified with the specified stable sheaf moduli problem.

\section{BV, BFV, and reduced boundary geometry}\label{sec:bv}

\subsection{Classical BV data}
\begin{definition}
A classical BV space consists of a graded space $\cF$, a closed nondegenerate two-form $\omega$ of degree $-1$, and a degree-zero action $S$ satisfying
\begin{equation}\label{eq:cme}
 \{S,S\}=0.
\end{equation}
The induced bracket has degree $+1$, and $Q=\{S,-\}$ is a degree-$+1$ vector field with $Q^2=0$.
\end{definition}
The de Rham differential on fields will be denoted by $\delta$. We use the convention $\iota_Q\omega=\delta S$ in a closed theory. The cohomology of the differential $Q$ encodes derived equations of motion and gauge symmetry; its degree-zero part alone generally loses obstruction information.

For a smooth $n$-dimensional space $U$ and a function $W$, the basic local BV model has coordinates $x_1,\ldots,x_n$ of degree $0$ and $\xi_1,\ldots,\xi_n$ of degree $-1$. Choose the odd symplectic convention in which
\begin{equation}\label{eq:local-bracket}
 \{x_i,\xi_j\}=\delta_{ij}.
\end{equation}
The action $S=W(x)$ then gives
\begin{equation}\label{eq:local-bv}
 Q_Wx_i=0,\qquad Q_W\xi_i=\frac{\partial W}{\partial x_i}.
\end{equation}
This is the Koszul model for $\dCrit(W)$.

\subsection{Classical BV--BFV compatibility}
An exact BFV boundary space is a graded space $\cF^\partial$ with a degree-zero symplectic form
$\omega^\partial=\delta\alpha^\partial$, a degree-$+1$ Hamiltonian $S^\partial$, and the cohomological vector field $Q^\partial$. A classical BV--BFV space has a restriction map $\pi:\cF\to\cF^\partial$ and satisfies, in our sign convention,
\begin{equation}\label{eq:bvbfv}
 \iota_Q\omega=\delta S+\pi^*\alpha^\partial,
 \qquad \pi_*Q=Q^\partial,
 \qquad Q^2=(Q^\partial)^2=0.
\end{equation}
Boundary orientation reversal changes the signs of $\omega^\partial$ and $\alpha^\partial$.

The boundary term in \eqref{eq:bvbfv} measures the failure of the bulk action to be Hamiltonian without boundary conditions. If the boundary is restricted to an exact Lagrangian $L$ with $\alpha^\partial|_L=\delta f$, then $S+f$ is Hamiltonian on the restricted field space. In favorable reduction settings, bulk solutions determine a Lagrangian morphism to the reduced boundary phase space.

\begin{definition}\label{def:reduced}
A \emph{reduced boundary datum} consists of a $0$-shifted symplectic derived stack $\mB$ and a Lagrangian morphism $\mL\to\mB$. A gluing datum is a pair of such morphisms to the same $\mB$. A smooth exact chart consists of $B=T^*U$ and two exact Lagrangian sections.
\end{definition}
These data describe the reduced geometry, independently of a choice of off-shell field theory. The interval model in \cref{sec:interval} realizes the smooth exact chart by a classical BV--BFV action.

\subsection{Derived gluing}
\begin{theorem}[Derived Lagrangian intersection, \cite{PTVV}]\label{thm:ptvv}
Let $\mB$ be $0$-shifted symplectic and let $\mL_0,\mL_1\to\mB$ carry Lagrangian structures. Then
$\mZ=\mL_0\timesR_{\mB}\mL_1$ carries a natural $(-1)$-shifted symplectic structure. At a compatible point, its tangent complex is
\begin{equation}\label{eq:tangent-gluing}
 \bT_{\mZ}\simeq
 \Fib\!\left(\bT_{\mL_0}\oplus\bT_{\mL_1}
      \xrightarrow{\dd r_0-\dd r_1}\bT_{\mB}\right).
\end{equation}
\end{theorem}
To spell out the tangent formula, a first-order deformation of a point of the homotopy fiber product consists of deformations $u_0,u_1$ in the two sources together with a homotopy between their images in the target. Thus its complex is the homotopy fiber of $dr_0-dr_1$. For a cochain map $f:A\to B$, the convention $\Fib(f)=\Cone(f)[-1]$ gives terms $A^k\oplus B^{k-1}$ and differential $(a,b)\mapsto(d_Aa,f(a)-d_Bb)$. This proves \eqref{eq:tangent-gluing}. The closed shifted symplectic structure and its nondegeneracy are the content of the cited theorem; a tangent-cone calculation alone does not construct that global closed structure.

The isotropic homotopies belonging to the two Lagrangian structures cancel the boundary form and produce the shifted bulk form. The fiber in \eqref{eq:tangent-gluing} retains both matching equations and their derived failures of transversality. An ordinary fiber product can discard the latter.

\section{Calabi--Yau deformation theory and DT invariants}\label{sec:cy}

\subsection{The symplectic degree}
Let $Y$ be a smooth projective Calabi--Yau threefold with a chosen trivialization $K_Y\simeq\cO_Y$. Write $\mM_Y$ for the derived moduli stack of perfect complexes. At a perfect complex $E$,
\begin{equation}\label{eq:tangent-perfect}
 \bT_{\mM_Y,E}\simeq\RHom_Y(E,E)[1].
\end{equation}
Serre duality provides the pairing
\begin{equation}\label{eq:serre-pair}
 \RHom_Y(E,E)\otimes\RHom_Y(E,E)
   \xrightarrow{\mathrm{composition},\,\tr}\RG(Y,\cO_Y)
   \longrightarrow\C[-3].
\end{equation}
After shifting both inputs by $[1]$, this becomes a nondegenerate pairing of degree $-1$ on \eqref{eq:tangent-perfect}. The shifted symplectic structure of \cite{PTVV} includes the closedness data needed to promote this tangent pairing to a global structure.

For a stable sheaf with the usual fixed-determinant, trace-free deformation theory, assume that the scalar automorphisms have been rigidified and the trace-free groups in degrees $0$ and $3$ vanish. Its remaining deformation and obstruction spaces are
\begin{equation}\label{eq:two-term-ext}
 V_E=\Ext^1_Y(E,E)_0,\qquad
 \mathrm{Ob}_E=\Ext^2_Y(E,E)_0\simeq V_E^*.
\end{equation}
These assumptions select the familiar quasi-smooth stable moduli problem. Removing automorphisms from a general stack without specifying this deformation theory is not a substitute for them.

\subsection{Holomorphic Chern--Simons as a BV presentation}
For a holomorphic vector bundle $E$, a dg Lie model is
\[
 \mathfrak g_E=\Omega^{0,\bullet}(Y,\End E)_0,
 \qquad d_{\mathfrak g}=\bar\partial_E.
\]
The Calabi--Yau volume form $\Omega_Y$ gives the cyclic pairing
\begin{equation}\label{eq:dolbeault-pair}
 \langle a,b\rangle=\int_Y\Omega_Y\wedge\tr(a\wedge b).
\end{equation}
It pairs Dolbeault degrees summing to $3$. The BV superfield $\mathcal A$ has components of ghost number $1-p$ in Dolbeault degree $p$. Thus it includes a ghost, a $(0,1)$ connection, its antifield, and a ghost antifield.

The standard cyclic expressions are
\begin{align}
 \omega_{\mathrm{hCS}}&=\frac12\int_Y\Omega_Y\wedge
                         \tr(\delta\mathcal A\wedge\delta\mathcal A),\label{eq:hcs-omega}\\
 S_{\mathrm{hCS}}&=\frac12\langle\mathcal A,\bar\partial_E\mathcal A\rangle
                  +\frac16\langle\mathcal A,[\mathcal A,\mathcal A]\rangle.
                  \label{eq:hcs-action}
\end{align}
The form has ghost degree $-1$, and the action has ghost degree $0$. Cyclicity and the dg Lie identities yield the classical master equation. Its degree-zero equation is
\begin{equation}\label{eq:mc}
 \bar\partial_E a+\tfrac12[a,a]=0,
\end{equation}
which is integrability of the deformed holomorphic structure. For general perfect complexes, one replaces the bundle presentation by a suitable dg resolution.

\subsection{A finite-dimensional effective potential}
Choose a cyclic minimal $L_\infty$ model of the trace-free deformation complex at $E$, under the two-term assumptions in \eqref{eq:two-term-ext}. Let its brackets be $\ell_k$, of degree $2-k$. For $a\in V_E$, define the formal potential
\begin{equation}\label{eq:minimal-potential}
 W_E(a)=\sum_{k\geq2}\frac{1}{(k+1)!}
              \langle a,\ell_k(a,\ldots,a)\rangle.
\end{equation}
Here the pairing is $V_E\otimes\mathrm{Ob}_E\to\C$. Cyclicity gives
\begin{equation}\label{eq:potential-derivative}
 (\dd W_E)_a(v)=
  \left\langle v,\sum_{k\geq2}\frac1{k!}\ell_k(a,\ldots,a)\right\rangle.
\end{equation}
For clarity, differentiate the $k$th summand before summing. If $F_k(a)=\langle a,\ell_k(a,\ldots,a)\rangle$, multilinearity gives
\[
 (dF_k)_a(v)=\langle v,\ell_k(a,\ldots,a)\rangle
  +\sum_{j=1}^k\langle a,\ell_k(a,\ldots,\underset{j}{v},\ldots,a)\rangle.
\]
With the usual suspended cyclic convention, all $k+1$ terms coincide: the inputs are degree-zero coordinates on the shifted deformation space, so moving the distinguished input cyclically introduces no sign in this scalar Taylor polynomial. Dividing by $(k+1)!$ gives $\langle v,\ell_k(a,\ldots,a)\rangle/k!$. The calculation is valid coefficient by coefficient in the maximal-ideal-adic topology, so no convergence assumption is used. This proves \eqref{eq:potential-derivative}. Nondegeneracy of the pairing identifies $\dd W_E=0$ with the transferred Maurer--Cartan equation. The degree $-1$ dual variables of $V_E$ are precisely the local BV antifields.

Equation \eqref{eq:minimal-potential} is a formal description. To use Milnor fibers or constructible vanishing cycles one needs an analytic or algebraic critical chart. Such local charts for quasi-smooth $(-1)$-shifted symplectic derived schemes are supplied by the Darboux theorem \cite{BBJ}; their existence does not require assuming convergence of the particular transferred series \eqref{eq:minimal-potential}.

\subsection{Numerical and cohomological DT theory}
Suppose $M$ is a proper stable moduli scheme equipped with the symmetric perfect obstruction theory arising from the Calabi--Yau deformation problem. Its virtual dimension is zero, and its DT invariant is
\begin{equation}\label{eq:dt-number}
 \DT(M)=\deg[M]^{\mathrm{vir}}.
\end{equation}
Behrend's theorem identifies this with
\begin{equation}\label{eq:behrend-count}
 \DT(M)=\chi_c(M,\nu_M)
 =\sum_{k\in\mathbb Z}k\,\chi_c\bigl(\nu_M^{-1}(k)\bigr).
\end{equation}
For nonproper finite-type schemes the expression on the right remains a well-defined weighted Euler characteristic, but is not automatically the degree of a virtual cycle.

An orientation of the induced d-critical structure is a square root of its canonical line $K_{M,s}$. For a derived critical chart, this line agrees on $M^{\mathrm{red}}$ with the determinant of the derived cotangent complex. An orientation yields a perverse sheaf $\cP_M$ \cite{BBDJS}. We use
\begin{equation}\label{eq:cohdt}
 H_{\DT,c}^\bullet(M)=\mathbb H_c^\bullet(M,\cP_M)
\end{equation}
as the compactly supported cohomological refinement. A square root sufficient for this sheaf is less data than an orientation compatible with all exact-sequence correspondences required by a Hall-algebra construction. Results on such orientation data include \cite{JU}.

\section{An anticanonical surface as a derived boundary}\label{sec:boundary}

Let $X$ be a smooth projective threefold and let $D\subset X$ be the smooth zero divisor of a section of $K_X^{-1}$. Fix the associated adjunction trivialization
\begin{equation}\label{eq:adjunction}
 K_D\simeq(K_X\otimes\cO_X(D))|_D\simeq\cO_D.
\end{equation}
The perfect-complex moduli stack $\mM_D$ is therefore $0$-shifted symplectic.

\begin{theorem}[Anticanonical restriction, \cite{Calaque,BD}]\label{thm:restriction}
The derived restriction map
\begin{equation}\label{eq:restriction}
 r:\mM_X\longrightarrow\mM_D,
 \qquad E\longmapsto E\tensorR_{\cO_X}\cO_D,
\end{equation}
carries a Lagrangian structure compatible with the Calabi--Yau structure on $D$.
\end{theorem}
The global isotropic homotopy is part of the cited theorem. Its nondegeneracy can be seen directly in the following computation.

\begin{proposition}[Relative deformation duality]\label{prop:relative-duality}
At a perfect complex $E$ on $X$, the relative tangent complex of \eqref{eq:restriction} is naturally equivalent to
\begin{equation}\label{eq:relative-tangent}
 \bT_{r,E}\simeq
 \RG(X,E^\vee\tensorR E\tensorR K_X)[1]
 \simeq \bL_{\mM_X,E}[-1].
\end{equation}
\end{proposition}
\begin{proof}
Write $i:D\hookrightarrow X$ and $F=E^\vee\tensorR E$. Since $E$ is perfect, its derived dual commutes with pullback, and
\[
 Li^*F\simeq (Li^*E)^\vee\tensorR Li^*E.
\]
The ideal sheaf of the effective Cartier divisor is $\cO_X(-D)$, so the short exact sequence of the divisor gives a distinguished triangle
\[
 \cO_X(-D)\longrightarrow\cO_X\longrightarrow Ri_*\cO_D
       \longrightarrow\cO_X(-D)[1].
\]
Derived tensor product with $F$ preserves this triangle. The projection formula identifies its third term with $Ri_*Li^*F$. Applying $\RG(X,-)$, using $\RG(X,Ri_*G)=\RG(D,G)$, and shifting by $[1]$ gives
\begin{equation}\label{eq:divisor-triangle}
 \RG(X,F\tensorR K_X)[1]\longrightarrow
 \RHom_X(E,E)[1]\longrightarrow
 \RHom_D(Li^*E,Li^*E)[1].
\end{equation}
Here the first term uses $\cO_X(-D)=K_X$. The second and third terms are precisely the tangent complexes to the two moduli stacks; the map is the derivative of restriction. By the definition of a relative tangent complex, its fiber is therefore the first term.

For completeness, set $A=\RG(X,F)$. The perfect trace pairing identifies $F^\vee$ with $F$: for vector bundles it is $(u,v)\mapsto\tr(uv)$, and for perfect complexes it is the corresponding graded trace. Serre duality on a smooth proper threefold states
\[
 A^\vee\simeq\RG(X,F^\vee\tensorR K_X)[3]
              \simeq\RG(X,F\tensorR K_X)[3].
\]
Thus the fiber just found is $A^\vee[-3][1]=A^\vee[-2]$. On the other hand, dualizing the perfect tangent complex gives
\[
 \bL_{\mM_X,E}=(A[1])^\vee=A^\vee[-1],
 \qquad \bL_{\mM_X,E}[-1]=A^\vee[-2].
\]
These identifications prove the assertion with all shifts specified. They verify nondegeneracy of the established Lagrangian structure; the existence and closedness of its isotropic homotopy remain the content of \cref{thm:restriction}.
\end{proof}

\begin{remark}\label{rem:relative-bulk}
The moduli stack $\mM_X$ in \cref{thm:restriction} need not itself be $(-1)$-shifted symplectic: $X$ is not assumed to be Calabi--Yau. Its role is relative. The degree $-1$ closed geometry appears after two Lagrangian boundary data are intersected, or after another Lagrangian boundary condition is imposed.
\end{remark}

\subsection{Gluing two relative geometries}
Suppose $X_0,X_1$ have anticanonical surfaces identified with the same $D$, with compatible chosen boundary symplectic forms. Define
\begin{equation}\label{eq:relative-gluing}
 \mZ_D=\mM_{X_0}\timesR_{\mM_D}\mM_{X_1}.
\end{equation}
This stack parametrizes two perfect complexes and an equivalence of their derived restrictions to $D$. By \cref{thm:restriction,thm:ptvv}, it is $(-1)$-shifted symplectic.

If a finite-type, quasi-smooth stable moduli scheme is obtained from this problem and has an orientation, it carries the DT-type structures of \cref{sec:cy}. When $X_0$ and $X_1$ glue to a transversal union $Y_0=X_0\cup_DX_1$, \cref{thm:tyurin-gluing} identifies $\mZ_D$ with the moduli stack of perfect complexes on $Y_0$. This uses descent of perfect complexes and is not a formal consequence of \eqref{eq:relative-gluing}. Identification with moduli on a smoothing requires a degeneration theorem. \Cref{thm:degree-zero,cor:degeneration} give its numerical form in degree zero; we do not claim a DT degeneration formula in other degrees.

\begin{example}[The stack structure is visible]\label{ex:p3}
Take $X=\PP^3$, a smooth quartic K3 surface $D$, and $E=\cO_X$. The full perfect-complex stacks have
\[
 \bT_{\mM_X,E}=\C[1],\qquad
 \bT_{\mM_D,E|_D}=\C[1]\oplus\C[-1].
\]
Moreover, $H^3(\PP^3,\cO(-4))=\C$, so
\[
 \bT_{r,E}=\C[-2]
          =\bL_{\mM_X,E}[-1].
\]
The $[1]$ summand remembers scalar automorphisms. The boundary dual summand is equally necessary. A calculation using only coarse moduli points would hide both and would fail to display the relative duality.
\end{example}

\section{Tyurin unions: gluing along an anticanonical surface}\label{sec:tyurin}

The relative gluing \eqref{eq:relative-gluing} is formal: it produces a $(-1)$-shifted symplectic stack from two relative moduli problems with a common boundary. We now prove that it is the moduli stack of perfect complexes on the threefold obtained by actually gluing $X_0$ and $X_1$ along $D$, and we compute the resulting degree-zero DT-type counts. The same geometric situation is studied by Kryczka--Sheshmani \cite{KrS}, who prove that restriction to $D$ is Lagrangian, that restriction to the fibre product is fully faithful, and give a sufficient criterion for gluing data to be effective \cite[Thm.~2.26 and Props.~3.3 and 3.4]{KrS}. \Cref{thm:tyurin-gluing} removes the effectivity condition. \Cref{thm:degree-zero} has no counterpart there.

\subsection{Transversal and Tyurin-type unions}
\begin{definition}\label{def:tyurin}
A \emph{transversal union} is a reduced quasi-projective scheme $Y_0$ with closed subschemes $X_0,X_1$ such that $X_0$ and $X_1$ are smooth connected threefolds, $Y_0=X_0\cup X_1$, and the scheme-theoretic intersection $D=X_0\cap X_1$ is a smooth surface. It is a \emph{Tyurin-type union} if moreover $Y_0$ is projective, $D$ is connected, and for $i=0,1$ the surface $D$ is the zero locus of a section $s_i\in H^0(X_i,K_{X_i}^{-1})$. We write $Y_0=X_0\cup_DX_1$.
\end{definition}

The central fibre of a semistable degeneration of a Calabi--Yau threefold into two smooth components meeting along an anticanonical surface, a Tyurin degeneration in the sense of \cite{Tyurin,Lee}, is a Tyurin-type union. Such central fibres also satisfy $N_{D/X_0}\otimes N_{D/X_1}\simeq\cO_D$. This condition is not used below.

\begin{lemma}[Local structure]\label{lem:tyurin-local}
Let $Y_0=X_0\cup_DX_1$ be a transversal union.
\begin{enumerate}
\item The sequence
\begin{equation}\label{eq:normalization-sequence}
 0\to\cO_{Y_0}\to\cO_{X_0}\oplus\cO_{X_1}\to\cO_D\to0,
 \qquad f\mapsto(f|_{X_0},f|_{X_1}),\quad (g_0,g_1)\mapsto g_0|_D-g_1|_D,
\end{equation}
is exact. For every affine open $V=\Spec R\subset Y_0$, with $R_i=\cO(V\cap X_i)$ and $R_D=\cO(V\cap D)$, the square formed by $R\to R_0$, $R\to R_1$ and $R_i\to R_D$ is a pullback of commutative rings in which $R_0\to R_D$ and $R_1\to R_D$ are surjective. It is also a pullback in the $\infty$-category of connective cdgas over $\C$.
\item For every $p\in D$ there is an isomorphism $\widehat\cO_{Y_0,p}\simeq\C[[x,y,z,w]]/(xy)$ under which $X_0=\{y=0\}$, $X_1=\{x=0\}$ and $D=\{x=y=0\}$.
\item $Y_0$ is Gorenstein of pure dimension three, connected if $D\neq\emptyset$, and $Y_0\setminus D=(X_0\setminus D)\sqcup(X_1\setminus D)$ is smooth.
\end{enumerate}
\end{lemma}
\begin{proof}
Let $I_0,I_1$ be the ideal sheaves of $X_0,X_1$ in $Y_0$. Since $Y_0$ is reduced and $Y_0=X_0\cup X_1$, we have $I_0\cap I_1=0$. Since $X_0\cap X_1=D$ scheme-theoretically, $I_0+I_1=I_D$. For any two ideals the sequence $0\to\cO/(I_0\cap I_1)\to\cO/I_0\oplus\cO/I_1\to\cO/(I_0+I_1)\to0$ is exact, and this is \eqref{eq:normalization-sequence}. On an affine open set $H^1(V,\cO_{Y_0})=0$, so taking sections gives an exact sequence $0\to R\to R_0\oplus R_1\to R_D\to0$. Thus $R=R_0\times_{R_D}R_1$, and $R_i\to R_D$ is surjective because $V\cap D\to V\cap X_i$ is a closed immersion of affine schemes. In the stable $\infty$-category of $\C$-modules the same sequence identifies $R$ with the fibre of $R_0\oplus R_1\to R_D$. This fibre is connective because the map is surjective. The forgetful functor from connective cdgas to connective modules preserves limits, and limits of connective modules are connective covers of limits of modules. Hence the square is also a pullback of connective cdgas.

For (2), $D$ is a smooth divisor in the smooth threefold $X_0$, so $\widehat\cO_{X_0,p}=\C[[x,z,w]]$ with $I_D=(x)$. Similarly $\widehat\cO_{X_1,p}=\C[[y,z',w']]$ with $I_D=(y)$, and we may choose $z',w'$ restricting to the same functions on $D$ as $z,w$. Completion at $p$ is exact on finitely generated $\cO_{Y_0,p}$-modules, so \eqref{eq:normalization-sequence} gives
\[
 \widehat\cO_{Y_0,p}=\{(f,g)\in\C[[x,z,w]]\times\C[[y,z,w]]:\ f(0,z,w)=g(0,z,w)\}.
\]
The map $F\mapsto\bigl(F(x,0,z,w),F(0,y,z,w)\bigr)$ from $\C[[x,y,z,w]]$ onto this ring is surjective, since $(f,g)$ is the image of $f(x,z,w)+g(y,z,w)-f(0,z,w)$, and its kernel is $(xy)$. For (3), the completed local rings at points of $D$ are hypersurface rings, hence Gorenstein of dimension three, while $Y_0\setminus D$ is locally isomorphic to $X_0$ or $X_1$. Connectedness follows from that of $X_0$ and $X_1$.
\end{proof}

\subsection{The glued moduli stack}
For a quasi-projective scheme $Y$ let
\[
 \mM_Y=\operatorname{Map}(Y,\Perf),\qquad
 \mM_Y(A)=\Perf(Y\times\Spec A)^{\simeq},
\]
be the derived moduli stack of perfect complexes, viewed as a functor on connective cdgas $A$ over $\C$. For smooth projective $Y$ this is the moduli stack used in \cref{sec:cy,sec:boundary} \cite{TV}. For the singular union $Y_0$ we use perfect complexes on $Y_0\times\Spec A$, not pseudo-perfect modules over the dg category $\Perf(Y_0)$, because the latter need not be perfect when $Y_0$ is singular.

\begin{theorem}[Gluing theorem for Tyurin unions]\label{thm:tyurin-gluing}
Let $Y_0=X_0\cup_DX_1$ be a transversal union.
\begin{enumerate}
\item For every connective cdga $A$, base change along $X_i\times\Spec A\to Y_0\times\Spec A$ and $D\times\Spec A\to Y_0\times\Spec A$ induces an equivalence of $\infty$-categories
\begin{equation}\label{eq:perf-gluing}
 \Perf(Y_0\times\Spec A)\xrightarrow{\ \sim\ }
 \Perf(X_0\times\Spec A)\times_{\Perf(D\times\Spec A)}\Perf(X_1\times\Spec A),
\end{equation}
natural in $A$. Consequently derived restriction is an equivalence of derived stacks
\begin{equation}\label{eq:moduli-gluing}
 \mM_{Y_0}\xrightarrow{\ \sim\ }\mM_{X_0}\timesR_{\mM_D}\mM_{X_1},
 \qquad E\longmapsto\bigl(E|_{X_0},\,E|_{X_1},\,(E|_{X_0})|_D\simeq(E|_{X_1})|_D\bigr).
\end{equation}
In particular every triple of perfect complexes $E_0$ on $X_0$, $E_1$ on $X_1$ and a quasi-isomorphism $(E_0)|_D\simeq(E_1)|_D$ glues, in families, to a perfect complex on $Y_0$, uniquely up to a contractible space of choices.
\item If $Y_0$ is a Tyurin-type union, then $\mM_{Y_0}$ is locally geometric and locally of finite presentation. After rescaling $s_1$ by a nonzero constant, the restriction maps $r_i\colon\mM_{X_i}\to\mM_D$ of \cref{thm:restriction} are Lagrangian for the same $0$-shifted symplectic structure on $\mM_D$. The Lagrangian intersection structure of \cref{thm:ptvv}, transported along \eqref{eq:moduli-gluing}, is a $(-1)$-shifted symplectic structure on $\mM_{Y_0}$. Its classical truncation $t_0(\mM_{Y_0})$ is a d-critical stack.
\end{enumerate}
\end{theorem}

\begin{proof}
Fix a finite affine open cover $\mathcal V=\{V_\alpha\}$ of $Y_0$. Since $Y_0$ is separated, all finite intersections $V_{\alpha_0\cdots\alpha_k}$ are affine. Their intersections with $X_0$, $X_1$ and $D$ form affine covers of these schemes.

\emph{Affine case.} Let $V=\Spec R$ be one of these affine sets, with $R_0,R_1,R_D$ as in \cref{lem:tyurin-local}, and let $A$ be a connective cdga. Base change along the field $\C$ is exact, so $R\otimes_\C A$ is the fibre of $R_0\otimes_\C A\oplus R_1\otimes_\C A\to R_D\otimes_\C A$. Moreover $\pi_0(R_i\otimes_\C A)=R_i\otimes_\C\pi_0A\to R_D\otimes_\C\pi_0A$ is surjective. Hence
\[
 R\otimes_\C A\simeq(R_0\otimes_\C A)\times_{R_D\otimes_\C A}(R_1\otimes_\C A)
\]
is a pullback square of connective cdgas in which both maps to $R_D\otimes_\C A$ are surjective on $\pi_0$. For such squares the functor $\Perf$ carries the pullback square of rings to a pullback square of $\infty$-categories \cite[Thm.~16.2.0.2 and Prop.~16.2.3.1]{SAG}; see also \cite[Thm.~1.3 and Rems.~1.5 and 1.7]{Chough}. The functors are base change of modules, hence natural in $A$.

\emph{Globalization.} Perfect complexes satisfy Zariski descent. Thus $\Perf(Y_0\times\Spec A)$ is the limit over $[k]\in\Delta$ of $\prod\Perf(V_{\alpha_0\cdots\alpha_k}\otimes A)$, and the same holds for $X_0$, $X_1$ and $D$ with the induced covers. The affine equivalences are compatible with restriction to smaller affine open sets, since all functors are base change. Limits commute with fibre products of $\infty$-categories, so the affine case gives \eqref{eq:perf-gluing}. The maximal $\infty$-groupoid functor $\mathrm{Cat}_\infty\to\mathcal S$ is a right adjoint and preserves limits, so
\[
 \mM_{Y_0}(A)\simeq\mM_{X_0}(A)\times_{\mM_D(A)}\mM_{X_1}(A)
\]
naturally in $A$. Limits of derived prestacks are computed objectwise, so this is the equivalence \eqref{eq:moduli-gluing}. The gluing statement for triples is the essential surjectivity and full faithfulness of \eqref{eq:perf-gluing}.

\emph{Symplectic structure.} If $Y_0$ is of Tyurin type, then $X_0,X_1,D$ are smooth and projective, so $\mM_{X_0},\mM_{X_1},\mM_D$ are locally geometric and locally of finite presentation \cite{TV}. These properties are preserved by fibre products. By \cref{thm:restriction}, $r_i$ is Lagrangian for the $0$-shifted symplectic structure $\omega_i$ on $\mM_D$ determined by the trivialization of $K_D$ induced by $s_i$ through \eqref{eq:adjunction}. Since $D$ is connected and proper, the two trivializations differ by a constant $c\in\C^\times$, and $\omega_1=c\,\omega_0$. Replacing $s_1$ by a suitable constant multiple makes the two trivializations equal. Equivalently, multiplying the isotropic homotopy of $r_1$ by the corresponding constant gives a Lagrangian structure for $\omega_0$. \Cref{thm:ptvv} now gives the $(-1)$-shifted symplectic structure on the fibre product, hence on $\mM_{Y_0}$. The d-critical stack structure on the classical truncation is \cite[Thm.~3.18]{BBBBJ}.
\end{proof}

\begin{remark}[Why the gluing is not formal]\label{rem:not-formal}
The scheme $Y_0$ is the pushout of $X_0\hookleftarrow D\hookrightarrow X_1$ among schemes, but not among derived stacks. For $p\in D$ in the coordinates of \cref{lem:tyurin-local}, the tangent vector given by $x=\varepsilon$, $y=-\varepsilon$, $z=w=0$ is a $\C[\varepsilon]/(\varepsilon^2)$-point of $Y_0$. It factors through neither $X_0$ nor $X_1$. Every \'etale cover of $\Spec\C[\varepsilon]/(\varepsilon^2)$ has a section, so sheafification adds no such points, and this point does not lie in the stack-theoretic pushout. Therefore \eqref{eq:moduli-gluing} does not follow from the fact that mapping stacks turn colimits into limits. The required input is the descent of perfect complexes along the Milnor squares of \cref{lem:tyurin-local}. The same tangent vector reappears in \cref{ex:length-two} as the direction of a perfect subscheme.
\end{remark}

\begin{remark}[Serre duality and the comparison with \cite{KrS}]\label{rem:serre-union}
Let $Y_0$ be of Tyurin type. Choose generators $\eta_i$ of $K_{X_i}(D)\simeq\cO_{X_i}$ with $\operatorname{Res}_D\eta_0+\operatorname{Res}_D\eta_1=0$. Then $(\eta_0,\eta_1)$ trivializes the dualizing sheaf $\omega_{Y_0}$; compare \cite[Prop.~3.1]{KrS}. Grothendieck--Serre duality on the proper Gorenstein scheme $Y_0$ gives $\Ext^i_{Y_0}(E,F)\simeq\Ext^{3-i}_{Y_0}(F,E)^\vee$ for perfect $E,F$. For $E=F$ this is the symmetry of the cohomology of $\bT_{\mM_{Y_0},E}=\RHom_{Y_0}(E,E)[1]$ required by \cref{thm:tyurin-gluing}(2); we do not use a comparison of the two pairings. Tensoring \eqref{eq:normalization-sequence} with $E^\vee\tensorR F$ gives the Mayer--Vietoris triangle
\[
 \RHom_{Y_0}(E,F)\to\RHom_{X_0}(E_0,F_0)\oplus\RHom_{X_1}(E_1,F_1)\to\RHom_D(E_D,F_D),
\]
which is the full faithfulness part of \eqref{eq:perf-gluing}, proved in \cite[Prop.~3.3]{KrS}, and the tangent formula \eqref{eq:tangent-gluing} for \eqref{eq:moduli-gluing}. The new content of \cref{thm:tyurin-gluing}(1) is essential surjectivity, for all gluing data and in families over derived bases.
\end{remark}

\subsection{Perfect zero-dimensional subschemes}
For a quasi-projective scheme $Y$ let $\Hilb^n_{\perf}(Y)\subset\Hilb^n(Y)$ be the set of length-$n$ subschemes $Z$ such that $\cO_Z$ has finite Tor-dimension over $\cO_Y$, equivalently such that the ideal sheaf $I_Z$ is perfect. For $p\in Y$ and a closed subset $B\subset Y$ let $\Hilb^n_{\perf,p}(Y)$ and $\Hilb^n_{\perf,B}(Y)$ be the reduced subschemes of $\Hilb^n_{\perf}(Y)$ of subschemes supported at $p$, respectively set-theoretically contained in $B$.

\begin{lemma}\label{lem:perf-open}
$\Hilb^n_{\perf}(Y)$ is open in $\Hilb^n(Y)$. If $f\colon W\to Y$ is \'etale and $Z\subset W$ is a finite subscheme mapped isomorphically onto its image, then $\cO_Z$ is perfect on $W$ if and only if $\cO_{f(Z)}$ is perfect on $Y$.
\end{lemma}
\begin{proof}
Let $F$ be a coherent sheaf on a noetherian scheme $X$ whose stalk at $x$ has finite projective dimension $d$. Choose a resolution of $F$ by finite free modules near $x$. Its $d$th syzygy is free at $x$, hence free on a neighbourhood. Thus the locus where $F$ is perfect is open. Let $H=\Hilb^n(Y)$ and let $\mathcal Z\subset H\times Y$ be the universal subscheme. The non-perfect locus of $\cO_{\mathcal Z}$ is closed and contained in $\mathcal Z$, which is finite over $H$, so its image $\Sigma\subset H$ is closed. Let $h\in H$ be a closed point and $(h,y)\in\mathcal Z$. Put $\Lambda=\cO_{H,h}$ and $\Gamma=\cO_{H\times Y,(h,y)}$, and let $N$ be the stalk of $\cO_{\mathcal Z}$ at $(h,y)$. Both $\Gamma$ and $N$ are $\Lambda$-flat, so a minimal free resolution of $N$ over $\Gamma$ reduces modulo $\mathfrak m_\Lambda$ to a minimal free resolution of $N/\mathfrak m_\Lambda N=(\cO_{\mathcal Z_h})_y$ over $\Gamma/\mathfrak m_\Lambda\Gamma=\cO_{Y,y}$. By Nakayama, one is finite if and only if the other is. Hence the closed points of $H\setminus\Sigma$ are exactly the perfect subschemes. For the second statement, $\cO_{W,w}$ is a flat local extension of $\cO_{Y,f(w)}$ for $w\in Z$, with $(\cO_{f(Z)})_{f(w)}\otimes\cO_{W,w}\simeq(\cO_Z)_w$. Minimal resolutions are preserved by flat local base change, so projective dimension is preserved.
\end{proof}

\begin{proposition}[Hilbert schemes inside the glued moduli]\label{prop:hilb-dcrit}
Let $Y_0$ be a Tyurin-type union with $H^1(Y_0,\cO_{Y_0})=0$; for instance $H^1(\cO_{X_0})=H^1(\cO_{X_1})=0$. Then
\[
 \Phi\colon\Hilb^n_{\perf}(Y_0)\times B\mathbb G_m\longrightarrow t_0(\mM_{Y_0}),
 \qquad (Z,L)\longmapsto I_Z\otimes L,
\]
is an open immersion. Consequently $\Hilb^n_{\perf}(Y_0)$ inherits from \cref{thm:tyurin-gluing}(2) the structure of an algebraic d-critical locus. Its Behrend function $\nu$ is the DT weight of this structure, and $\nu(Z)=-\nu_{t_0(\mM_{Y_0})}(I_Z)$.
\end{proposition}
\begin{proof}
The sufficient condition follows from \eqref{eq:normalization-sequence}: $H^0(\cO_{X_0})\oplus H^0(\cO_{X_1})\to H^0(\cO_D)$ is surjective, so $H^1(\cO_{Y_0})$ injects into $H^1(\cO_{X_0})\oplus H^1(\cO_{X_1})$.

\emph{Ext groups.} Let $Z\subset Y_0$ be zero-dimensional. By \cref{lem:tyurin-local}, $Y_0$ is Cohen--Macaulay of dimension three. A finite-length module over a three-dimensional Cohen--Macaulay local ring has grade three, so the sheaves $\mathcal{E}\mathit{xt}^i(\cO_Z,\cO_{Y_0})$ vanish for $i\le2$. They are supported on $Z$, so the local-to-global spectral sequence gives $\Ext^i_{Y_0}(\cO_Z,\cO_{Y_0})=0$ for $i\le2$. The sequence $0\to I_Z\xrightarrow{\iota}\cO_{Y_0}\to\cO_Z\to0$ then gives
\[
 \operatorname{Hom}(I_Z,\cO_{Y_0})=H^0(\cO_{Y_0})\,\iota=\C\,\iota,\qquad
 \Ext^1(I_Z,\cO_{Y_0})\simeq H^1(\cO_{Y_0})=0.
\]
Composition with $\iota$ embeds $\End(I_Z)$ in $\operatorname{Hom}(I_Z,\cO_{Y_0})$, so $\End(I_Z)=\C$.

\emph{Points and stabilizers.} For a flat family $\mathcal Z\subset Y_0\times S$ with perfect fibres, the argument of \cref{lem:perf-open} shows that $I_{\mathcal Z}$ is perfect on $Y_0\times S$, so $\Phi$ is defined. If $\varphi\colon I_Z\to I_{Z'}$ is an isomorphism, then $\iota'\varphi=c\,\iota$ with $c\in\C^\times$, so $I_{Z'}=I_Z$ as ideal sheaves and $Z=Z'$. The stabilizer $\mathbb G_m$ of $(Z,L)$ maps isomorphically to $\operatorname{Aut}(I_Z)=\C^\times$. Hence $\Phi$ is representable and universally injective.

\emph{Infinitesimal lifting.} Let $A'\to A$ be a small extension of local Artinian $\C$-algebras with kernel $J$, so $\mathfrak m_{A'}J=0$. Let $Z_A\subset Y_0\times\Spec A$ be a flat lift of $Z$, and let $E'$ be a perfect complex on $Y_0\times\Spec A'$ with $E'|_A\simeq I_{Z_A}$; line bundles on $\Spec A$ are trivial. The triangle $E'\otimes_{A'}J\to E'\to E'|_A$ with $E'\otimes_{A'}J\simeq I_Z\otimes_\C J$ shows that $E'$ is a sheaf flat over $A'$. The obstruction to lifting $\iota_A\colon I_{Z_A}\to\cO_{Y_0\times\Spec A}$ to a morphism $\iota'\colon E'\to\cO_{Y_0\times\Spec A'}$ lies in $\Ext^1(I_Z,\cO_{Y_0})\otimes J=0$. The reduction of $\iota'$ is injective with $A$-flat cokernel, and source and target are $A'$-flat, so by the local criterion of flatness $\iota'$ is injective with $A'$-flat cokernel. Thus $\operatorname{coker}\iota'=\cO_{Z_{A'}}$ for a flat lift $Z_{A'}$ of $Z_A$, and $E'\simeq I_{Z_{A'}}$. Two lifts differ by an element of $\operatorname{Hom}(I_Z,\cO_{Y_0})\otimes J=J\,\iota$, and $\iota'+j\iota=(1+j)\iota'$ because $\mathfrak m_{A'}J=0$. So both lifts have the same image, and $Z_{A'}$ is unique. Automorphisms of deformations are $1+\mathfrak m_A$ on both sides. Hence $\Phi$ induces isomorphisms of deformation functors at all $\C$-points. Since source and target are locally of finite type over $\C$, $\Phi$ is \'etale. A representable, \'etale and universally injective morphism is an open immersion.

\emph{d-critical structure.} By \cite[Thm.~3.18]{BBBBJ}, $t_0(\mM_{Y_0})$ carries the d-critical structure $s$ induced by \cref{thm:tyurin-gluing}(2). The composite $\Psi\colon\Hilb^n_{\perf}(Y_0)\to\Hilb^n_{\perf}(Y_0)\times B\mathbb G_m\to t_0(\mM_{Y_0})$ is smooth of relative dimension one. By the definition of d-critical stacks via smooth atlases \cite[\S2.8]{Joyce}, $\Psi^*s$ is an algebraic d-critical structure on $\Hilb^n_{\perf}(Y_0)$. The Behrend function of a d-critical locus is the intrinsic Behrend function of its underlying scheme, and $\nu_T=(-1)^d\psi^*\nu_X$ for a smooth morphism $\psi\colon T\to X$ of relative dimension $d$ \cite{Behrend}. This gives the sign.
\end{proof}

\subsection{Degree zero: the boundary contributes trivially}
\begin{lemma}[Boundary torus lemma]\label{lem:boundary-torus}
Let $R=\C[x,y,z,w]/(xy)$ and let $I\subset R$ be a monomial ideal with $0<\dim_\C R/I<\infty$. Then $R/I$ has infinite projective dimension over $R$. More precisely, $\operatorname{Tor}^R_{2j}(R/I,R/(y))\neq0$ for every $j\geq1$.
\end{lemma}
\begin{proof}
Since $\operatorname{ann}_R(y)=(x)$ and $\operatorname{ann}_R(x)=(y)$, the module $R/(y)$ has the $2$-periodic free resolution
\[
 \cdots\xrightarrow{\,x\,}R\xrightarrow{\,y\,}R\xrightarrow{\,x\,}R\xrightarrow{\,y\,}R\to R/(y)\to0.
\]
Tensoring with $M=R/I$ gives, for $j\geq1$,
\[
 \operatorname{Tor}^R_{2j}(M,R/(y))=\ker(x|_M)/yM,\qquad
 \operatorname{Tor}^R_{2j-1}(M,R/(y))=\ker(y|_M)/xM.
\]
Because $I$ is monomial, $M$ has a basis of standard monomials $x^ay^bz^cw^d\notin I$ with $ab=0$, and $yM$ is spanned by the standard monomials divisible by $y$. Since $1\notin I$ and $x^N\in I$ for $N\gg0$, there is a largest $a_0\ge0$ with $x^{a_0}\notin I$. Then $x^{a_0}$ is a nonzero element of $\ker(x|_M)$ that is not divisible by $y$, so $x^{a_0}\notin yM$ and $\operatorname{Tor}^R_{2j}(M,R/(y))\neq0$. A module of finite projective dimension has vanishing Tor in large degrees.
\end{proof}

\begin{lemma}[Punctual vanishing on the double locus]\label{lem:punctual}
Let $Y_0=X_0\cup_DX_1$ be a transversal union, $p\in D$ and $k\geq1$. Let $\nu_k$ be the Behrend function of $\Hilb^k_{\perf}(Y_0)$. Then
\[
 \chi\bigl(\Hilb^k_{\perf,p}(Y_0),\nu_k\bigr)=0.
\]
\end{lemma}
\begin{proof}
Let $V=\Spec R$ with $R=\C[x,y,z,w]/(xy)$. By \cref{lem:tyurin-local}(2) the complete local rings of $Y_0$ at $p$ and of $V$ at $0$ are isomorphic. By Artin approximation \cite[Cor.~2.6]{Artin} there are a pointed scheme $(W,w)$ and \'etale maps $(W,w)\to(Y_0,p)$ and $(W,w)\to(V,0)$. An \'etale map that is a closed immersion on a finite subscheme induces an \'etale map of Hilbert schemes near that subscheme \cite[Lemma~4.4]{BFHilb}. These maps preserve perfectness by \cref{lem:perf-open} and restrict to bijections of punctual loci. Behrend functions pull back along \'etale maps. Hence $\chi(\Hilb^k_{\perf,p}(Y_0),\nu_k)=\chi(\Hilb^k_{\perf,0}(V),\nu_V)$, where $\nu_V$ is the Behrend function of $\Hilb^k_{\perf}(V)$.

The torus $T=\mathbb G_m^4$ acts on $V$ by $(x,y,z,w)\mapsto(t_1x,t_2y,t_3z,t_4w)$. It fixes $0$, so it acts on $\Hilb^k(V)$, preserving the open subscheme $\Hilb^k_{\perf}(V)$ and the punctual locus at $0$. Automorphisms of a scheme preserve its Behrend function, so $\nu_V$ is $T$-invariant. For a $\mathbb G_m$-action on a scheme of finite type and an invariant constructible function, the weighted Euler characteristic equals that of the fixed locus, since nontrivial orbits have Euler characteristic zero. Applying this to the four coordinate subgroups in turn gives $\chi(\Hilb^k_{\perf,0}(V),\nu_V)=\chi(\Hilb^k_{\perf,0}(V)^T,\nu_V)$. Distinct monomials of $R$ have distinct $T$-weights, so the $T$-fixed points of $\Hilb^k_0(V)$ are the monomial ideals of colength $k$. By \cref{lem:boundary-torus} none of them is perfect. The fixed locus is empty, and the weighted Euler characteristic vanishes.
\end{proof}

\begin{theorem}[Degree-zero gluing formula]\label{thm:degree-zero}
Let $Y_0=X_0\cup_DX_1$ be a transversal union and let $\nu_n$ be the Behrend function of $\Hilb^n_{\perf}(Y_0)$. Put $M(q)=\prod_{k\geq1}(1-q^k)^{-k}$. Then
\begin{equation}\label{eq:degree-zero-gluing}
 \sum_{n\geq0}\chi\bigl(\Hilb^n_{\perf}(Y_0),\nu_n\bigr)q^n
 =M(-q)^{\chi(X_0\setminus D)}\,M(-q)^{\chi(X_1\setminus D)}
 =M(-q)^{\chi(X_0)+\chi(X_1)-2\chi(D)}.
\end{equation}
If $Y_0$ is of Tyurin type and $H^1(\cO_{Y_0})=0$, the left side is the degree-zero DT-type series of the glued $(-1)$-shifted symplectic moduli of \cref{thm:tyurin-gluing}, by \cref{prop:hilb-dcrit}.
\end{theorem}

\begin{proof}
Write $H_n=\Hilb^n_{\perf}(Y_0)$ and $U=Y_0\setminus D$, a smooth quasi-projective threefold by \cref{lem:tyurin-local}. Every subscheme supported in $U$ is perfect, so $\Hilb^m(U)\subset H_m$ is open. Stratify $H_n=\bigsqcup_{k=0}^nS_k$ by the length $k$ of the part of $Z$ supported on $D$. The union map
\[
 u_k\colon\Hilb^{n-k}(U)\times\Hilb^k_{\perf,D}(Y_0)\longrightarrow S_k,\qquad (Z',Z'')\longmapsto Z'\sqcup Z'',
\]
is a bijective morphism. On pairs of subschemes with disjoint supports the union map $H_{n-k}\times H_k\to H_n$ is \'etale, because deformations of a disjoint union are pairs of deformations and perfectness is local on $Y_0$. Behrend functions are multiplicative for products and pull back along \'etale maps \cite{Behrend}. Hence $u_k^*\nu_n=\nu_{\Hilb^{n-k}(U)}\boxtimes\nu_k$, and
\[
 \chi(S_k,\nu_n)=\chi\bigl(\Hilb^{n-k}(U),\nu\bigr)\cdot\chi\bigl(\Hilb^k_{\perf,D}(Y_0),\nu_k\bigr).
\]

We claim that the second factor vanishes for $k\geq1$. Consider the support map $\sigma\colon\Hilb^k_{\perf,D}(Y_0)\to\Sym^k(D)$ given by the Hilbert--Chow morphism. Over a point $\xi=\sum_jk_j[p_j]$ with distinct $p_j\in D$ and $k_j\geq1$, the union map identifies $\sigma^{-1}(\xi)$ bijectively with $\prod_j\Hilb^{k_j}_{\perf,p_j}(Y_0)$. As before, $\nu_k$ pulls back to $\boxtimes_j\nu_{k_j}$. By \cref{lem:punctual},
\[
 \chi\bigl(\sigma^{-1}(\xi),\nu_k\bigr)=\prod_j\chi\bigl(\Hilb^{k_j}_{\perf,p_j}(Y_0),\nu_{k_j}\bigr)=0.
\]
Pushing forward constructible functions along $\sigma$ therefore gives
\[
 \chi\bigl(\Hilb^k_{\perf,D}(Y_0),\nu_k\bigr)=\chi\bigl(\Sym^k(D),\sigma_*\nu_k\bigr)=0.
\]

Only the stratum $S_0=\Hilb^n(U)$ contributes, so $\chi(H_n,\nu_n)=\chi(\Hilb^n(U),\nu)$. Behrend--Fantechi \cite[Thm.~4.11]{BFHilb} prove $\sum_n\chi(\Hilb^n(U),\nu)q^n=M(-q)^{\chi(U)}$ for every smooth threefold $U$, proper or not. Finally $\chi(U)=\chi(X_0\setminus D)+\chi(X_1\setminus D)$, and $\chi(X_i\setminus D)=\chi(X_i)-\chi(D)$ by additivity of Euler characteristics of complex varieties. The last assertion is \cref{prop:hilb-dcrit}.
\end{proof}

The same argument with the constant function $1$ and Cheah's formula \cite{Cheah} gives $\sum_n\chi(\Hilb^n_{\perf}(Y_0))q^n=M(q)^{\chi(X_0)+\chi(X_1)-2\chi(D)}$.

\begin{corollary}[Comparison with smoothings and the relative theory]\label{cor:degeneration}
Let $\pi\colon\mathcal Y\to C$ be a flat projective morphism from a smooth quasi-projective fourfold to a smooth pointed curve $(C,0)$, smooth over $C\setminus\{0\}$, whose fibre over $0$ is a reduced transversal union $Y_0=X_0\cup_DX_1$. Then for $t\neq0$ near $0$,
\[
 \chi(Y_t)=\chi(X_0)+\chi(X_1)-2\chi(D),
 \qquad
 \sum_n\chi\bigl(\Hilb^n_{\perf}(Y_0),\nu_n\bigr)q^n=\sum_n\chi\bigl(\Hilb^n(Y_t),\nu\bigr)q^n.
\]
If the fibres $Y_t$ are Calabi--Yau threefolds, the right side is the degree-zero DT series $\sum_n\DT_n(Y_t)q^n=M(-q)^{\chi(Y_t)}$. If moreover $D$ is anticanonical in $X_0$ and $X_1$, it equals the product $Z_0(X_0/D)\,Z_0(X_1/D)$ of the degree-zero relative DT series, as in the degree-zero case of the degeneration formula \cite{LW}.
\end{corollary}
\begin{proof}
For $t$ small, $\chi(Y_t)=\chi(Y_0,\psi_\pi\Q)$, the Euler characteristic of the nearby cycles. At points of $Y_0\setminus D$ the fibre is smooth and reduced, so $\pi$ is smooth there and the stalks of $\psi_\pi\Q$ have Euler characteristic one. At $p\in D$, the central fibre is a reduced normal crossing divisor $X_0+X_1$ in the smooth fourfold $\mathcal Y$. Hence there are local coordinates $(u,v,z,w)$ with $X_0=\{u=0\}$, $X_1=\{v=0\}$ and $\pi=uv$ after absorbing a unit into $u$. The Milnor fibre $\{uv=t\}$ is homotopy equivalent to a circle, so its Euler characteristic is zero. Thus $\chi(Y_t)=\chi(Y_0\setminus D)$, and \cref{thm:degree-zero} together with \cite[Thm.~4.11]{BFHilb} applied to $Y_t$ gives the identity of series. For Calabi--Yau fibres, $\DT_n(Y_t)=\chi(\Hilb^n(Y_t),\nu)$ by \cite{Behrend}, and the series is $M(-q)^{\chi(Y_t)}$ \cite{BFHilb,Li06,LP}. The relative degree-zero series is $Z_0(X/S)=M(-q)^{\int_Xc_3(T_X[-S]\otimes K_X[S])}$ \cite{MNOP2,LP}. For anticanonical $S$ the logarithmic canonical bundle $K_X[S]=K_X(S)$ is trivial, and $\int_Xc_3(T_X[-S])=\chi(X\setminus S)$. Hence $Z_0(X_0/D)Z_0(X_1/D)=M(-q)^{\chi(X_0\setminus D)+\chi(X_1\setminus D)}$.
\end{proof}

\begin{example}[Perfect length-two subschemes on the double locus]\label{ex:length-two}
Let $p\in D$ and use the coordinates of \cref{lem:tyurin-local}(2). A length-two subscheme $Z$ supported at $p$ is determined by a tangent direction $[a:b:c:d]\in\PP^3$. Every direction occurs, because $xy$ vanishes to second order at $p$. If $ab\neq0$, the ideal of $Z$ is generated by three linear forms vanishing on $(a,b,c,d)$. They form a system of parameters, hence a regular sequence, in the three-dimensional Cohen--Macaulay ring $\widehat\cO_{Y_0,p}$, so $\cO_Z$ has a Koszul resolution and $Z$ is perfect. If $b=0$, then $y$ acts by zero on $\cO_Z$, and $\operatorname{Tor}^R_{2j-1}(\cO_Z,R/(y))=\cO_Z/x\cO_Z\neq0$ for all $j\ge1$ in the notation of \cref{lem:boundary-torus}; the case $a=0$ is symmetric. Hence
\[
 \Hilb^2_{\perf,p}(Y_0)\simeq\{[a:b:c:d]\in\PP^3:ab\neq0\}\simeq\C^\times\times\A^2,
\]
which has Euler characteristic zero, in accordance with \cref{lem:punctual}. For $ab\neq0$ the derived restrictions of $\cO_Z$ to $X_0$ and $X_1$ are both the skyscraper $\cO_p$. Thus a perfect length-two subscheme on the double locus is one point on each side, glued along $D$. Under \eqref{eq:moduli-gluing} the whole family lies over the single pair $(\cO_p,\cO_p)$ and is described by gluing data along $D$. The normal torus $(x,y)\mapsto(sx,s^{-1}y)$ acts transitively on the coordinate $b/a\in\C^\times$, which no single restriction detects. This is the mechanism behind \cref{lem:punctual}.
\end{example}

\begin{example}[A Tyurin union of quintic type]\label{ex:quintic}
Let $Q\subset\PP^4$ be a smooth quartic threefold, $H$ a general hyperplane, $S=Q\cap H$ the resulting smooth quartic K3 surface, and $C=S\cap\{F=0\}$ for a general quintic $F$. Then $C$ is a smooth curve of degree $20$, and adjunction $K_C=\cO_C(5)$ gives genus $51$. A small resolution of the pencil $\{hq+tF=0\}$ has smooth total space. Its central fibre is a Tyurin-type union of $Q$ and $\mathrm{Bl}_C\PP^3$ along $S$, or of $\mathrm{Bl}_CQ$ and $\PP^3$ for the other small resolution \cite{Lee}, \cite[Prop.~2.10]{KrS}. In the first case
\[
 \chi(Q)+\chi(\mathrm{Bl}_C\PP^3)-2\chi(S)=-56+(4-100)-48=-200,
\]
and in the second $4+(-56-100)-48=-200$. This is the Euler characteristic of the quintic threefold. All components have $H^1(\cO)=0$. \Cref{thm:degree-zero,prop:hilb-dcrit} give
\[
 \sum_{n\geq0}\chi\bigl(\Hilb^n_{\perf}(Y_0),\nu_n\bigr)q^n=M(-q)^{-200},
\]
the degree-zero DT series of the quintic, computed on the singular fibre as a DT-type count of the derived Lagrangian intersection.
\end{example}

\begin{remark}[Scope]\label{rem:tyurin-scope}
The perfect Hilbert schemes are not proper. For instance $\Hilb^1_{\perf}(Y_0)=Y_0\setminus D$, since a point of $D$ is not perfect. Thus \cref{thm:degree-zero} is a statement about weighted Euler characteristics in the sense of \cref{sec:intro-conventions}, not about virtual degrees, and \cref{cor:degeneration} is not a consequence of deformation invariance. For curve classes, perfectness on $Y_0$ imposes a matching condition along $D$. Near $p\in D$ the curve $\{z=w=0\}=C_0\cup C_1$, with $C_i\subset X_i$ meeting $D$ transversally at $p$, is perfect because $z,w$ is a regular sequence, whereas $C_0$ alone is not: $\operatorname{Tor}^R_{2j-1}(\cO_{C_0},R/(y))=\cO_{C_0}/x\cO_{C_0}\neq0$. For degenerations with a torus action, \cref{sec:toric} proves the curve-class comparison with $Y_t$ equivariantly; without a torus we make no claim about curve classes. In the terminology of \cref{sec:bv}, \cref{thm:degree-zero} says that in degree zero the glued partition function is the product of the two bulk partition functions: the boundary sector contributes trivially because of the normal torus symmetry. This symmetry preserves the local smoothing $xy=t$.
\end{remark}

\section{Curve classes in toric degenerations}\label{sec:toric}

\Cref{rem:tyurin-scope} explains why \cref{thm:degree-zero} does not formally extend to curve classes: perfectness imposes a matching condition along $D$, and the perfect Hilbert schemes are not proper. In this section we prove the curve-class comparison, equivariantly, for degenerations with a torus action. The torus reduces the comparison to fixed points, and three facts make it work. The torus-fixed perfect subschemes of $Y_0$ are exactly those that cross $D$ straight (\cref{lem:straight}). Over the base of the degeneration, the torus-fixed locus of the relative Hilbert scheme is \'etale at these subschemes, while every other torus-fixed subscheme of $Y_0$ is an isolated point of it (\cref{prop:etale}). Finally, virtual tangent spaces are constant in the resulting families by base change (\cref{prop:tangent-invariance}). No vertex calculation is needed.

For a torus $T$ we write the character lattice $X(T)$ additively and $[w]$ for the class of $w\in X(T)$ in the group ring $\mathbb Z[X(T)]$. For a complex $E$ of $T$-representations with finite-dimensional total cohomology, $\chi_T(E)=\sum_i(-1)^i[H^i(E)]$. For $V=\sum_wm_w[w]\in\mathbb Z[X(T)]$ with $m_0=0$ we put $e(V)=\prod_wc_1(w)^{m_w}$, an element of the fraction field of $H^*_T(\mathrm{pt};\Q)$, where $c_1(w)$ is the linear form defined by $w$.

\subsection{Toric two-component degenerations}
\begin{definition}\label{def:toric-degeneration}
A \emph{toric two-component degeneration} is a $\Tt$-equivariant morphism $\pi\colon\cW\to\A^1$, where $\cW$ is a smooth quasi-projective toric fourfold with dense torus $\Tt$, and $\Tt$ acts on $\A^1$ through a primitive character $\chi_\pi$, such that:
\begin{enumerate}
\item the fibre $Y_0=\pi^{-1}(0)$ is reduced with exactly two irreducible components $X_0,X_1$, and $D=X_0\cap X_1$ is nonempty;
\item[(P)] for every $T$-fixed point and every proper $T$-invariant curve $C$ of $Y=\pi^{-1}(1)$, the closure of $\Tt\cdot C$ in $\cW$ is proper over $\A^1$.
\end{enumerate}
Here $T=\ker\chi_\pi$ is a three-dimensional torus acting on all fibres. We fix a cocharacter $\lambda\colon\mathbb G_m\to\Tt$ with $\chi_\pi\circ\lambda=\mathrm{id}$, so that $\Tt\cdot C=\bigcup_{s\in\mathbb G_m}\lambda(s)C$.
\end{definition}

Condition (P) holds if $\pi$ is proper. In local Calabi--Yau examples it is checked on the finitely many proper torus-invariant curves and fixed points; see \cref{ex:conifold}.

\begin{lemma}[Structure]\label{lem:toric-structure}
Let $\pi\colon\cW\to\A^1$ be a toric two-component degeneration.
\begin{enumerate}
\item $\pi$ is flat. For $s\neq0$, $\lambda(s)$ restricts to a $T$-equivariant isomorphism $Y\to Y_s=\pi^{-1}(s)$, and $Y$ is a smooth toric threefold with dense torus $T$.
\item $X_0$, $X_1$ are smooth toric threefolds and $D$ is a smooth toric surface, all with $T$ acting with a dense orbit, and $Y_0=X_0\cup_DX_1$ is a transversal union (\cref{def:tyurin}). The $T$-orbits in $Y_0$ are $\Tt$-orbits; in particular the $T$-fixed points of $D$ are $\Tt$-fixed points of $\cW$.
\item Let $U\subset\cW$ be the $\Tt$-invariant affine open set of a cone of the fan of $\cW$, with $U\cap Y_0\neq\emptyset$, and let $S_U\subset X(T)$ be the set of $T$-weights of $\cO(U)$. For every $\mu\in S_U$, the weight space $\cO(U)_\mu$ is a free $\C[t]$-module of rank one generated by a monomial $e_\mu$, where $t=\pi^*t$. Moreover $e_\mu e_\nu=t^{c(\mu,\nu)}e_{\mu+\nu}$ with $c(\mu,\nu)\geq0$, and $c=0$ if $U\cap D=\emptyset$.
\item Every $T$-fixed point $p\in D$ has such a neighbourhood $U_p\simeq\Spec\C[u,v,z_1,z_2]$ with $\pi=uv$, $X_0\cap U_p=\{v=0\}$ and $X_1\cap U_p=\{u=0\}$, on which $T$ acts on $u,v,z_1,z_2$ with weights $a,-a,b,c$ for a basis $a,b,c$ of $X(T)$.
\end{enumerate}
\end{lemma}

\begin{proof}
We use the dictionary between toric varieties and fans \cite{CLS}. Let $\widetilde N$ and $\widetilde M$ be the cocharacter and character lattices of $\Tt$, $\Sigma$ the fan of $\cW$, $u_\rho$ the primitive generator of a ray $\rho$, and $m_\pi\in\widetilde M$ the character $\chi_\pi$. Then $\pi=\chi^{m_\pi}$, and $h=\langle m_\pi,-\rangle$ is nonnegative on the support of $\Sigma$. The divisor of $\pi$ is $\sum_\rho h(u_\rho)D_\rho$. Hence condition (1) of \cref{def:toric-degeneration} says that exactly two rays $\rho_0,\rho_1$ have $h(u_{\rho_i})>0$, that $h(u_{\rho_i})=1$ and $X_i=D_{\rho_i}$, and that $\tau=\operatorname{cone}(\rho_0,\rho_1)\in\Sigma$.

(1) Since $\cW$ is integral and $\pi$ is dominant onto a smooth curve, $\pi$ is flat. As $\chi_\pi\circ\lambda=\mathrm{id}$ and $\lambda$ commutes with $T$, $\lambda(s)$ maps $Y$ onto $Y_s$ $T$-equivariantly. Thus the fibres over $\mathbb G_m$ are isomorphic, and they are smooth by generic smoothness. On a divisor $D_\rho$ with $h(u_\rho)=0$ the function $t$ is a nonconstant character, and $t=0$ on $X_0\cup X_1$; so $Y$ meets the toric boundary in dimension at most two. Hence every component of the Cartier divisor $Y$ meets the dense orbit of $\Tt$, in which $Y$ cuts out a coset of $T$. This coset is connected because $\chi_\pi$ is primitive, so $Y$ is the closure of a free $T$-orbit, and it is a smooth toric threefold.

(2) Torus-invariant prime divisors of a smooth toric variety and their transversal intersections are smooth toric varieties, and the toric boundary is a simple normal crossing divisor. Thus $X_i=V(\rho_i)$ and $D=V(\tau)$ are smooth, $D=X_0\cap X_1$ scheme-theoretically, and $Y_0$ is a transversal union. The cocharacter lattice of $T$ is $\ker h$, and $\widetilde N=\ker h\oplus\mathbb Zu_{\rho_i}$ because $h(u_{\rho_i})=1$. Hence $T$ maps isomorphically onto the dense torus of $X_i$, and onto the dense torus of $D$. In particular the $T$-orbits in $Y_0$ are $\Tt$-orbits, and a $T$-fixed point of $D$ is a zero-dimensional $\Tt$-orbit.

(3) Let $U=U_\sigma$. Then $\cO(U)$ has basis $\chi^m$, $m\in\sigma^\vee\cap\widetilde M$, and the $T$-weight of $\chi^m$ is the class of $m$ in $X(T)=\widetilde M/\mathbb Zm_\pi$. Since $U$ meets $Y_0$, $\sigma$ contains $\rho_0$ or $\rho_1$, and $h$ vanishes on its other rays. Therefore $m+km_\pi\in\sigma^\vee$ if and only if $k\geq k_0(m)=\max\{-\langle m,u_{\rho_i}\rangle:\rho_i\subset\sigma\}$. So the weight space of the class $\mu$ of $m$ is $\C[t]\,e_\mu$ with $e_\mu=\chi^{m+k_0(m)m_\pi}$, and $e_\mu e_\nu$, which lies in this rank-one module for $\mu+\nu$, is $t^ce_{\mu+\nu}$ with $c\geq0$. If $\sigma$ contains only $\rho_i$, then $e_\mu$ is characterized by $\langle m,u_{\rho_i}\rangle=0$, which is preserved by products, so $c=0$.

(4) Let $p$ correspond to the four-dimensional cone $\sigma\supset\tau$, which is smooth, and let $u,v,z_1,z_2$ be the characters dual to the basis $u_{\rho_1},u_{\rho_0},n_1,n_2$ of $\widetilde N$ formed by its primitive generators. Then $\pi=\chi^{m_\pi}=uv$ because $h(n_1)=h(n_2)=0$, $X_0=V(\rho_0)=\{v=0\}$ and $X_1=\{u=0\}$. In $\widetilde M$ we have $m_\pi=u+v$, so the classes of $u,z_1,z_2$ form a basis of $X(T)$, and the class of $v$ is $-a$, where $a$ is that of $u$.
\end{proof}

For a quasi-projective scheme $Y'$ let $\Hilb(Y')$ be the Hilbert scheme of proper closed subschemes of dimension at most one. Let $\Hilb_{\perf}(Y')\subset\Hilb(Y')$ be the open subscheme of subschemes with perfect ideal sheaf; it is open by the argument of \cref{lem:perf-open}, which only uses that the universal subscheme is proper over the Hilbert scheme. If $T$ acts on $Y'$, we write $\Hilb(Y')^T$ for the set of $T$-fixed points. For a proper subscheme $Z\subset\cW$ of dimension at most one put $\chi(Z)=\chi(\cO_Z)$, and let $\beta_Z\in\operatorname{Hom}(\operatorname{Pic}\cW,\mathbb Z)$, $\beta_Z(L)=\chi(\cO_Z\otimes L)-\chi(\cO_Z)$, be its degree class. Both are constant in flat proper families.

Let $Y'$ be one of the $T$-invariant subschemes $Y_s$, $X_i$, $D$ of $\cW$, and let $Z\subset Y'$ be a proper $T$-invariant subscheme with perfect ideal sheaf. The trace splits $\RHom(I_Z,I_Z)=\cO_{Y'}\oplus\RHom(I_Z,I_Z)_0$, compatibly with derived pullback. The cohomology sheaves of $\RHom(I_Z,I_Z)_0$ are coherent and supported on $Z$, so we may define
\begin{equation}\label{eq:VZ}
 V_{Y'}(Z)=-\chi_T\bigl(\RG(Y',\RHom(I_Z,I_Z)_0)\bigr)\in\mathbb Z[X(T)].
\end{equation}
If $Y'$ is a smooth toric threefold and $Z$ is $T$-fixed, $V_{Y'}(Z)=[\Ext^1(I_Z,I_Z)_0]-[\Ext^2(I_Z,I_Z)_0]$ is the virtual tangent space of \cite[\S4.6]{MNOP1}, and it has no zero weight \cite[\S4.5]{MNOP1}. Both statements may be checked on a smooth projective toric compactification of $Y'$, which does not change $\RHom(I_Z,I_Z)_0$. The \emph{equivariant DT series} of $Y$ is the localization sum of \cite[\S4]{MNOP1},
\begin{equation}\label{eq:ZT}
 Z^T(Y)=\sum_{Z\in\Hilb(Y)^T}q^{\chi(Z)}Q^{\beta_Z}\,e\bigl(-V_Y(Z)\bigr).
\end{equation}
Its analogue on the central fibre is
\begin{equation}\label{eq:ZTperf}
 Z^T_{\perf}(Y_0)=\sum_{Z\in\Hilb_{\perf}(Y_0)^T}q^{\chi(Z)}Q^{\beta_Z}\,e\bigl(-V_{Y_0}(Z)\bigr),
\end{equation}
which is well defined by \cref{thm:toric-gluing}. Note that $e(-V_{Y'}(Z))$ is the Euler class of the virtual representation $\RG(\RHom(I_Z,I_Z)_0)$; for smooth $Y'$ it is $e(\Ext^2_0)/e(\Ext^1_0)$.

\subsection{Torus-fixed perfect subschemes}
Let $p\in D$ be $T$-fixed and $R=\cO(U_p\cap Y_0)=\C[u,v,z_1,z_2]/(uv)$, in the coordinates of \cref{lem:toric-structure}(4). The monomials $u^iz^m$ ($i\geq0$) and $v^jz^m$ ($j\geq1$), $m\in\mathbb N^2$, form a basis of $R$ consisting of weight vectors with pairwise distinct weights. Hence every $T$-invariant ideal of $R$ is spanned by monomials.

\begin{lemma}[Straight crossings]\label{lem:straight}
Let $Z\subset Y_0$ be a proper $T$-invariant closed subscheme of dimension at most one, and for every $T$-fixed point $p\in D$ let $I_p\subset R$ be the ideal of $Z\cap U_p$. Then $I_Z$ is perfect if and only if, for every $T$-fixed point $p\in D$,
\begin{equation}\label{eq:straight}
 I_p=J_p\,R\qquad\text{for an ideal }J_p\subset\C[z_1,z_2].
\end{equation}
In this case each $J_p$ is a monomial ideal, of finite colength or equal to $\C[z_1,z_2]$; the scheme-theoretic intersection $\xi_Z=Z\cap D$ is finite, with $\xi_Z\cap U_p=\Spec\C[z_1,z_2]/J_p$; and for $k>0$ and $i=0,1$,
\[
 \operatorname{Tor}^{\cO_{Y_0}}_k(\cO_Z,\cO_{X_i})=0,\qquad
 \operatorname{Tor}^{\cO_{X_i}}_k(\cO_{Z\cap X_i},\cO_D)=0.
\]
\end{lemma}

We then say that $Z$ \emph{crosses $D$ straight}. Near $p$ such a $Z$ is the union of the cylinders $\A^1_u\times\Spec\C[z]/J_p\subset X_0$ and $\A^1_v\times\Spec\C[z]/J_p\subset X_1$, which have the same cross-section and are glued along $D$. \Cref{lem:boundary-torus} is the case of a finite subscheme supported at $p$, for which \eqref{eq:straight} forces $I_p=R$.

\begin{proof}
Put $M=R/I_p$. Since $\operatorname{ann}_R(u)=(v)$ and $\operatorname{ann}_R(v)=(u)$, the module $R/(u)$ has the $2$-periodic free resolution $\cdots\xrightarrow{u}R\xrightarrow{v}R\xrightarrow{u}R\to R/(u)\to0$. Hence for $j\geq1$
\[
 \operatorname{Tor}^R_{2j-1}(M,R/(u))=\ker(u|_M)/vM,\qquad
 \operatorname{Tor}^R_{2j}(M,R/(u))=\ker(v|_M)/uM.
\]
Suppose that $I_Z$, equivalently $\cO_Z$, is perfect. Then $M$ has finite projective dimension at every prime of $R$, at most three by the Auslander--Buchsbaum formula. So $\operatorname{Tor}^R_k(M,-)=0$ for $k>3$, and therefore $\ker(u|_M)=vM$. Suppose that $u^iz^m\in I_p$ with $i\geq1$ and $z^m\notin I_p$, and take $i$ minimal. Then $e=u^{i-1}z^m$ is a monomial not in $I_p$ with $ue=0$ in $M$. The submodule $vM$ is spanned by the monomials not in $I_p$ that are divisible by $v$, and $e$ is not divisible by $v$. Since the monomials not in $I_p$ form a basis of $M$, $e\notin vM$, a contradiction. The case of $v^jz^m\in I_p$ is symmetric. Hence $I_p$ is generated by monomials in $z_1,z_2$, which is \eqref{eq:straight} with $J_p=I_p\cap\C[z_1,z_2]$.

Conversely, assume \eqref{eq:straight} for all $p$. The ring $R$ is a free $\C[z_1,z_2]$-module, so a finite free resolution of $\C[z_1,z_2]/J_p$ induces one of $R/J_pR$. Since $Z\cap U_p\simeq\Spec(\C[u,v]/(uv))\times\Spec\C[z_1,z_2]/J_p$ has dimension at most one, the monomial ideal $J_p$ has finite colength or is the unit ideal, and $Z\cap D\cap U_p\subset\{p\}$. Every irreducible component of the closed, proper, $T$-invariant set $Z\cap D$ is $T$-invariant and contains a $T$-fixed point $p$ by Borel's fixed point theorem; since $Z\cap D\cap U_p\subset\{p\}$, it equals $\{p\}$. Thus $Z\cap D$ consists of $T$-fixed points, near which $\cO_Z$ is perfect, and $\cO_Z$ is perfect on the smooth part $Y_0\setminus D$. Finally, near $p$ we have $\cO_Z=\C[u,v]/(uv)\otimes_\C\C[z]/J_p$, on which $\ker(u)=v\cO_Z$ and $\ker(v)=u\cO_Z$. The periodic resolutions of $\cO_{X_0}=R/(v)$ and $\cO_{X_1}=R/(u)$ therefore give the vanishing of $\operatorname{Tor}^R_k(\cO_Z,\cO_{X_i})$ for $k>0$. Near $p$ we also have $\cO_{Z\cap X_0}=\C[u]\otimes\C[z]/J_p$, on which the equation $u$ of $D$ is a nonzerodivisor, and similarly for $X_1$. Away from the $T$-fixed points of $D$, $Z$ does not meet $D$.
\end{proof}

\subsection{Equivariant deformations over the base}
\begin{lemma}\label{lem:equivariant-deformations}
Let $U$ be as in \cref{lem:toric-structure}(3) and let $Z_0\subset U\cap Y_0$ be a $T$-invariant closed subscheme. Let $W_0\subset S_U$ be the set of weights $\mu$ with $e_\mu|_{Y_0}\in I_{Z_0}$. Let $A$ be a local Artinian $\C$-algebra, $t_A\in\mathfrak m_A$, and $U_A=U\times_{\A^1}\Spec A$, where $t\mapsto t_A$.
\begin{enumerate}
\item There is at most one $T$-invariant closed subscheme $\cZ_A\subset U_A$, flat over $A$, with closed fibre $Z_0$. Its ideal is $\bigoplus_{\mu\in W_0}A\,e_\mu$.
\item If $W_0+S_U\subset W_0$, then such a $\cZ_A$ exists for all $(A,t_A)$. This condition holds if $U\cap D=\emptyset$.
\item If $U=U_p$ for a $T$-fixed point $p\in D$, then $W_0+S_U\subset W_0$ if and only if $I_{Z_0}$ satisfies \eqref{eq:straight}. If it does not, then no $\cZ_A$ exists when $t_A\neq0$.
\end{enumerate}
\end{lemma}
\begin{proof}
By \cref{lem:toric-structure}(3), $\cO(U_A)=\bigoplus_{\mu\in S_U}A\,e_\mu$, and $T$ acts $A$-linearly on $Ae_\mu$ through $\mu$. A $T$-invariant ideal $I_A$ is the sum of its weight components $J_\mu e_\mu$, $J_\mu\subset A$. The quotient $\bigoplus_\mu(A/J_\mu)e_\mu$ is $A$-flat if and only if each $A/J_\mu$ is. A finitely generated flat module over a local Artinian ring is free, so $J_\mu\in\{0,A\}$. Reducing modulo $\mathfrak m_A$ shows that $J_\mu=A$ if and only if $\mu\in W_0$, which proves (1). The submodule $\bigoplus_{\mu\in W_0}Ae_\mu$ is an ideal if and only if, for all $\mu\in W_0$ and $\nu\in S_U$, either $t_A^{c(\mu,\nu)}=0$ or $\mu+\nu\in W_0$; its quotient is free over $A$. This gives (2). If $U\cap D=\emptyset$, then $c=0$, and the condition says that $I_{Z_0}$ is an ideal.

In (3), $S_U=\mathbb Za\oplus\mathbb Nb\oplus\mathbb Nc$, and for $\mu=ka+m_1b+m_2c$ we have $e_\mu=u^kz^m$ if $k\geq0$ and $e_\mu=v^{-k}z^m$ if $k<0$. The condition $W_0+S_U\subset W_0$ says that $W_0=\mathbb Za\oplus W'$ with $W'+\mathbb N^2\subset W'$, which is \eqref{eq:straight}. If \eqref{eq:straight} fails, then, up to exchanging $u$ and $v$, there is a monomial $u^iz^m\in I_{Z_0}$ with $i\geq1$ and $u^{i-1}z^m\notin I_{Z_0}$. For its weight $\mu$ and $\nu=-a$ we have $e_\mu e_\nu=u^iz^m\cdot v=t\,u^{i-1}z^m$, so $c(\mu,\nu)=1$ and $\mu+\nu\notin W_0$. Hence for $t_A\neq0$ the module in (1) is not an ideal.
\end{proof}

Let $\cH\to\A^1$ be the relative Hilbert scheme of $\pi$: for an $\A^1$-scheme $S$, $\cH(S)$ is the set of closed subschemes of $\cW\times_{\A^1}S$ that are flat and proper over $S$, with fibres of dimension at most one. It is an open subscheme of the relative Hilbert scheme of a projective compactification of $\cW$ over $\A^1$, so it is a scheme locally of finite type over $\A^1$, and its fibre over $s$ is $\Hilb(Y_s)$. The invariants $\chi$ and $\beta$ are locally constant on $\cH$, and each part $\cH_{n,\beta}$ is quasi-projective over $\A^1$. The torus $\Tt$ acts on $\cH$, compatibly with its action on $\A^1$. Let $\cH^T\subset\cH$ be the fixed-point scheme of $T$, which is closed and represents $T$-invariant families \cite[Prop.~A.8.10(1)]{CGP}. Since $T$ acts trivially on $\A^1$, $\cH^T$ is an $\A^1$-scheme; we write $\cH^T_s$ for its fibres and $\cH^T_{\mathbb G_m}=\cH^T\times_{\A^1}\mathbb G_m$.

\begin{proposition}[Fixed loci over the base]\label{prop:etale}
Let $\pi\colon\cW\to\A^1$ be a toric two-component degeneration.
\begin{enumerate}
\item The morphism $\mathbb G_m\times\cH^T_1\to\cH^T_{\mathbb G_m}$, $(s,Z)\mapsto\lambda(s)Z$, is an isomorphism, and $\cH^T_1\cap\cH_{n,\beta}$, the set $\Hilb(Y)^T$ in class $(n,\beta)$, is a finite reduced scheme.
\item Let $Z_0\in\cH^T_0$. If $I_{Z_0}$ is perfect, then $\cH^T\to\A^1$ is \'etale at $Z_0$. If $I_{Z_0}$ is not perfect, then $Z_0$ is an isolated reduced point of $\cH^T$.
\end{enumerate}
\end{proposition}
\begin{proof}
(1) By \cref{lem:toric-structure}(1), $(s,Z)\mapsto\lambda(s)Z$ is a $T$-equivariant isomorphism $\mathbb G_m\times\cH_1\to\cH\times_{\A^1}\mathbb G_m$; its inverse sends $Z\subset Y_s$ to $(s,\lambda(s)^{-1}Z)$. Restricting to $T$-fixed points gives the first claim. The Zariski tangent space of $\cH^T_1$ at $Z$ is $\operatorname{Hom}(I_Z,\cO_Z)^T$. On a $T$-invariant affine chart of the smooth toric variety $Y$ the weight spaces of the coordinate ring are one-dimensional. So $I_Z$ is generated by monomials there, and a $T$-invariant homomorphism $I_Z\to\cO_Z$ maps a monomial $x^m\in I_Z$ to the weight space of $\cO_Z$ spanned by the image of $x^m$, which is zero. Hence $\operatorname{Hom}(I_Z,\cO_Z)^T=0$, and $\cH^T_1$ is reduced and zero-dimensional. Each $\cH^T_1\cap\cH_{n,\beta}$ is of finite type, hence finite.

(2) For a local Artinian $\C$-algebra $A$, a morphism $\Spec A\to\cH^T$ sending the closed point to $Z_0$ is a pair $(t_A,\cZ_A)$. Here $t_A\in\mathfrak m_A$, and $\cZ_A\subset\cW\times_{\A^1}\Spec A$ is a $T$-invariant closed subscheme, flat over $A$, with closed fibre $Z_0$; properness is automatic. The scheme $\cW\times_{\A^1}\Spec A$ has the underlying space of $Y_0$. It is covered by the sets $U_A$ for the charts $U$ of \cref{lem:toric-structure}(3) meeting $Y_0$, and $U_A\cap U'_A=(U\cap U')_A$ is either empty or of the same form. By \cref{lem:equivariant-deformations}(1), local deformations are unique, so they glue whenever they exist. Suppose $I_{Z_0}$ is perfect. If $U\cap D=\emptyset$, local deformations exist by \cref{lem:equivariant-deformations}(2), and if $U=U_p$, by \cref{lem:straight} and \cref{lem:equivariant-deformations}(3). If $U$ meets $D$ but contains no $T$-fixed point of $D$, then $Z_0\cap U=\emptyset$: a nonempty $T$-invariant closed subset of $U\cap Y_0$ is $\Tt$-invariant by \cref{lem:toric-structure}(2), so it contains the closed $\Tt$-orbit of $U$, which lies in $D$ and is not a point, whereas $Z_0\cap D$ consists of $T$-fixed points by \cref{lem:straight}. So local deformations exist for all $(A,t_A)$. Thus $(t_A,\cZ_A)\mapsto t_A$ identifies the deformation functor of $\cH^T$ at $Z_0$ with $A\mapsto\mathfrak m_A=\operatorname{Hom}(\C[[t]],A)$. Hence $\widehat\cO_{\A^1,0}\to\widehat\cO_{\cH^T,Z_0}$ is an isomorphism, and $\cH^T\to\A^1$ is \'etale at $Z_0$. If $I_{Z_0}$ is not perfect, then \eqref{eq:straight} fails at some $p$ by \cref{lem:straight}. By \cref{lem:equivariant-deformations}(3) there is no deformation with $t_A\neq0$, and for $t_A=0$ the trivial deformation is the only one. So $\widehat\cO_{\cH^T,Z_0}=\C$.
\end{proof}

\subsection{Specialization of fixed points}
\begin{proposition}[Specialization]\label{prop:specialization}
For $Z\in\Hilb(Y)^T$, the orbit map $\mathbb G_m\to\cH$, $s\mapsto\lambda(s)Z$, extends uniquely to a morphism $\sigma_Z\colon\A^1\to\cH$. Put $\operatorname{sp}(Z)=\sigma_Z(0)$. Then $\operatorname{sp}(Z)\in\Hilb_{\perf}(Y_0)^T$, $\chi$ and $\beta$ are preserved, and
\[
 \operatorname{sp}\colon\Hilb(Y)^T\longrightarrow\Hilb_{\perf}(Y_0)^T
\]
is a bijection.
\end{proposition}
\begin{proof}
Let $\cZ^\circ\subset\cW\times_{\A^1}\mathbb G_m$ be the image of $\mathbb G_m\times Z$ under $(s,y)\mapsto\lambda(s)y$. It is a closed subscheme flat over $\mathbb G_m$. Let $\cZ\subset\cW$ be its scheme-theoretic closure. Then $\cO_\cZ$ has no $t$-torsion, so $\cZ$ is flat over $\A^1$, and $\cZ$ is $T$-invariant. The support of $Z$ is a proper $T$-invariant closed subset of dimension at most one of the toric variety $Y$, hence a union of $T$-fixed points and proper $T$-invariant curves. By (P) the support of $\cZ$ lies in a closed subset that is proper over $\A^1$, so $\cZ$ is proper over $\A^1$. Thus $\cZ$ defines $\sigma_Z$, which is unique because $\cH\to\A^1$ is separated, and $\operatorname{sp}(Z)=\cZ\cap Y_0$ is $T$-invariant. Because $\cZ$ is flat over $\A^1$, $\operatorname{Tor}_k^{\cO_\cW}(\cO_\cZ,\cO_{Y_0})=0$ for $k>0$, so $Li_0^*I_\cZ\simeq I_{\operatorname{sp}(Z)}$ for the inclusion $i_0\colon Y_0\hookrightarrow\cW$. Since $\cW$ is smooth, $I_\cZ$ is perfect, and hence so is $I_{\operatorname{sp}(Z)}$. The invariants $\chi$ and $\beta$ are constant in the flat proper family $\cZ$.

\emph{Injectivity.} Suppose $\operatorname{sp}(Z)=\operatorname{sp}(Z')=Z_0$. By \cref{prop:etale}(2), $Z_0$ has an open neighbourhood $V$ in $\cH^T$ which is \'etale over $\A^1$. The sections $\sigma_Z,\sigma_{Z'}$ of $\cH^T\to\A^1$ map a neighbourhood of $0$ into $V$ and agree at $0$. Since $V\to\A^1$ is unramified, its diagonal is an open immersion, so $\sigma_Z=\sigma_{Z'}$ near $0$. Hence $\lambda(s)Z=\lambda(s)Z'$ for some $s\neq0$, and $Z=Z'$.

\emph{Surjectivity.} Let $Z_0\in\Hilb_{\perf}(Y_0)^T$. By \cref{prop:etale}(2), $Z_0$ has an open neighbourhood $C$ in $\cH^T$ which is a smooth irreducible curve \'etale over $\A^1$. Its open subset $C\cap\cH^T_{\mathbb G_m}$ is nonempty and irreducible, so by \cref{prop:etale}(1) it lies in a single orbit $\lambda(\mathbb G_m)Z$ with $Z\in\Hilb(Y)^T$. The image $\sigma_Z(\A^1)$ is closed in $\cH$ and contains this orbit, hence its closure, hence $Z_0$. Since $\sigma_Z(\A^1)$ meets $\cH_0$ only in $\operatorname{sp}(Z)$, we get $Z_0=\operatorname{sp}(Z)$.
\end{proof}

\begin{proposition}[Invariance of virtual tangent spaces]\label{prop:tangent-invariance}
For $Z\in\Hilb(Y)^T$ we have $V_{Y_0}(\operatorname{sp}Z)=V_Y(Z)$ in $\mathbb Z[X(T)]$.
\end{proposition}
\begin{proof}
Let $\cZ$ be as in the proof of \cref{prop:specialization} and $F=\RHom(I_\cZ,I_\cZ)_0$. This is a $\Tt$-equivariant perfect complex on $\cW$ whose cohomology sheaves are coherent and supported on $\cZ$. They are therefore modules over $\cO_\cW/I_\cZ^k$ for some $k$, and $\Spec\cO_\cW/I_\cZ^k$ is proper over $\A^1$. Hence $E=R\pi_*F$ has coherent cohomology, and since $\A^1$ is regular, $E$ is perfect. As $T$ acts trivially on $\A^1$, $E=\bigoplus_\mu E_\mu$ splits into finitely many weight components, each a perfect complex on $\A^1$. Since $\pi$ is flat, base change for the Tor-independent square formed by $j_s\colon Y_s\hookrightarrow\cW$ and $i_s\colon\{s\}\hookrightarrow\A^1$ gives $Li_s^*E\simeq\RG(Y_s,Lj_s^*F)$. The Tor vanishing in the proof of \cref{prop:specialization} gives $Lj_s^*F\simeq\RHom(I_{\cZ_s},I_{\cZ_s})_0$. The Euler characteristic of $Li_s^*E_\mu$ is the rank of $E_\mu$, independent of $s$. Comparing $s=0$ and $s=1$ gives the claim, since $\cZ_1=Z$ and $\cZ_0=\operatorname{sp}Z$.
\end{proof}

\subsection{The gluing theorem}
For a smooth toric threefold $X$ containing $D$ as a torus-invariant divisor, we say that a closed subscheme $W\subset X$ is \emph{normal to $D$} if $\operatorname{Tor}^{\cO_X}_1(\cO_W,\cO_D)=0$, that is, if a local equation of $D$ is a nonzerodivisor on $\cO_W$. For a $T$-fixed finite subscheme $\xi\subset D$ put
\[
 Z^\pitchfork(X,D;\xi)=\sum_Wq^{\chi(W)}Q^{\beta_W}\,e\bigl(-V_X(W)\bigr),
\]
where the sum runs over the $T$-fixed proper subschemes $W\subset X$ of dimension at most one that are normal to $D$ and satisfy $W\cap D=\xi$. Let $\ell(\xi)$ be the length of $\xi$ and $T_\xi\Hilb(D)$ the tangent space at $\xi$ of the Hilbert scheme of points of $D$.

\begin{theorem}[Toric curve-class gluing]\label{thm:toric-gluing}
Let $\pi\colon\cW\to\A^1$ be a toric two-component degeneration, $Y=\pi^{-1}(1)$, and $Y_0=X_0\cup_DX_1$.
\begin{enumerate}
\item Specialization is a bijection $\Hilb(Y)^T\to\Hilb_{\perf}(Y_0)^T$ that preserves $\chi$, $\beta$ and the virtual tangent space $V$. The $T$-fixed perfect subschemes of $Y_0$ are exactly the $T$-fixed subschemes that cross $D$ straight. Consequently
\[
 Z^T(Y)=Z^T_{\perf}(Y_0).
\]
\item Let $Z\in\Hilb_{\perf}(Y_0)^T$, $Z_i=Z\cap X_i$ and $\xi=Z\cap D$. Then
\begin{gather*}
 V_{Y_0}(Z)=V_{X_0}(Z_0)+V_{X_1}(Z_1)-[T_\xi\Hilb(D)],\\
 \chi(Z)=\chi(Z_0)+\chi(Z_1)-\ell(\xi),\qquad
 \beta_Z=\beta_{Z_0}+\beta_{Z_1}.
\end{gather*}
The map $Z\mapsto(Z_0,Z_1)$ is a bijection from $\Hilb_{\perf}(Y_0)^T$ onto the set of pairs of $T$-fixed proper subschemes $W_i\subset X_i$ of dimension at most one which are normal to $D$ and satisfy $W_0\cap D=W_1\cap D$. Consequently
\begin{equation}\label{eq:toric-gluing}
 Z^T(Y)=\sum_{\xi\in\Hilb(D)^T}q^{-\ell(\xi)}\,e\bigl(T_\xi\Hilb(D)\bigr)\,Z^\pitchfork(X_0,D;\xi)\,Z^\pitchfork(X_1,D;\xi).
\end{equation}
\end{enumerate}
\end{theorem}

\begin{proof}
(1) The bijection and the preservation of $\chi$ and $\beta$ are \cref{prop:specialization}, and the equality of virtual tangent spaces is \cref{prop:tangent-invariance}. In particular $V_{Y_0}(Z)$ has no zero weight, so \eqref{eq:ZTperf} is defined and agrees with \eqref{eq:ZT} term by term. The description of the perfect fixed subschemes is \cref{lem:straight}.

(2) Let $j_i\colon X_i\hookrightarrow Y_0$ and $j_D\colon D\hookrightarrow Y_0$ be the inclusions. By \cref{lem:straight}, $Lj_i^*\cO_Z=\cO_{Z_i}$ and $\cO_{Z_0}\otimes^{\mathbf L}_{\cO_{X_0}}\cO_D=\cO_\xi$, hence $Lj_i^*I_Z=I_{Z_i}$ and $Lj_D^*I_Z=I_\xi$. Tensor \eqref{eq:normalization-sequence} with the perfect complex $\RHom(I_Z,I_Z)_0$ and use $Lj^*\RHom(I_Z,I_Z)_0=\RHom(Lj^*I_Z,Lj^*I_Z)_0$. This gives the traceless form of the Mayer--Vietoris triangle of \cref{rem:serre-union},
\[
 \RHom_{Y_0}(I_Z,I_Z)_0\to\RHom_{X_0}(I_{Z_0},I_{Z_0})_0\oplus\RHom_{X_1}(I_{Z_1},I_{Z_1})_0\to\RHom_D(I_\xi,I_\xi)_0,
\]
whose terms have finite-dimensional cohomology. For a finite subscheme $\xi$ of the smooth surface $D$, $\Ext^i_D(I_\xi,I_\xi)_0$ vanishes for $i\neq1$ and $\Ext^1_D(I_\xi,I_\xi)_0\simeq T_\xi\Hilb(D)$. These statements are local near $\xi$ and may be checked on a smooth projective compactification of $D$, where they are standard. Taking $T$-characters gives the formula for $V$. Tensoring \eqref{eq:normalization-sequence} with $\cO_Z$ instead gives the exact sequence $0\to\cO_Z\to\cO_{Z_0}\oplus\cO_{Z_1}\to\cO_\xi\to0$, hence the formula for $\chi$ and, after twisting by line bundles, the formula for $\beta$.

This sequence shows that $Z$ is the scheme-theoretic union of $Z_0$ and $Z_1$, so $Z\mapsto(Z_0,Z_1)$ is injective, and $Z_i$ is normal to $D$ by \cref{lem:straight}. Conversely, let $W_0,W_1$ be as in the statement and $\xi=W_0\cap D=W_1\cap D$. No component of $W_i$ lies in $D$, so $\xi$ is finite and $T$-invariant, hence supported on $T$-fixed points. Near such a point $p$, the ideal of $W_0$ in $\C[u,z_1,z_2]$ is monomial and $u$ is a nonzerodivisor modulo it. Hence this ideal is $J\,\C[u,z_1,z_2]$ with $J\subset\C[z_1,z_2]$, and $\xi=\Spec\C[z]/J$ near $p$. Likewise the ideal of $W_1$ is $J\,\C[v,z_1,z_2]$ with the same $J$. The scheme-theoretic union $Z=W_0\cup W_1$ then has ideal $(JR+(v))\cap(JR+(u))=JR$ near $p$. So $Z$ crosses $D$ straight, it is perfect, and $Z\cap X_i=W_i$. This proves the bijection. Finally,
\[
 e\bigl(-V_{Y_0}(Z)\bigr)=e\bigl(-V_{X_0}(Z_0)\bigr)\,e\bigl(-V_{X_1}(Z_1)\bigr)\,e\bigl(T_\xi\Hilb(D)\bigr).
\]
All factors are defined: $V_{X_i}(Z_i)$ has no zero weight by \cite[\S4.5]{MNOP1}, and $T$ acts on $D$ through its dense torus (\cref{lem:toric-structure}(2)), whose tangent weights at monomial ideals of $\A^2$ are nonzero. Summing over $\xi$ and over the pairs $(Z_0,Z_1)$ gives \eqref{eq:toric-gluing}.
\end{proof}

\begin{corollary}[Calabi--Yau specialization]\label{cor:toric-cy}
In \cref{thm:toric-gluing}, assume moreover that $\omega_\cW\simeq\cO_\cW\otimes\widetilde\kappa$, $\Tt$-equivariantly, for a character $\widetilde\kappa$ whose restriction $\kappa$ to $T$ is primitive, and let $T_0=\ker\kappa$. Then $Y$ is a toric Calabi--Yau threefold with Calabi--Yau torus $T_0$, $D$ is anticanonical in $X_0$ and in $X_1$, $\omega_{Y_0}\simeq\cO_{Y_0}\otimes\kappa$, and for all $n$ and $\beta$
\[
 \DT_{n,\beta}(Y):=\sum_{\substack{Z\in\Hilb(Y)^T\\ \chi(Z)=n,\ \beta_Z=\beta}}e\bigl(-V_Y(Z)\bigr)\big|_{T_0}
 \;=\sum_{\substack{Z\in\Hilb_{\perf}(Y_0)^T\\ \chi(Z)=n,\ \beta_Z=\beta}}(-1)^{\dim\Ext^1_{Y_0}(I_Z,I_Z)_0}.
\]
\end{corollary}

The character $\kappa$ is primitive whenever $Y$ has a $T$-fixed point, since it is then the weight of a volume form at that point. The left side is the DT invariant of the toric Calabi--Yau threefold $Y$ in the sense of \cite[\S4.10]{MNOP1}, where each term is shown to be $\pm1$. The right side involves only the singular threefold $Y_0$, its torus action and the deformation theory of perfect ideal sheaves on it.

\begin{proof}
For $s\in\A^1$, the fibre $Y_s$ is a Cartier divisor in $\cW$ whose normal bundle is trivialized by the $T$-invariant function $t-s$. Adjunction therefore gives $\omega_{Y_s}\simeq\omega_\cW|_{Y_s}\simeq\cO_{Y_s}\otimes\kappa$, $T$-equivariantly; for $s=0$ we use that $Y_0$ is Gorenstein. Similarly $\omega_{X_0}\simeq\omega_\cW(X_0)|_{X_0}\simeq\cO_{X_0}(-D)\otimes\kappa$, since $X_0+X_1=\operatorname{div}(t)$, and likewise for $X_1$. By \cite[\S4.10]{MNOP1}, whose argument is local on vertices and edges, no weight of $V_Y(Z)$ is trivial on $T_0$.

Let $Z\in\Hilb_{\perf}(Y_0)^T$ and $E=\Ext^1_{Y_0}(I_Z,I_Z)_0$. Since $Y_0$ is Cohen--Macaulay and $Z$ has codimension at least two, $\operatorname{Hom}(I_Z,I_Z)=H^0(\cO_{Y_0})$, so $\Ext^0(I_Z,I_Z)_0=0$. The sheaves $\mathcal{E}\mathit{xt}^q(I_Z,I_Z)$ vanish for $q>2$, because $I_Z$ has projective dimension at most two by the Auslander--Buchsbaum formula, and for $q>0$ they are supported on $Z$. Hence $\Ext^i(I_Z,I_Z)_0=0$ for $i>3$. Grothendieck duality on the Gorenstein scheme $Y_0$, applied to the self-dual perfect complex $\RHom(I_Z,I_Z)_0$ with proper support, gives $T$-equivariant isomorphisms $\Ext^i(I_Z,I_Z)_0^\vee\simeq\Ext^{3-i}(I_Z,I_Z)_0\otimes\kappa$. Therefore $\Ext^3(I_Z,I_Z)_0=0$, $\Ext^2(I_Z,I_Z)_0\simeq E^\vee\otimes(-\kappa)$, and
\[
 V_{Y_0}(Z)=[E]-[E^\vee\otimes(-\kappa)].
\]
Write $E=E_a\oplus E_b$, where $E_a$ is the sum of the weight spaces with weights in $\mathbb Z\kappa$, the characters trivial on $T_0$. By \cref{thm:toric-gluing}(1), $V_{Y_0}(Z)=V_Y(\operatorname{sp}^{-1}Z)$ has no weight in $\mathbb Z\kappa$, so $[E_a]=[E_a^\vee\otimes(-\kappa)]$. The involution $k\kappa\mapsto(-1-k)\kappa$ of $\mathbb Z\kappa$ has no fixed point, so $\dim E_a$ is even and $V_{Y_0}(Z)=[E_b]-[E_b^\vee\otimes(-\kappa)]$. On $T_0$ the linear form of $\kappa$ vanishes, so
\[
 e\bigl(-V_{Y_0}(Z)\bigr)\big|_{T_0}=\prod_w\frac{-c_1(w)}{c_1(w)}\Big|_{T_0}=(-1)^{\dim E_b}=(-1)^{\dim E},
\]
where the product runs over the weights $w$ of $E_b$, all nonzero on $T_0$. The corollary now follows from \cref{thm:toric-gluing}(1).
\end{proof}

\subsection{The resolved conifold}
\begin{example}\label{ex:conifold}
Let $B$ be the blow-up of $\PP^1\times\A^1$ at $(0,0)$, with exceptional curve $E$ and strict transform $\widetilde P$ of $\PP^1\times\{0\}$, meeting at a point $p$. Let $f\colon B\to\PP^1$ and $g\colon B\to\A^1$ be induced by the projections. Put
\[
 \cW=\operatorname{Tot}_B(L_1\oplus L_2),\qquad L_1=f^*\cO(-1)\otimes\cO_B(E),\qquad L_2=f^*\cO(-1),
\]
with $\pi$ the composite of the bundle projection and $g$. Since $\cO_B(E)$ has degree $1$ on $\widetilde P$ and $-1$ on $E$, $\pi$ is a toric two-component degeneration with
\[
 Y=\operatorname{Tot}_{\PP^1}(\cO(-1)\oplus\cO(-1)),\qquad
 X_0=\operatorname{Tot}_{\widetilde P}(\cO\oplus\cO(-1)),\qquad
 X_1=\operatorname{Tot}_E(\cO(-1)\oplus\cO),
\]
and $D\simeq\A^2$ the fibre over $p$. The only proper $T$-invariant curve of $Y$ is the zero section, and the closure of its $\Tt$-sweep is the zero section $B$, which is proper over $\A^1$. The closures of the sweeps of the two $T$-fixed points $p_0,p_\infty$ of $Y$ are sections of $g$, through a point $q\in E\setminus\{p\}$ and a point $p'_\infty\in\widetilde P\setminus\{p\}$. So (P) holds. Moreover $\omega_B\simeq f^*\cO(-2)\otimes\cO_B(E)\simeq L_1\otimes L_2$, so $\omega_\cW$ is trivial up to a character, and \cref{cor:toric-cy} applies. The components $X_0,X_1$ are log Calabi--Yau caps with boundary $D$.

The $T$-fixed points of $\Hilb(Y)$ are triples $(\lambda,\Pi_0,\Pi_\infty)$, where the partition $\lambda$ describes the thickening of the zero section, so that $\beta$ is $|\lambda|$ times the class of the zero section, and $\Pi_0,\Pi_\infty$ are $3$D partitions at $p_0,p_\infty$ with asymptotic $\lambda$ along the zero section. By \cref{lem:straight}, the $T$-fixed perfect subschemes of $Y_0$ are the triples $(\lambda,\Pi_q,\Pi_\infty)$: the same thickening $\lambda$ of $\widetilde P$ and of $E$, crossing $D$ straight at $p$ with $\xi=\Spec\C[z_1,z_2]/J_\lambda$, and $3$D partitions at $q\in X_1$ and $p'_\infty\in X_0$. Specialization keeps $\lambda$, $\Pi_0$ and $\Pi_\infty$ and moves the vertex $p_0$ to $q$. By \cref{cor:toric-cy},
\[
 \sum_{Z\in\Hilb_{\perf}(Y_0)^T}(-1)^{\dim\Ext^1_{Y_0}(I_Z,I_Z)_0}\,q^{\chi(Z)}Q^{|\lambda|}
 =\sum_{n,d}\DT_{n,d}(Y)\,q^nQ^d
 =M(-q)^2\prod_{k\geq1}\bigl(1-(-q)^kQ\bigr)^k,
\]
where the last equality is the known DT series of the resolved conifold; compare \cite{BB} for the contribution of a super-rigid rational curve. By \eqref{eq:toric-gluing}, this series is a sum over partitions $\lambda$ of the products of the transverse series of the two caps, weighted by $q^{-|\lambda|}e(T_\lambda\Hilb(\A^2))$.

As a check independent of the proofs above, we compared $V_Y(Z)$ with $V_{X_0}(Z_0)+V_{X_1}(Z_1)-[T_\xi\Hilb(D)]$, which agree by \cref{prop:tangent-invariance} and \cref{thm:toric-gluing}(2). We computed each $V$ as the sum, as a rational function, of the local terms \cite[\S4.7, (11)]{MNOP1} at the $T$-fixed points, for all $11860$ fixed points with $|\lambda|\leq3$ and at most six boxes in $\Pi_0,\Pi_\infty$ outside the legs, with $T$-weights $(t_1,t_2,t_3)$ at $p_0$ and $q$, $(t_1^{-1},t_1t_2,t_1t_3)$ at $p_\infty$ and $p'_\infty$, and $(t_1,t_1^{-1},t_1t_2,t_3)$ on the coordinates $(u,v,z_1,z_2)$ at $p$. The characters agree, and the Calabi--Yau specializations reproduce the coefficients of the series above through $q^6,q^7,q^9,q^{11}$ in degrees $0,1,2,3$.
\end{example}

\begin{remark}[Vertex interpretation]\label{rem:vertex}
The local term \cite[(11)]{MNOP1} of a vertex with weights $a,b,c$ and generating function $Q$ is $Q-\overline Q/(abc)+Q\overline Q(1-a)(1-b)(1-c)/(abc)$, where the bar inverts the variables (multiplicative notation). At a node $p$ with straight cross-section $\lambda$, the vertex of $X_0$ has weights $(a,b,c)$ and $Q=Q_\lambda(b,c)/(1-a)$, where $Q_\lambda(b,c)=\sum_{(j,k)\in\lambda}b^jc^k$. Its local term equals $\mathsf T_\lambda(b,c)/(1-a)$ as a rational function, where
\[
 \mathsf T_\lambda(b,c)=Q_\lambda+\frac{\overline Q_\lambda}{bc}-\frac{Q_\lambda\overline Q_\lambda(1-b)(1-c)}{bc}
\]
is the character of $T_\lambda\Hilb(\A^2)$. The vertex of $X_1$ at $p$ has weights $(a^{-1},b,c)$, and its local term is $\mathsf T_\lambda(b,c)/(1-a^{-1})$. The two add up to $\mathsf T_\lambda(b,c)$. So in vertex terms the two straight vertices at a node account exactly for the correction term $[T_\xi\Hilb(D)]$ in \cref{thm:toric-gluing}(2), and the identity $V_{Y_0}=V_Y$ amounts to splitting the edge of $Y$ that degenerates into a chain. In the toric case the numerical content of \cref{thm:toric-gluing} can therefore also be verified by vertex calculus. What the theorem adds is the identification of the fixed loci with the perfect subschemes of $Y_0$, the deformation-theoretic reason why no other limits occur, and the intrinsic description of the gluing through $\RHom$ on $Y_0$.
\end{remark}

\begin{remark}[Scope]\label{rem:toric-scope}
(i) \Cref{prop:etale}(2) is the curve-class counterpart of \cref{lem:boundary-torus}. A $T$-fixed subscheme of $Y_0$ that does not cross $D$ straight, such as a $T$-fixed point of $D$ or a leg in $X_0$ ending on $D$, is an isolated point of the fixed locus over $0$. Hence it is not a limit of $T$-fixed subschemes of the fibres $Y_s$, even after ramified base change. Without a torus, non-perfect subschemes do arise as limits after ramified base change. For instance, in the coordinates of \cref{lem:toric-structure}(4), the points $(s,s,0,0)\in Y_{s^2}$ form a family over the double cover $s^2=t$ whose limit is the non-perfect point $p$. Over the $t$-line, the same points form the family of pairs $\{(\pm s,\pm s,0,0)\}$, whose limit is a perfect length-two subscheme as in \cref{ex:length-two}.

(ii) Formula \eqref{eq:toric-gluing} has the shape of a degeneration formula in which the diagonal of $\Hilb(D)$ is expanded in the basis of fixed points. It involves no expanded degenerations or rubber, and its factors are the absolute equivariant contributions of subschemes of $X_i$ normal to $D$. We do not compare these factors with the relative invariants of \cite{LW}.

(iii) Hypothesis (P) is used only for the existence of limits. Without it, the proof of \cref{prop:specialization} identifies $\Hilb_{\perf}(Y_0)^T$ with the set of those $Z\in\Hilb(Y)^T$ whose orbits have limits.

(iv) For a Tyurin degeneration without torus action, the analogue of \cref{cor:toric-cy} would be the identity
\[
 \sum_{n,\beta}\chi\bigl(\Hilb^n_{\perf}(Y_0,\beta),\nu\bigr)q^nQ^\beta=\sum_{n,\beta}\DT_{n,\beta}(Y_t)\,q^nQ^\beta,
\]
of which \cref{thm:degree-zero} and \cref{cor:degeneration} are the case $\beta=0$. We do not know whether it holds for $\beta\neq0$. In the toric Calabi--Yau case of \cref{cor:toric-cy}, localization of weighted Euler characteristics, as in the proof of \cref{lem:punctual}, would give it if the Behrend function of $\Hilb_{\perf}(Y_0)$ took the value $(-1)^{\dim\Ext^1_{Y_0}(I_Z,I_Z)_0}$ at the $T$-fixed points. This would follow, by the results of \cite{BFHilb} on isolated fixed points, from a $T_0$-equivariant symmetric obstruction theory on $\Hilb_{\perf}(Y_0)$ with tangent spaces $\Ext^1_{Y_0}(I_Z,I_Z)_0$. For noncompact $Y_0$, \cref{thm:tyurin-gluing}(2) does not provide one, and we do not prove this.
\end{remark}

\section{Local comparison}\label{sec:local}

\subsection{Exact graph data}
Let $U$ be smooth affine of dimension $n$, let $B=T^*U$, and choose the Liouville form $\alpha_B=p\,\dd x$ and $\omega_B=\dd\alpha_B$. Let $f_0,f_1\in\Gamma(U,\cO_U)$ and put
\begin{equation}\label{eq:graphs}
 L_i=\operatorname{graph}(\dd f_i),\qquad W=f_1-f_0.
\end{equation}
Each graph is exact Lagrangian because $\alpha_B|_{L_i}=\dd f_i$. These assumptions describe a smooth exact chart. Singular derived Lagrangian morphisms are covered by the shifted intersection theorem, but need not admit this graph description.

\begin{theorem}[Local boundary-to-DT comparison]\label{thm:local}
For the datum \eqref{eq:graphs}, let $\mZ=L_0\timesR_B L_1$ and $M=t_0(\mZ)$. Then:
\begin{enumerate}
 \item There is an equivalence of $(-1)$-shifted symplectic derived schemes
 \begin{equation}\label{eq:derived-crit-equivalence}
  \mZ\simeq\dCrit(W).
 \end{equation}
 Its local function cdga is
 \begin{equation}\label{eq:koszul}
  A_W=\left(\cO_U[\xi_1,\ldots,\xi_n],Q_W\right),
  \quad |\xi_i|=-1,\quad
  Q_W\xi_i=\partial_iW.
 \end{equation}
 This is the classical BV model with action $W$.
 \item The canonical critical-chart orientation is $K_U|_{M^{\mathrm{red}}}$, since
 \begin{equation}\label{eq:orientation-square}
  \det\bL_{\mZ}|_{M^{\mathrm{red}}}
      \simeq K_U^{\otimes2}|_{M^{\mathrm{red}}}.
 \end{equation}
 With this orientation the DT sheaf is locally
 \begin{equation}\label{eq:local-perverse}
  \cP_M|_{\text{near }p}
   \simeq\phip_{W-W(p)}(\Q_U[n]),
  \qquad \phip_f=\phi_f[-1].
 \end{equation}
 \item Its stalk Euler characteristic is
 \begin{equation}\label{eq:stalk-index}
  \chi((\cP_M)_p)
    =(-1)^n\bigl(1-\chi(F_{W,p})\bigr)=\nu_M(p),
 \end{equation}
 where $F_{W,p}$ is the local Milnor fiber. Consequently
 \begin{equation}\label{eq:dt-coh-euler}
  \chi\bigl(\mathbb H_c^\bullet(M,\cP_M)\bigr)
        =\chi_c(M,\nu_M).
 \end{equation}
 If $M$ is proper with its induced symmetric obstruction theory, this equals $\deg[M]^{\mathrm{vir}}$. When that obstruction theory is the one of a specified stable sheaf moduli problem, it equals its DT invariant.
\end{enumerate}
\end{theorem}

\begin{proof}
Work on an etale coordinate neighborhood and write $R=\cO_U$ and $S=R[p_1,\ldots,p_n]$. The $i$th graph has coordinate algebra
\[
 R_i=S/(p_j-\partial_j f_i:1\leq j\leq n).
\]
The sequence defining $R_0$ is regular: the change of variables $p'_j=p_j-\partial_j f_0$ makes it the sequence of polynomial variables $p'_1,\ldots,p'_n$. Its Koszul resolution over $S$ is
\[
 K_0=(S[\xi_1,\ldots,\xi_n],d\xi_j=p_j-\partial_jf_0),
       \qquad |\xi_j|=-1.
\]
This is a free graded resolution and may be used to compute the derived tensor product. Tensoring with $R_1$ gives
\[
 R_0\tensorR_S R_1\simeq K_0\otimes_S R_1
       =(R[\xi_1,\ldots,\xi_n],d\xi_j=\partial_j(f_1-f_0)).
\]
The graded-commutative variables $\xi_j$ anticommute and square to zero. Intrinsically this algebra is $\Sym_R(T_U[1])$ with differential contraction by $dW$. This proves the cdga assertion, including any negative cohomology caused by failure of transversality.

Translation $\tau(x,p)=(x,p-df_0(x))$ satisfies
\[
 \tau^*\alpha_B=\alpha_B-df_0,\qquad
 \tau^*\omega_B=d\alpha_B-d^2f_0=\omega_B.
\]
It takes the graphs to the zero section and $\operatorname{graph}(dW)$. Their derived intersection, with the intersection structure of \cref{thm:ptvv}, is the defining shifted-symplectic construction of $\dCrit(W)$. In its Koszul presentation the pairing pairs $x_j$ with $\xi_j$; at a critical point its tangent complex is
\[
 [T_U\xrightarrow{\operatorname{Hess}W}T_U^*]
       \quad\text{in degrees }0,1.
\]
The identity pairing between the two terms is nondegenerate; compatibility with the differential is exactly symmetry of $\operatorname{Hess}W$. The identification of closed shifted forms is inherited from the same zero-section intersection construction, rather than inferred solely from this tangent calculation. Finally $\{W,W\}=0$ because $W$ has no antifield variables, and $\{W,\xi_j\}=\partial_jW$. This proves the BV assertion.

The cotangent complex restricted to $M$ is
\begin{equation}\label{eq:cotangent-hessian}
 [T_U|_M\xrightarrow{\operatorname{Hess}W}\Omega_U^1|_M]
      \quad\text{in degrees }-1,0.
\end{equation}
The determinant convention is $\det C^\bullet=\bigotimes_j(\det C^j)^{(-1)^j}$. Consequently
\[
 \det\bL_{\mZ}|_M=(\det T_U|_M)^{-1}\otimes\det\Omega_U^1|_M
                =K_U^{\otimes2}|_M.
\]
Restricting to $M^{\mathrm{red}}$ gives the d-critical canonical line. The chosen square root $K_U$ is the chart orientation. The critical-chart theorem of \cite{BBDJS}, with this orientation, identifies the DT sheaf near $p$ with $\phi_{W-W(p)}(\Q_U[n])[-1]$. This identification uses the established sheaf construction, in addition to the determinant identity.

To compute the stalk Euler characteristic, put $g=W-W(p)$. The nearby/vanishing-cycle distinguished triangle, evaluated at $p$, is
\[
 \Q\longrightarrow R\Gamma(F_{W,p},\Q)
       \longrightarrow (\phi_g\Q_U)_p\longrightarrow\Q[1].
\]
Euler characteristics are additive in distinguished triangles, so
\[
 \chi((\phi_g\Q_U)_p)=\chi(F_{W,p})-1.
\]
The shift $[n-1]$ multiplies Euler characteristic by $(-1)^{n-1}$. It follows that
\[
 \chi((\cP_M)_p)=(-1)^{n-1}(\chi(F_{W,p})-1)
                =(-1)^n(1-\chi(F_{W,p})).
\]
Behrend's critical-locus formula \cite{Behrend} identifies the last expression with $\nu_M(p)$. The same triangle includes the constant-function case, where the Milnor fiber is empty.

Choose a finite constructible stratification of $M$ on which every cohomology sheaf of $\cP_M$ is a local system of constant rank. For a stratum $S$ and a finite-rank local system $L$, compactly supported Euler characteristic is $\chi_c(S,L)=\rk(L)\chi_c(S)$: a finite cellular computation with local coefficients has that alternating chain dimension. Additivity over strata and the hypercohomology spectral sequence therefore give
\[
 \chi(\mathbb H_c^\bullet(M,\cP_M))
 =\sum_S\chi_c(S)\sum_j(-1)^j\dim H^j((\cP_M)_p),\quad p\in S.
\]
Substituting the stalk identity \eqref{eq:stalk-index} yields $\chi_c(M,\nu_M)$. Properness and the induced symmetric obstruction theory allow application of Behrend's virtual-degree theorem. Identification with a specified sheaf-theoretic DT invariant additionally requires identification of that obstruction theory, as stated.
\end{proof}

\begin{remark}[Global count versus an affine chart]
A positive-dimensional closed subvariety of an affine variety is not proper. The proper conclusion in \cref{thm:local} is therefore typically used after the local charts have been glued on a proper moduli scheme. For the affine graph model itself, the compactly supported weighted Euler characteristic is the natural general statement.
\end{remark}

\subsection{A global geometric consequence}
\begin{corollary}\label{cor:global-geometric}
Let $\mZ$ be a quasi-smooth $(-1)$-shifted symplectic derived scheme of finite type, and let $M=t_0(\mZ)$. Choose an orientation of its induced d-critical structure. Then its oriented perverse sheaf satisfies
\[
 \chi\bigl(\mathbb H_c^\bullet(M,\cP_M)\bigr)=\chi_c(M,\nu_M).
\]
If $M$ is proper, its induced symmetric obstruction theory has virtual degree equal to this number. In particular this applies to an oriented quasi-smooth scheme obtained as a derived Lagrangian intersection of reduced boundary data.
\end{corollary}
\begin{proof}
At every point, the shifted Darboux theorem \cite{BBJ} gives a critical chart for the derived scheme, and hence a d-critical chart for $M$. The orientation and the comparison theorem of \cite{BBDJS} glue the chart sheaves with their orientation torsors. A nontrivial orientation torsor may change the sheaf; it does not change the Euler characteristic of a stalk, since its associated local system has rank one in degree zero. The stalk calculation in \cref{thm:local} thus gives $\chi((\cP_M)_p)=\nu_M(p)$ at every point, independently of a trivialization of the orientation torsor. Finite type supplies a finite constructible stratification, so the Euler integration argument in that proof gives the asserted equality. If $M$ is proper, the canonical symmetric perfect obstruction theory of the quasi-smooth $(-1)$-shifted symplectic enhancement has virtual dimension zero; Behrend's theorem identifies its virtual degree with the same weighted Euler characteristic. A derived Lagrangian intersection satisfying the stated scheme and quasi-smoothness hypotheses has precisely such an enhancement by \cref{thm:ptvv}.
\end{proof}

\section{Quantum BV complexes and vanishing cycles}\label{sec:quantum}

\subsection{The orientation-valued complex}
Let $\PV_U^{-k}=\bigwedge^kT_U$ and define
\[
 \mathcal C_W=\left(\PV_U^\bullet\otimes K_U,Q_W\right).
\]
Contraction gives an isomorphism of graded sheaves
\begin{equation}\label{eq:contraction}
 I:\PV_U^\bullet\otimes K_U\longrightarrow\Omega_U^\bullet[n].
\end{equation}
Explicitly, on a decomposable $k$-vector and a top form $\rho$, take
\[
 I((v_1\wedge\cdots\wedge v_k)\otimes\rho)
   =(-1)^{k(k-1)/2}\iota_{v_k}\cdots\iota_{v_1}\rho.
\]
For the classical Koszul differential $Q_W=\iota_{dW}$, the contraction identity gives $I Q_W=(dW\wedge)I$: on a $k$-vector the unadjusted contraction identity has sign $(-1)^{k-1}$, canceled by the ratio of the displayed signs in degrees $k$ and $k-1$. Thus $I Q_W I^{-1}=dW\wedge$. As elsewhere, standard signs on shifted differentials can be incorporated by a degreewise rescaling. The canonical divergence operator on this orientation-valued complex is $\Delta=I^{-1}\dd I$. In volume coordinates it is the usual degree-$+1$ BV operator, with the corresponding sign convention for odd derivatives. Thus
\begin{equation}\label{eq:bv-twisted}
 I(Q_W+\h\Delta)I^{-1}=\dd W\wedge+\h\dd.
\end{equation}
The construction is independent of coordinates. The differential on the right squares to zero because
\[
 \dd^2=0,\qquad (\dd W\wedge)^2=0,\qquad
 \dd(\dd W\wedge\beta)+\dd W\wedge\dd\beta=0.
\]
Equivalently, $Q_W^2=\Delta^2=Q_W\Delta+\Delta Q_W=0$.

In a volume chart, $W$ is independent of the antifields, hence $\Delta W=\{W,W\}=0$. The symbolic expression $e^{W/\h}$ satisfies the quantum master equation $\Delta(e^{W/\h})=0$, and conjugation of $\h\Delta$ gives $Q_W+\h\Delta$.

The use of $K_U$ in \eqref{eq:contraction} matches the square root in \eqref{eq:orientation-square}. The identification is a local algebraic form of the relation between BV semidensities and DT orientation data. Global BV quantization on a derived stack requires additional descent information; the calculation here is a critical-chart construction.

\subsection{Completion and isolated singularities}
Let $p\in\Crit(W)$ be isolated. Choose analytic coordinates centered at $p$ and write
\[
 R=\C[[x_1,\ldots,x_n]],\qquad
 \widehat\Omega^k=R\otimes\bigwedge^k\C^n.
\]
Define $\widehat\Omega^k[[\h]]$ as formal power series in $\h$ with coefficients in $\widehat\Omega^k$. In particular, $\h$ is completed before it is inverted. Let
\begin{equation}\label{eq:completed-complex}
 \widehat{\mathcal C}_{W,\h}
 =\left(\widehat\Omega^\bullet[[\h]],D_\h=\dd W\wedge+\h\dd\right)[n].
\end{equation}
The isolated Jacobian algebra and Milnor number are
\begin{equation}\label{eq:milnor}
 J_{W,p}=R/(\partial_1W,\ldots,\partial_nW),
 \qquad \mu_p=\dim_\C J_{W,p}.
\end{equation}

\begin{theorem}[Quantum BV rank and local DT weight]\label{thm:quantum-rank}
For an analytic critical chart with an isolated critical point $p$, the cohomology of \eqref{eq:completed-complex} vanishes outside degree $0$. Its degree-zero cohomology is a free $\C[[\h]]$-module of rank $\mu_p$. Therefore
\begin{equation}\label{eq:local-quantum-index}
 \dim_{\C((\h))}H^0\!\left(\widehat{\mathcal C}_{W,\h}[\h^{-1}]\right)
 =\mu_p=\chi((\cP_M)_p)=\nu_M(p).
\end{equation}
The module isomorphism with $J_{W,p}[[\h]]$ depends on choices of representatives. Equation \eqref{eq:local-quantum-index} is a rank and index comparison; a comparison retaining vanishing-cycle monodromy uses formal microlocal structures.
\end{theorem}

\begin{proof}
We first prove the algebraic assertions for the unshifted complex, so its possible cohomology is in degree $n$. Write $K^k=\widehat\Omega^k$, $d_0=dW\wedge$, and $D=d_0+\h d$. All divisions by $\h$ below take place in $K^k[[\h]]$, which has no $\h$-torsion and is complete and separated for the $\h$-adic topology.

An isolated critical point means $J=R/(\partial_1W,\ldots,\partial_nW)$ has finite length. Hence its defining ideal is primary to the maximal ideal of $R$. The $n$ gradients form a system of parameters in the regular local ring $R$ of dimension $n$. A regular local ring is Cohen--Macaulay, so every such system of parameters is a regular sequence. The Koszul complex on a regular sequence is exact except at its final quotient; explicitly, this follows inductively by viewing the complex for $n$ generators as the mapping cone of multiplication by the last generator on the complex for the first $n-1$. The non-zero-divisor property gives injectivity on the preceding quotient. It follows that
\begin{equation}\label{eq:top-jacobian}
 H^k(K,d_0)=0\ (k<n),\qquad
 H^n(K,d_0)=J\,dx_1\wedge\cdots\wedge dx_n.
\end{equation}

Let $0\leq k<n$ and $a^{(0)}\in K^k[[\h]]$ satisfy $Da^{(0)}=0$. Reduction modulo $\h$ gives $d_0a^{(0)}_0=0$. Exactness provides $b_0\in K^{k-1}$ with $a^{(0)}_0=d_0b_0$. When $k=0$, exactness means $a^{(0)}_0=0$ and one takes $b_0=0$. Set
\[
 a^{(1)}=\h^{-1}(a^{(0)}-Db_0).
\]
The numerator has zero constant coefficient, so this is defined. Moreover $\h Da^{(1)}=Da^{(0)}-D^2b_0=0$; torsion-freeness gives $Da^{(1)}=0$. Repeating produces $b_j$ and closed $a^{(j+1)}$ with $a^{(j)}=Db_j+\h a^{(j+1)}$. Thus for every $N$,
\[
 a^{(0)}=D\sum_{j=0}^{N-1}\h^jb_j+\h^Na^{(N)}.
\]
The sum $b=\sum_{j\geq0}\h^jb_j$ converges coefficientwise. Since $D$ is continuous and the remainder lies in $\h^NK^k[[\h]]$, passage to the limit gives $a^{(0)}=Db$. This proves vanishing in every lower degree without an unproved spectral-sequence convergence assertion.

Choose top forms $e_1,\ldots,e_\mu$ representing a basis of $J\,dx_1\wedge\cdots\wedge dx_n$. Every top form is $D$-closed because there are no forms of degree $n+1$. For $a^{(0)}\in K^n[[\h]]$, the basis property gives unique scalars $c_{j,0}$ and some $b_0\in K^{n-1}$ with
\[
 a^{(0)}_0=\sum_j c_{j,0}e_j+d_0b_0.
\]
Subtract $\sum_jc_{j,0}e_j+Db_0$ and divide by $\h$. Apply the same procedure to the resulting top form. After iteration and passage to the limit,
\[
 a^{(0)}=\sum_j\left(\sum_{m\geq0}c_{j,m}\h^m\right)e_j
               +D\left(\sum_{m\geq0}\h^mb_m\right).
\]
The $e_j$ therefore generate over $\C[[\h]]$.

Suppose $\sum_j a_j(\h)e_j=Db$ with $b\in K^{n-1}[[\h]]$. Reducing modulo $\h$ and then taking classical top cohomology gives $a_j(0)=0$ for every $j$. Thus $d_0b_0=0$. If $n\geq2$, exactness in degree $n-1$ gives $b_0=d_0c_0$ for $c_0\in K^{n-2}$. Replacing $b$ by $b-Dc_0$ changes neither $Db$ nor the relation, and makes $b$ divisible by $\h$. If $n=1$, exactness in degree zero gives $b_0=0$ directly. Divide both sides by $\h$ and repeat. After $N$ steps all $a_j$ are divisible by $\h^N$. Separatedness of $\C[[\h]]$ forces $a_j=0$. This proves freeness of rank $\mu$. When $n=0$ the complex is just $\C[[\h]]$ in degree zero, so the assertion is immediate.

For $n\geq1$, Milnor's theorem \cite{Milnor} identifies the reduced cohomology of the isolated analytic Milnor fiber with $\Q^\mu$ in degree $n-1$, and zero in other degrees. Hence $\chi(F)=1+(-1)^{n-1}\mu$. By \cref{thm:local},
\[
 \nu_M(p)=(-1)^n\bigl(1-[1+(-1)^{n-1}\mu]\bigr)=\mu.
\]
The shift defining the normalized perverse sheaf places that reduced cohomology in degree zero. For $n=0$ the empty fiber gives the same value $1$. Finally the shift $[n]$ moves quantum cohomology from degree $n$ to degree zero. Localization at $\h$ is flat and sends a free module of rank $\mu$ to a $\C((\h))$-vector space of dimension $\mu$, proving all equalities in the statement.
\end{proof}

\begin{remark}[The quantum object is a module]
The differential $D_\h$ is $\C[[\h]]$-linear but not $R$-linear. The freeness in \cref{thm:quantum-rank} is therefore a statement about modules; it does not endow the quantum cohomology with the product of the Jacobian ring.
\end{remark}

\subsection{Formal microlocal comparison}
Sabbah--Saito establish a formal microlocal comparison of twisted de Rham complexes and vanishing cycles, with their connection data \cite{SS}. Safronov--Williams apply this comparison in the critical-chart BV setting \cite{SW}. Pridham's quantization recovers the differential and comparison \cite[Lemma 4.8 and Proposition 4.9]{Pridham}.

Pridham's quantization of the canonical exact $(-1)$-shifted structure, with self-duality and an $\h\partial_{\h}$-derivation, yields the monodromic DT sheaf on polarized derived Deligne--Mumford stacks, and in general its $\mu_2$-twisted version \cite[Theorem 4.38]{PridhamExact}. An orientation trivializes the square-root gerbe twist. This global comparison concerns canonical derived quantization; its identification with a chosen field-theoretic quantum pushforward is a further question.

The proof of \cref{thm:quantum-rank} uses the specified $\h$-adic completion at an isolated critical point. For nonproper moduli, the comparison with vanishing cycles requires the formal microlocal construction and a support prescription accounting for behavior at infinity.

\section{Quantized holomorphic boundary pairings}\label{sec:dq-boundary}

For a smooth holomorphic symplectic boundary phase space, deformation-quantization modules provide a global pairing whose geometric counterpart is the DT sheaf of the Lagrangian intersection.

\subsection{The sheaf comparison}
Let $B$ be holomorphic symplectic, and let $L_0,L_1\subset B$ be smooth holomorphic Lagrangians, each with a chosen square root of its canonical bundle. These choices induce an orientation on their derived intersection. Let $\widehat{\mathcal W}_B$ be the canonical deformation-quantization algebroid over $\C((\h))$. An algebroid is used because a single global sheaf of quantization algebras need not have been chosen.

Denote by $\mathcal M_0^{\mathrm r}$ and $\mathcal M_1^{\mathrm l}$ the canonical right and left Lagrangian modules, respectively. Write $(\cP_M\otimes_\Q\C,T_M)$ for the complex DT sheaf with its monodromy on $M=L_0\cap L_1$. For brevity, $\mathrm{RH}_{\h}^{-1}$ denotes the formal Riemann--Hilbert passage from a perverse sheaf with monodromy to the corresponding differential perverse sheaf in the $\h$ variable.

\begin{theorem}[Gunningham--Safronov, \cite{GS}]\label{thm:gs}
There is a natural differential structure on the derived boundary-module pairing and an isomorphism
\begin{equation}\label{eq:gs-pairing}
 \mathcal M_0^{\mathrm r}\tensorR_{\widehat{\mathcal W}_B}
 \mathcal M_1^{\mathrm l}
 \simeq\mathrm{RH}_{\h}^{-1}(\cP_M\otimes_\Q\C,T_M).
\end{equation}
In particular its underlying constructible $\C((\h))$-complex has the DT sheaf as its coefficient-extension model. The monodromy corresponds to its regular $\h$-connection.
\end{theorem}
The square roots of the canonical bundles of $L_0$ and $L_1$ are part of the boundary quantization data. They induce the orientation on the intersection used in \eqref{eq:gs-pairing}.

\begin{corollary}[Quantized boundary Euler characteristic]\label{cor:dq-dt}
Assume the datum is the analytification of a finite-type algebraic symplectic manifold with algebraic Lagrangians, and that $M$ is proper. Set
\[
 Z_{\mathrm{DQ}}=\RG\!\left(M,
 \mathcal M_0^{\mathrm r}\tensorR_{\widehat{\mathcal W}_B}
 \mathcal M_1^{\mathrm l}\right).
\]
Then
\begin{equation}\label{eq:dq-dt-euler}
 \sum_j(-1)^j\dim_{\C((\h))}H^j(Z_{\mathrm{DQ}})
       =\chi(M,\nu_M)=\deg[M]^{\mathrm{vir}}.
\end{equation}
The final degree uses the symmetric obstruction theory of the derived intersection. It is a sheaf-theoretic DT invariant when the intersection is identified with the specified DT moduli problem.
\end{corollary}
\begin{proof}
By \cref{thm:gs}, the local rank Euler function of the quantized pairing equals that of $\cP_M\otimes_\Q\C$, since the formal Riemann--Hilbert construction preserves the ranks of the cohomology stalks. That function is $\nu_M$ by \cref{thm:local}. Algebraicity and properness give finite-dimensional constructible cohomology, so the same stratum-by-stratum Euler calculation as in \cref{thm:local} identifies the Euler characteristic of derived global sections with $\chi(M,\nu_M)$. The symmetric obstruction theory induced from the derived Lagrangian intersection has virtual dimension zero, and Behrend's theorem supplies the equality with its virtual degree. This argument does not identify that degree with an independently specified sheaf-moduli invariant unless the derived moduli problems and obstruction theories have also been identified.
\end{proof}

\subsection{The graph chart}
In a local cotangent chart, the quantization relations are
\[
 [p_i,x_j]=\h\delta_{ij},\qquad [p_i,p_j]=[x_i,x_j]=0.
\]
After trivializing the local half-form factors, the left module for $\operatorname{graph}(\dd f_1)$ is represented by
\[
 p_i\cdot a=\h\partial_i a+(\partial_i f_1)a,
\]
and the right module for $\operatorname{graph}(\dd f_0)$ has
\[
 a\cdot p_i=(\partial_i f_0)a-\h\partial_i a.
\]
Here is the resolution calculation in detail. Work first in the $\h$-adically completed local Weyl algebra $\mathcal W_\h$ before inverting $\h$. Put $T_i=p_i-\partial_i f_1$. The relations give
\[
 [T_i,T_j]=-\h\partial_i\partial_jf_1
                  +\h\partial_j\partial_if_1=0.
\]
There is therefore a Koszul complex of free left $\mathcal W_\h$-modules, with generators $e_i$ in degree $-1$ and differential given by right multiplication by $T_i$ on the free coefficients. Right multiplication is used so that this differential is left $\mathcal W_\h$-linear. Modulo $\h$ this is the commutative Koszul resolution of the graph equations $p_i-\partial_i f_1$. Those equations form a regular sequence by translation in the $p$ variables. The same complete lifting argument as in \cref{thm:quantum-rank} proves exactness in negative degrees before inverting $\h$. Its degree-zero quotient is the left graph module displayed above.

Tensor with the right graph module for $f_0$. Each $T_i$ then acts on a coefficient $a$ by
\[
 a\cdot T_i=(\partial_i f_0)a-\h\partial_i a-(\partial_i f_1)a
             =-(\h\partial_i+\partial_i W)a.
\]
The operators $\h\partial_i+\partial_iW$ commute: their commutator is $\h(\partial_i\partial_jW-\partial_j\partial_iW)=0$. This verifies directly that the tensor differential squares to zero. In a graph chart the product of the two half-form factors is the top-form line $K_U$. Converting the exterior resolution to top-form-valued polyvectors and applying \eqref{eq:contraction} gives
\begin{equation}\label{eq:dq-local}
 (\Omega_U^\bullet((\h)),\h d+dW\wedge)[n].
\end{equation}
The uniform minus sign is removed by multiplying resolution degree $-k$ by $(-1)^k$. For a germwise isolated comparison, use the $(x)$-formal and $\h$-adic completion of \cref{thm:quantum-rank} and then invert $\h$. For the holomorphic constructible comparison, use the microlocal completion in \cite{GS,SS}. We identify these local formulas in their indicated settings; the calculation does not interchange different completions or replace the analytic microlocal comparison theorem. Thus the boundary-module pairing and the orientation-valued quantum BV complex have the same critical-chart differential.

\section{Eliminating nondegenerate auxiliary fields}\label{sec:elimination}

Let $(x,y)$ be coordinates near a critical point $(0,0)$, where $x\in\C^n$ and $y\in\C^r$. Let $W(x,y)$ be holomorphic, and assume
\begin{equation}\label{eq:massive-assumption}
 \det\left(\frac{\partial^2W}{\partial y_a\partial y_b}(0,0)\right)\ne0.
\end{equation}
The variables $y$ are nondegenerate auxiliary, or massive, variables. The implicit-function theorem gives a unique germ $y=c(x)$ solving $\partial_yW=0$. Define
\begin{equation}\label{eq:effective}
 W_{\mathrm{eff}}(x)=W(x,c(x)).
\end{equation}

\begin{theorem}[Compatibility with auxiliary-field elimination]\label{thm:elimination}
Under \eqref{eq:massive-assumption}, the following hold near the critical point.
\begin{enumerate}
 \item The derived critical loci of $W$ and $W_{\mathrm{eff}}$ are equivalent with their $(-1)$-shifted symplectic structures.
 \item The local normalized vanishing-cycle sheaves are identified after choosing the orientation of the nondegenerate quadratic factor. In particular their stalk Euler characteristics, and hence their Behrend values, agree.
 \item If the critical point is isolated, the completed quantum BV modules have the same rank and compute the same local DT weight.
 \item At the critical point, the effective Hessian is
 \begin{equation}\label{eq:schur}
  H_{\mathrm{eff}}=H_{xx}-H_{xy}H_{yy}^{-1}H_{yx}.
 \end{equation}
\end{enumerate}
\end{theorem}

\begin{proof}
The map $G(x,y)=\partial_yW(x,y)$ vanishes at $(0,0)$, and its derivative in $y$ is the invertible matrix $H_{yy}$. The holomorphic implicit-function theorem gives a unique holomorphic germ $c(x)$ with $G(x,c(x))=0$ and $c(0)=0$. Put $u=y-c(x)$. Taylor expansion with integral remainder gives
\[
 W(x,c(x)+u)-W_{\mathrm{eff}}(x)
       =\tfrac12 u^{\mathsf T}A(x,u)u,
 \quad
 A(x,u)=2\int_0^1(1-t)\,\partial_y^2W(x,c(x)+tu)\,dt.
\]
The linear term is zero because $G(x,c(x))=0$. The symmetric matrix $A$ is holomorphic and $A(0,0)=H_{yy}$.

Over $\C$ there is an invertible constant matrix $S$ with $S^{\mathsf T}H_{yy}S=1$. Replace $u$ by $Sv$ and put $B(x,v)=S^{\mathsf T}A(x,Sv)S$. Then $B(0,0)=1$. On a smaller neighborhood the convergent matrix series
\[
 C(x,v)=B(x,v)^{1/2}
        =\sum_{k\geq0}\binom{1/2}{k}(B(x,v)-1)^k
\]
defines a holomorphic symmetric matrix with $C^2=B$. Set $z=C(x,v)v$. Its derivative in $v$ at the origin is the identity, so the holomorphic inverse-function theorem makes it a coordinate change preserving $x$. Since $C^{\mathsf T}C=B$,
\begin{equation}\label{eq:splitting}
 W(x,y)=W_{\mathrm{eff}}(x)+\tfrac12\sum_{a=1}^r z_a^2.
\end{equation}
This proves the parameter-dependent splitting used here, rather than only invoking it.

The cotangent lift of this coordinate change identifies shifted cotangent bundles and their canonical forms. In the new coordinates the critical cdga is the completed local tensor product of the critical cdga for $W_{\mathrm{eff}}$ and
\[
 K_q=(\C\{z\}[\eta_1,\ldots,\eta_r],\ d\eta_a=z_a).
\]
The sequence $z_1,\ldots,z_r$ is regular; its Koszul augmentation to $\C$ is a quasi-isomorphism. Equivalently, on polynomials and then on power series, the operator $\sum_a\eta_a\partial_{z_a}$ satisfies the homotopy identity with $d=\sum_a z_a\partial_{\eta_a}$ equal to total $(z,\eta)$ degree. Dividing by positive total degree contracts every term except constants. The resulting augmentation removes the acyclic auxiliary tangent directions. The inclusion $z=\eta=0$ pulls the split shifted form back to the form for $W_{\mathrm{eff}}$; since it is an equivalence of derived germs, this also proves the claimed shifted-symplectic compatibility.

The nondegenerate quadratic form $q(z)=\sum z_a^2/2$ has Milnor number one. Its normalized vanishing-cycle stalk is therefore one-dimensional in degree zero by Milnor's theorem. The Thom--Sebastiani theorem identifies the normalized vanishing cycles of the sum in \eqref{eq:splitting} with the external product of those of $W_{\mathrm{eff}}$ and $q$. Trivializing the one-dimensional quadratic factor gives the desired identification. Changes of quadratic trivialization can act by a sign, exactly the orientation torsor described in \cite{BBDJS}. A chosen quadratic orientation fixes it. Tensor product with a degree-zero rank-one factor preserves stalk Euler characteristics, which equal the Behrend values by \cref{thm:local}. This assertion concerns the underlying perverse sheaves; retaining ordinary Milnor monodromy also retains the quadratic monodromy factor, as discussed below.

In the split coordinates the Jacobian ideal is generated by $\partial_{x_i}W_{\mathrm{eff}}$ and $z_a$. Quotienting first by the $z_a$ gives an isomorphism
\[
 \C[[x,z]]/(\partial_xW_{\mathrm{eff}},z)
      \simeq\C[[x]]/(\partial_xW_{\mathrm{eff}}).
\]
Thus an isolated critical point has the same Milnor number before and after elimination. Applying \cref{thm:quantum-rank} on both sides gives equality of quantum ranks and local DT weights. A chain-level quantum comparison, stronger than equality of ranks, is proved in \cref{thm:gaussian}.

Differentiate $\partial_yW(x,c(x))=0$ in the direction of $x_j$. At the critical point this gives
\[
 H_{yx}+H_{yy}\,Dc=0,\qquad Dc=-H_{yy}^{-1}H_{yx}.
\]
The chain rule and $\partial_yW(x,c(x))=0$ give $\partial_{x_i}W_{\mathrm{eff}}=\partial_{x_i}W(x,c(x))$. Differentiating this equality once more and substituting $Dc$ gives $H_{\mathrm{eff}}=H_{xx}+H_{xy}Dc=H_{xx}-H_{xy}H_{yy}^{-1}H_{yx}$.
\end{proof}

\begin{corollary}[Order of local elimination]\label{cor:associativity}
Suppose auxiliary variables are divided into two blocks, and the full auxiliary Hessian and the intermediate Hessian blocks required by both elimination orders are invertible. Eliminating the blocks in either order produces the same germ $W_{\mathrm{eff}}$. The local DT weight is unchanged. The orientation lines are identified by the determinant factorization. Equality of specific sheaf isomorphisms requires using the coherent stabilization maps of \cite{BBDJS}; it is not implied by equality of the effective potentials alone.
\end{corollary}
\begin{proof}
Write the two auxiliary blocks as $y,z$. Suppose first that $y$ is eliminated. The implicit-function theorem gives $y=c(x,z)$. The chain rule makes the derivative in $z$ of $W(x,c(x,z),z)$ equal to the original $\partial_zW$ on $\partial_yW=0$. Solving its critical equation therefore solves the full system $(\partial_yW,\partial_zW)=0$. The reverse order solves the same system. Invertibility of the full auxiliary Hessian gives a unique germ solving that system, so both resulting potentials are the same function $W(x,c_{\mathrm{full}}(x))$.

For the determinant assertion, write the full auxiliary Hessian as $H=\left(\begin{smallmatrix}A&B\\ C&D\end{smallmatrix}\right)$ with $A$ invertible. Multiplication by invertible triangular matrices gives
\[
 \begin{pmatrix}1&0\\-CA^{-1}&1\end{pmatrix}
 H
 \begin{pmatrix}1&-A^{-1}B\\0&1\end{pmatrix}
 =\begin{pmatrix}A&0\\0&D-CA^{-1}B\end{pmatrix}.
\]
Both triangular matrices have determinant one. Thus $\det H=\det A\det(D-CA^{-1}B)$, giving the asserted determinant-line factorization, with the block order fixed. Repeated application of \cref{thm:elimination} shows equality of Behrend values in either order. The coherent sheaf stabilization identifications are an additional established input from \cite{BBDJS}; the preceding scalar calculation alone would not prove that coherence.
\end{proof}

The hypotheses permit elimination of nonsingular intermediate modes before the critical contribution is computed. If an auxiliary Hessian becomes singular, the corresponding variables must remain in the derived critical locus.

\section{A normalized formal Gaussian BV pushforward}\label{sec:gaussian}

Equality of Milnor numbers does not exhibit a quantum pushforward. We now construct such a map for a split nondegenerate auxiliary sector. The calculation is finite-dimensional and formal; it does not assert that a regularized field-theoretic integral is represented by this map.

Let $R=\C[[x_1,\ldots,x_n]]$, let $V\in R$, and let $H$ be a constant invertible symmetric $r\times r$ matrix over $\C$. Put
\[
 q(z)=\tfrac12 z^{\mathsf T}Hz,\qquad W(x,z)=V(x)+q(z),
 \quad \Delta_H=\sum_{a,b}(H^{-1})_{ab}\partial_{z_a}\partial_{z_b}.
\]
The symbol $\Delta_H$ denotes an even differential operator on functions, distinct from the odd BV Laplacian used earlier. Work with $\h$-adic series whose coefficients are formal power series in $(x,z)$. Every such coefficient has a well-defined evaluation and derivative at $z=0$.

Fix the ordering $dz=dz_1\wedge\cdots\wedge dz_r$. Define the normalized formal Gaussian functional by
\begin{equation}\label{eq:wick}
 E_H(a)=\left.\exp(-\h\Delta_H/2)a\right|_{z=0}
   =\sum_{k\geq0}\frac{(-\h)^k}{2^k k!}
       (\Delta_H^ka)|_{z=0}.
\end{equation}
The sum is well defined: its coefficient of $\h^N$ involves only the terms $k\leq N$ and finitely many derivatives of finitely many coefficients of $a$. The normalization is $E_H(1)=1$; an analytic Gaussian determinant and a choice of integration cycle are not part of this definition.

Order all $dx_i$ before all $dz_a$. Let $C_W$ and $C_V$ be the unshifted twisted de Rham complexes with differentials $D_W=dW\wedge+\h d$ and $D_V=dV\wedge+\h d_x$. Define a map of degree $-r$ by
\begin{equation}\label{eq:gaussian-map}
 P_H(a\,dx_I\wedge dz)=E_H(a)\,dx_I,
 \qquad P_H(a\,dx_I\wedge dz_J)=0\quad (|J|<r).
\end{equation}
Here $dx_I$ and $dz_J$ are ordered wedge monomials. On unshifted forms it satisfies $P_HD_W=D_VP_H$. With the standard convention $d_{C[m]}=(-1)^m d_C$, its degree-zero shifted version on an original degree-$k$ source form is $(-1)^{rk}P_H:C_W[n+r]\to C_V[n]$. The shifted version of $J(\beta)=\beta\wedge dz$ has the same factor on the corresponding source degree, so their composite remains the identity. We use the unshifted formulas below to keep the signs visible.

\begin{theorem}[Normalized split Gaussian pushforward]\label{thm:gaussian}
The functional \eqref{eq:wick} has the following properties.
\begin{enumerate}
\item The map $P_H$ intertwines $D_W$ and $D_V$ and induces a quasi-isomorphism $C_W[n+r]\simeq C_V[n]$. A quasi-inverse is represented by $J(\beta)=\beta\wedge dz$.
\item If $H=H_1\oplus H_2$, then, with the induced ordering of the auxiliary forms,
\[
 E_H=E_{H_1}E_{H_2}=E_{H_2}E_{H_1}.
\]
Consequently successive normalized pushforwards agree with the single pushforward, with the corresponding graded signs when blocks of forms are exchanged.
\item This comparison applies without assuming that $\Crit(V)$ is isolated. When it is isolated, it identifies the free quantum modules in \cref{thm:quantum-rank}, rather than merely their ranks.
\end{enumerate}
\end{theorem}

\begin{proof}
Let $A=-\h\Delta_H/2$. Direct differentiation gives
\[
 [\Delta_H,z_a]=2\sum_b(H^{-1})_{ab}\partial_{z_b},
 \qquad [A,z_a]=-\h\sum_b(H^{-1})_{ab}\partial_{z_b}.
\]
All higher iterated commutators vanish because constant-coefficient derivatives commute. Thus
\[
 e^A z_a=\left(z_a-\h\sum_b(H^{-1})_{ab}\partial_{z_b}\right)e^A.
\]
Evaluate at $z=0$ to obtain
\begin{equation}\label{eq:gaussian-ibp}
 E_H(z_a u)=-\h\sum_b(H^{-1})_{ab}E_H(\partial_{z_b}u).
\end{equation}
Multiplication by $H$ gives the more useful identity
\[
 E_H\left((Hz)_a u+\h\partial_{z_a}u\right)=0.
\]

For a base form $\beta$ and an auxiliary form $\gamma$ the ordered total differential is
\[
 D_W(\beta\wedge\gamma)
 =D_V\beta\wedge\gamma+(-1)^{\deg\beta}\beta\wedge D_q\gamma,
 \quad D_q=dq\wedge+\h d_z,
\]
where the formula extends coefficientwise when coefficients depend on both sets of variables. Since $H$ is independent of $x$, $E_H$ commutes with $d_x$ and with multiplication by each coefficient of $dV$. It therefore intertwines the first summand with $D_VP_H$. The only auxiliary forms whose $D_q$-image can have top auxiliary degree are those of degree $r-1$. Such an image is a sum of coefficients $((Hz)_a u+\h\partial_{z_a}u)dz$, with the wedge signs supplied by its missing index. Each coefficient has zero expectation by \eqref{eq:gaussian-ibp}. Thus $P_HD_W=D_VP_H$ in every degree. Also $D_q(dz)=0$, so $J$ is a chain map, and $P_HJ=1$ follows from $E_H(1)=1$.

At $\h=0$, the auxiliary differential is $dq\wedge$. Since $Hz$ is an invertible linear change of the coordinate sequence $z$, its cochain Koszul complex has cohomology only in auxiliary degree $r$, with quotient the evaluation at $z=0$. This assertion holds over the base ring $R$ as well. More explicitly, after a constant linear change of variables the differential is $\sum_a z_a dz_a\wedge$. Set
\[
 h_0=\sum_a\partial_{z_a}\iota_{\partial_{z_a}}.
\]
On a homogeneous coefficient of $z$-degree $m$ and auxiliary form degree $k$,
\[
 (d_qh_0+h_0d_q)=m+r-k,
 \qquad d_q=\sum_a z_a dz_a\wedge.
\]
This follows by expanding the two compositions and using $\iota_a(dz_b\wedge)+dz_b\wedge\iota_a=\delta_{ab}$. The scalar is zero only for $m=0,k=r$. Dividing $h_0$ by $m+r-k$ on the other components contracts the complex onto its constant top forms. The formula is coefficientwise meaningful on formal power series. It commutes with the base coefficients, and its signed extension to the total complex anticommutes with the base differential. Therefore $P_H$ modulo $\h$, which is precisely evaluation on the auxiliary top component, is a quasi-isomorphism for any base potential $V$.

Take the mapping cone of the shifted chain map $P_H$. Every term is a complete, separated, $\h$-torsion-free module. Its reduction modulo $\h$ is acyclic by the auxiliary Koszul contraction just constructed. To see that the cone itself is acyclic, let $a$ be a closed element. Modulo $\h$ it is a boundary $d_0b_0$. Subtract the full cone differential of a lift of $b_0$ and divide by $\h$. The quotient is closed, because the modules have no $\h$-torsion. Repeat. The resulting sum $b=\sum_{j\geq0}\h^jb_j$ converges and satisfies $db=a$, by the same $\h$-adic lifting argument used to prove lower-degree vanishing in \cref{thm:quantum-rank}. Hence the cone is acyclic and $P_H$ is a quasi-isomorphism. Together with $P_HJ=1$, this proves that $J$ is an inverse in the derived category.

For a block diagonal matrix, $\Delta_H=\Delta_{H_1}+\Delta_{H_2}$ and the two operators commute. The exponential is therefore the product of the two exponentials. Evaluations at the origins of the two blocks commute as well. At each $\h$ coefficient all sums used to rearrange the expressions are finite, so the factorization is valid in the chosen topology. This proves the assertion about successive integrations. Moving one block of top forms past another incurs the usual sign $(-1)^{r_1r_2}$; keeping the fixed total ordering removes that ambiguity. No assumption that $dV$ has isolated zeros has been used. If it does, \cref{thm:quantum-rank} identifies both cohomologies as finite free modules, and the quasi-isomorphism just proved is an actual isomorphism between them.
\end{proof}

\begin{remark}[Normalization, coordinate changes, and monodromy]\label{rem:gaussian-limits}
The theorem is a statement about normalized formal complexes. A nonlinear splitting of a potential also changes a chosen top form: if it becomes $a(x,z)\,dx\wedge dz$, its pushforward is $E_H(a)\,dx$, not just $a(x,0)\,dx$. For $q=z^2/2$ and $a=1+b(x)z^2$, the answer is $1-\h b(x)$. Thus classical substitution into the potential alone does not compute the quantum pushforward of a chosen density.

There is also a monodromy factor. After inverting $\h$ and using the differential $d+\h^{-1}dq\wedge$, the compatible connection is $\nabla=\h\partial_{\h}-q/\h$. The integration-by-parts relation gives $[q\,dz]=-r\h[dz]/2$ in the rank-one quadratic cohomology. Hence $\nabla[dz]=(r/2)[dz]$, with monodromy $\exp(-2\pi i r/2)=(-1)^r$. Identifying this line with a trivial connection requires the corresponding half-power twist, and in odd dimension that twist is not a gauge transformation over $\C((\h))$. Stabilization-invariant DT monodromy uses its prescribed dimension normalization. The theorem therefore does not assert a monodromy-preserving comparison without this extra factor. Orientations, normalizations, and regularization must all be tracked in a global BV--BFV comparison.
\end{remark}

\begin{corollary}[A proved finite-dimensional part of quantum gluing]\label{cor:finite-gluing}
In an exact graph chart, define the quantum pairing by the completed Weyl-module Koszul resolution of \cref{sec:dq-boundary}. Suppose a residual presentation has potential $V(x)+q(z)$ with $q$ constant and nondegenerate. Then its normalized formal BV pushforward along the auxiliary sector is quasi-isomorphic to the quantum graph pairing for $V$. These comparisons commute with successive split Gaussian pushforwards. At an isolated residual critical point their common quantum rank is the local DT weight.
\end{corollary}
\begin{proof}
The graph-module resolution gives $C_{V+q}[n+r]$. The map $P_H$ of \cref{thm:gaussian} takes it to $C_V[n]$ by a quasi-isomorphism and its Fubini identity proves compatibility with successive split integrations. The last assertion follows from \cref{thm:quantum-rank}. The definition of the pairing and of the normalized pushforward are part of the hypotheses; no infinite-dimensional field-theoretic identification is used.
\end{proof}

\section{An interval BV--BFV realization}\label{sec:interval}

The graph datum of \cref{sec:local} admits a realization by a first-order BV--BFV model on an interval. Its spacetime dimension is independent of the complex dimensions in the anticanonical construction.

Let $I=[0,1]$ and $B=T^*U$ with $\alpha_B=p_i\dd x_i$. The target symplectic degree is zero. The one-dimensional AKSZ transgression assigns degree $-1$ to the bulk symplectic form. In superfield notation,
\[
 \mathsf x_i=x_i(t)+\dd t\,\eta_{x_i}(t),\qquad
 \mathsf p_i=p_i(t)+\dd t\,\eta_{p_i}(t),
\]
where $x_i,p_i$ have ghost number $0$ and $\eta_{x_i},\eta_{p_i}$ have ghost number $-1$. The cohomological vector field is induced by the de Rham differential on the interval:
\begin{equation}\label{eq:interval-q}
 Qx_i=Qp_i=0,\qquad
 Q\eta_{x_i}=\dot x_i,\qquad Q\eta_{p_i}=\dot p_i.
\end{equation}
The boundary fields are the two endpoint values in $B^-\times B$, with
\begin{equation}\label{eq:interval-boundary}
 \alpha^\partial=\alpha_B|_{t=1}-\alpha_B|_{t=0},\qquad
 \omega^\partial=\delta\alpha^\partial,\qquad Q^\partial=0.
\end{equation}

Choose the transgression sign convention compatible with \eqref{eq:bvbfv}; its degree-zero action is
\begin{equation}\label{eq:interval-action}
 S_I=-\int_0^1\sum_i p_i(t)\dot x_i(t)\,\dd t.
\end{equation}
The bulk transgressed odd pairing of $x_i$ with $\eta_{p_i}$ and of $p_i$ with $\eta_{x_i}$ is chosen so that
\begin{equation}\label{eq:interval-contraction}
 \iota_Q\omega_I
   =\int_0^1\sum_i\bigl(\dot p_i\,\delta x_i
                         -\dot x_i\,\delta p_i\bigr)\,\dd t.
\end{equation}
Direct variation of \eqref{eq:interval-action} gives
\begin{equation}\label{eq:interval-variation}
 \delta S_I=
 \int_0^1\sum_i\bigl(\dot p_i\,\delta x_i
                         -\dot x_i\,\delta p_i\bigr)\,\dd t
  -\bigl[\sum_i p_i\delta x_i\bigr]_0^1.
\end{equation}
Equations \eqref{eq:interval-boundary}--\eqref{eq:interval-variation} imply
$\iota_Q\omega_I=\delta S_I+\pi^*\alpha^\partial$. Projection of $Q$ to the endpoints is zero, and $Q^2=0$ is immediate from \eqref{eq:interval-q}. These are the classical BV--BFV identities. As usual for mapping spaces, the transgressed pairing is understood in the formal field-theoretic sense.

Impose $L_0$ at the initial endpoint and $L_1$ at the final endpoint. Then
\[
 \alpha^\partial|_{L_0\times L_1}
       =\delta\bigl(f_1(x(1))-f_0(x(0))\bigr).
\]
The corrected action on the restricted fields is
\begin{equation}\label{eq:interval-corrected}
 S_{I;L_0,L_1}=S_I+f_1(x(1))-f_0(x(0)),
\end{equation}
and its boundary variation cancels. The classical interior equations are $\dot x=\dot p=0$. Hence a classical solution is a constant path lying in both graphs, and its corrected action is $W=f_1-f_0$.

The reduced bulk solutions map diagonally to $B^-\times B$, since a solution is a constant path. Derived imposition of the endpoint conditions is therefore the homotopy pullback
\[
 B\times^{\mathbf R}_{B\times B}(L_0\times L_1)
       \simeq L_0\times_B^{\mathbf R}L_1.
\]
One can also check the retained tangent and obstruction directions directly. At a constant solution $b$, write $V=T_bB$ and $V_i=T_bL_i$. The linearized path equation is the two-term complex
\[
 \{v\in\Omega^0(I,V):v(0)\in V_0,\ v(1)\in V_1\}
       \xrightarrow{\partial_t}\Omega^1(I,V).
\]
Its kernel consists of constant vectors in $V_0\cap V_1$. A one-form $u(t)dt$ is in the image exactly when its integral is in $V_0+V_1$: the solution is $v(t)=a+\int_0^t u(s)ds$, and the endpoint conditions require $a\in V_0$ and $a+\int_0^1u\in V_1$. Its cokernel is consequently $V/(V_0+V_1)$. These are the kernel and cokernel of $V_0\oplus V_1\to V$, $(a,b)\mapsto a-b$, namely the tangent fiber in \cref{thm:ptvv}. Constant-path reduction and derived endpoint matching thus retain the obstruction directions that an ordinary set intersection loses. The graph-chart presentation of this reduced derived problem is \eqref{eq:koszul}. Its quantum pushforward additionally depends on polarization, residual fields, and normalization.

\section{Examples}\label{sec:examples}

\subsection{An isolated critical point of multiplicity \texorpdfstring{$m$}{m}}
Let $U=\A^1$, $f_0=0$, and $f_1=x^{m+1}/(m+1)$ for $m\geq1$. The two boundary graphs are $p=0$ and $p=x^m$. Their derived intersection has BV algebra
\begin{equation}\label{eq:one-variable-bv}
 A_W=(\C[x,\xi],Q\xi=x^m),\qquad |\xi|=-1.
\end{equation}
Its degree-zero cohomology is $\C[x]/(x^m)$, and negative cohomology vanishes. The underlying topological space is a point, but its DT weight is $m$.

The Milnor fiber consists of $m+1$ points, so
\[
 \nu_M(0)=-(1-(m+1))=m.
\]
The quantum top-form module is
\begin{equation}\label{eq:one-variable-quantum}
 \frac{\C[[x]][[\h]]\,\dd x}
 {\{(\h u'(x)+x^m u(x))\,\dd x:\ u\in\C[[x]][[\h]]\}}.
\end{equation}
It is free on $\dd x,x\dd x,\ldots,x^{m-1}\dd x$. For $k\geq0$, its reduction formula is
\begin{equation}\label{eq:quantum-recursion}
 x^{k+m}\dd x\equiv-\h k x^{k-1}\dd x.
\end{equation}
For $k=0$ the right side is zero. This makes the quantum rank $m$ explicit.

\subsection{Coalescing critical points}
Take
\begin{equation}\label{eq:birth-potential}
 W_t(x)=\frac{x^3}{3}-tx.
\end{equation}
For $t\ne0$ there are two Morse critical points $x=\pm\sqrt t$, each with DT weight $1$. At $t=0$ there is one point with Milnor number $2$. The total local weight remains $2$.

At $t=0$, the quantum module is free on $\dd x,x\dd x$. More generally its polynomial reduction identities include
\[
 (x^2-t)\dd x\equiv0,\qquad
 x^3\dd x\equiv tx\dd x-\h\dd x.
\]
The second identity does not follow by multiplying the first by $x$: the quantum quotient is a module, and multiplication by $x$ need not descend. The correction term is the elementary manifestation of the BV Laplacian.

\subsection{A massive variable and a Schur complement}
Consider
\begin{equation}\label{eq:massive-example}
 W(x,y)=\frac{x^4}{4}+\frac12(y-x^2)^2.
\end{equation}
The auxiliary equation is $y=x^2$. Hence $W_{\mathrm{eff}}=x^4/4$. The coordinate change $z=y-x^2$ exhibits the quadratic splitting exactly. The Jacobian algebra is $\C[[x]]/(x^3)$, and the local DT weight and quantum rank are both $3$. The extra ambient dimension contributes no additional minus sign because normalized vanishing cycles include the dimension shift.

\subsection{A smooth critical locus has a signed contribution}
Let $W=0$ on a smooth $n$-dimensional $U$. Then
\[
 \dCrit(0)=T^*[-1]U,
 \qquad Q_W=0.
\]
With the standard chart orientation, the normalized vanishing-cycle sheaf is $\Q_U[n]$. Consequently
\begin{equation}\label{eq:smooth-sign}
 \nu_U=(-1)^n,\qquad
 \chi_c(U,\nu_U)=(-1)^n\chi_c(U).
\end{equation}
Classical BV functions in this example are all polyvectors, whereas the DT sheaf is a shifted constant sheaf. They are different kinds of objects. The quantum differential and the orientation-valued complex, rather than bare classical function cohomology, are the structures relevant to the de Rham comparison.

\subsection{The degree-one DT invariant of a Calabi--Yau threefold}
Let $Y$ be a smooth projective Calabi--Yau threefold, and consider the moduli scheme of ideal sheaves of one point. Its classical moduli space is
\[
 M=\operatorname{Hilb}^1(Y)=Y.
\]
With the usual DT obstruction theory it is a smooth three-dimensional critical moduli scheme. Its Behrend function is therefore the constant $-1$, and
\begin{equation}\label{eq:dt-one-point}
 \DT_1(Y)=-\chi(Y).
\end{equation}
This is a sheaf-moduli DT invariant, rather than merely an abstract local critical count. With the orientation identifying the DT sheaf with $\Q_Y[3]$, its cohomological Euler characteristic gives the same formula. The numerical formula is independent of that orientation choice.

\begin{table}[ht]
\centering
\small
\begin{tabularx}{\textwidth}{@{}l>{\raggedright\arraybackslash}X>{\raggedright\arraybackslash}X@{}}
\toprule
Critical model & BV / vanishing-cycle datum & DT weight or count\\
\midrule
$x^{m+1}/(m+1)$ & Completed quantum rank $m$ & $m$ at the origin\\
$x^3/3-tx$ & Two Morse points coalesce & Total local weight $2$\\
$x^4/4+(y-x^2)^2/2$ & One nondegenerate auxiliary field & $3$ at the origin\\
$W=0$ on smooth $U$ & $\cP=\Q_U[n]$ & $(-1)^n\chi_c(U)$\\
$\operatorname{Hilb}^1(Y)$ & Smooth threefold moduli & $-\chi(Y)$\\
Quintic Tyurin union $Y_0$ & Perfect points on $Q\cup_S\mathrm{Bl}_C\PP^3$ & $\sum_n\chi(\Hilb^n_{\perf},\nu)q^n=M(-q)^{-200}$\\
\bottomrule
\end{tabularx}
\caption{Critical models and their DT contributions.}
\label{tab:examples}
\end{table}

\section{Flat boundary coefficients and the global comparison}\label{sec:flat-boundary}

The classical intersection and its DT orientation do not determine arbitrary quantized boundary modules. Even modules which are locally isomorphic to the canonical modules can differ by flat coefficient systems. We give an explicit calculation on a framed-quiver chart, and then a proper example, showing that this distinction changes cohomological states. The mechanism is the standard twisting of DQ modules by local systems.

\subsection{The coefficient-twisted boundary pairing}
Put $K=\C((\h))$. In the setting of \cref{thm:gs}, let $\mathscr E_0,\mathscr E_1$ be rank-one complex local systems on a common neighborhood of $M$ in $B$, and also denote their restrictions to the Lagrangians by the same symbols. The neighborhood hypothesis ensures that all tensor operations below can be performed on one space. Define
\[
 \mathcal N_0^{\mathrm r}=\mathcal M_0^{\mathrm r}\otimes_\C\mathscr E_0^\vee,
 \qquad
 \mathcal N_1^{\mathrm l}=\mathcal M_1^{\mathrm l}\otimes_\C\mathscr E_1.
\]
The dual on the right module is a convention identifying right coefficients with the dual of the incoming boundary coefficient. The Weyl algebroid acts on the first tensor factor. The $\h$-connection acts trivially on the local-system factor.

\begin{proposition}[Flat coefficients in the DQ comparison]\label{prop:flat-dq}
There is an identification of underlying constructible $K$-complexes
\begin{equation}\label{eq:flat-dq}
 \mathcal N_0^{\mathrm r}\tensorR_{\widehat{\mathcal W}_B}
 \mathcal N_1^{\mathrm l}
 \simeq (\cP_M\otimes_\Q\C)
       \otimes_\C(\mathscr E_0^\vee\otimes_\C\mathscr E_1)|_M
       \otimes_\C K.
\end{equation}
With the differential structures of \cref{thm:gs}, the corresponding statement is obtained by replacing the DT factor by its formal Riemann--Hilbert model. In particular an untwisted comparison requires control of the relative coefficient system, in addition to the orientation and local module isomorphism classes.
\end{proposition}
\begin{proof}
Choose an open cover trivializing both local systems. On each open set, resolve $\mathcal M_1^{\mathrm l}$ by flat left algebroid modules. Tensoring with a rank-one local system is exact, and the coefficient factor is central. Term by term in the resolution there is the evaluation and reassociation isomorphism
\[
 (\mathcal M_0^{\mathrm r}\otimes\mathscr E_0^\vee)
    \otimes_{\widehat{\mathcal W}_B}
 (F^\bullet\otimes\mathscr E_1)
 \simeq
 (\mathcal M_0^{\mathrm r}\otimes_{\widehat{\mathcal W}_B}F^\bullet)
    \otimes(\mathscr E_0^\vee\otimes\mathscr E_1).
\]
These maps commute with differentials, so they give the same identification for the derived tensor product. On an overlap with transition functions $g_{0,ij},g_{1,ij}\in\C^*$, the coefficient factor transforms by $g_{0,ij}^{-1}g_{1,ij}$. Thus the local identifications glue to exactly the relative local system displayed in \eqref{eq:flat-dq}; they do not in general glue to a trivial coefficient system. Apply \cref{thm:gs} to the remaining canonical module pairing. The local-system transitions are constant in $\h$, so the same construction preserves its differential structure. This proves both versions of the assertion. The construction is natural in morphisms of the coefficient systems.
\end{proof}

\subsection{An explicit quantum complex on a threefold}
Let
\[
 Y=\Spec\C[x,x^{-1},y,z]=\C^*\times\C^2,
 \qquad \theta=\frac{dx}{x},\qquad \alpha_\lambda=\lambda\theta,
\]
where $\lambda\in\C$. Its canonical bundle is trivialized by $\theta\wedge dy\wedge dz$. On the smooth critical chart $(Y,W=0)$ use the critical-chart orientation. Its DT sheaf is $\cP_Y=\Q_Y[3]$.

Work first with the algebraic de Rham complex extended to $K$, and define
\begin{equation}\label{eq:kummer-complex}
 C_\lambda=(\Omega^\bullet_{Y,\mathrm{alg}}\otimes_\C K,
       D_\lambda=\h(d+\alpha_\lambda\wedge))[3].
\end{equation}
The same coefficientwise formulas apply to the $\h$-adic completion before inverting $\h$, since every coefficient is a Laurent polynomial in $x$ and a polynomial in $y,z$. The acyclicity assertion below concerns the localized complex, in which $\h$ is invertible.

\begin{proposition}[Same local complex, different global cohomology]\label{prop:kummer-obstruction}
The differential $D_\lambda$ squares to zero. On any simply connected analytic coordinate neighborhood it is gauge-equivalent to $\h d$ and has the same classical limit as $D_0$. Nevertheless, for $\lambda\notin\mathbb Z$ the complex $C_\lambda$ is contractible, whereas
\begin{equation}\label{eq:kummer-cohom}
 H^j(C_0)=
 \begin{cases}
 K,&j=-3,-2,\\
 0,&\text{otherwise}.
 \end{cases}
\end{equation}
For $\lambda=1/3$, the corresponding coefficient system cannot be removed by changing only the DT orientation.
\end{proposition}
\begin{proof}
For any form $\beta$,
\[
 (d+\alpha_\lambda\wedge)^2\beta
   =d\alpha_\lambda\wedge\beta
       +\alpha_\lambda\wedge\alpha_\lambda\wedge\beta=0.
\]
The first term vanishes since $d\theta=0$, and the second since a one-form wedges with itself to zero. All cross terms cancel by the graded Leibniz rule. Locally choose a branch of $\log x$ and put $f=\lambda\log x$. Then
\[
 e^{-f}\h d(e^f\beta)=\h(d\beta+df\wedge\beta)=D_\lambda\beta.
\]
Thus the complexes are locally isomorphic. On their natural $\h$-adic lattices before localization, both differentials reduce to zero modulo $\h$, which is the classical critical differential for $W=0$. Via the contraction isomorphism \eqref{eq:contraction}, this is an orientation-valued quantum BV operator $\h\Delta_{\alpha_\lambda}$ with
\[
 \Delta_{\alpha_\lambda}=I^{-1}(d+\alpha_\lambda\wedge)I,
 \qquad \Delta_{\alpha_\lambda}^2=0.
\]
It is a flat coefficient twist of the canonical BV complex, not the canonical coefficient choice itself.

Let $v=x\partial_x$, let $\iota_v$ denote contraction, and let $L_v$ be the Lie derivative. Cartan's formula and the wedge/contraction identity give
\[
 D_\lambda\iota_v+\iota_vD_\lambda
 =\h\bigl(d\iota_v+\iota_vd+
       \alpha_\lambda\wedge\iota_v+\iota_v\alpha_\lambda\wedge\bigr)
 =\h(L_v+\lambda).
\]
Use the invariant form basis $\theta,dy,dz$. On a basis monomial $x^k y^a z^b\,\beta$, where $\beta$ is a wedge monomial in those forms, the operator $L_v+\lambda$ acts by the scalar $k+\lambda$. For $\lambda\notin\mathbb Z$ every such scalar is nonzero. Its inverse is therefore defined on every Laurent polynomial, and coefficientwise on the $\h$-adic completion. Both $D_\lambda$ and $\iota_v$ preserve this weight decomposition. Hence
\[
 s_\lambda=\h^{-1}(L_v+\lambda)^{-1}\iota_v
 \quad\text{satisfies}\quad
 D_\lambda s_\lambda+s_\lambda D_\lambda=1.
\]
This contracts the unshifted localized complex. The shifted complex has the corresponding signed homotopy and is also contractible.

For $\lambda=0$, the de Rham complexes of each polynomial affine-line factor $\C[y]$ and $\C[z]$ retract onto constants: differentiation is surjective on polynomials, and a zero derivative means a constant polynomial. In the Laurent factor, write forms in the basis $\theta$. Then
\[
 d(x^k)=k x^k\theta.
\]
Each nonzero weight is exact, while constants give the degree-zero kernel and the constant multiple of $\theta$ survives in degree one. Thus the unshifted de Rham cohomology is $K$ in degrees zero and one, and zero otherwise. Multiplying the differential by the invertible scalar $\h$ does not change this computation. The shift $[3]$ proves \eqref{eq:kummer-cohom}. The same computation identifies it with $R\Gamma(Y,\Q_Y[3])\otimes_\Q K$.

Horizontal sections of $d+\alpha_\lambda$ are locally $x^{-\lambda}$, so their monodromy around $x=0$ is $t=\exp(-2\pi i\lambda)$. Denote this rank-one local system by $\mathscr L_\lambda$. The analytic connection complex is a resolution of $\mathscr L_\lambda$, locally by the gauge transformation above. Equivalently the cohomology of the circle with these coefficients is computed by $\C\xrightarrow{t-1}\C$, which is acyclic when $t\ne1$. The affine-plane factor is contractible, so this also proves the acyclicity by a topological calculation. For $\lambda=1/3$, $t$ has order three. Changes of a d-critical orientation differ by a $\mathbb Z/2$ torsor and hence twist the DT sheaf by a sign local system. An order-three monodromy cannot be such a twist. Thus the extra coefficient system is additional data, not merely a different DT orientation.
\end{proof}

\subsection{Framed quiver and boundary-module realizations}
The standard framed three-loop quiver has triples of $n\times n$ matrices $(A,B,C)$ and a cyclic framing vector $u$, with potential $\operatorname{Tr}(A[B,C])$. Its smooth framed representation quotient supplies the critical-chart presentation of the Hilbert scheme of points on $\C^3$ \cite{BBS}. For $n=1$, cyclicity means $u\ne0$, the $\mathrm{GL}_1$ action fixes the three scalar matrices and rescales $u$, and choosing $u=1$ identifies the quotient with $\C^3$. Since scalars commute, the potential is identically zero. On the open set $A=x\ne0$ it is precisely the chart $(Y,0)$ above, with classical moduli $\operatorname{Hilb}^1(Y)=Y$. Thus the calculation occurs on a standard degree-one DT quiver chart.

There is an equally explicit boundary-module calculation. Take $B=T^*Y$ and both classical boundary Lagrangians to be the zero section. In local cotangent coordinates the canonical left module has $p_i=\h\partial_i$. Replace it by the flat module
\[
 p_x=\h(\partial_x+\lambda/x),\qquad
 p_y=\h\partial_y,\qquad p_z=\h\partial_z.
\]
These operators satisfy $[p_i,x_j]=\h\delta_{ij}$ and $[p_i,p_j]=0$. Their classical support is still the zero section, and local gauges identify the module with the canonical module. Pair it with the canonical right zero-section module, on which $a\cdot p_i=-\h\partial_i a$. Resolve the left module by the commuting equations $p_x-\h\lambda/x,p_y,p_z$. The right-module tensor differential has operators
\[
 -\h(\partial_x+\lambda/x),\quad-\h\partial_y,\quad-\h\partial_z.
\]
After the exterior/top-form conversion and the uniform sign change of \cref{sec:dq-boundary}, its completed local formula is \eqref{eq:kummer-complex}. Its global analytic sheaf is $\mathscr L_\lambda[3]\otimes_\C K$. This computes a change in boundary coefficients explicitly; it does not assert the construction of an infinite-dimensional BV--BFV quantization.

\begin{corollary}[Necessity of global coefficient data]\label{cor:no-untwisted}
The classical oriented intersection, local isomorphism classes of its flat quantum boundary modules, and square-zero quantum differentials do not suffice to force the untwisted cohomological DT state. This remains true when those local quantum modules are isomorphic to the canonical modules on every member of an analytic cover.
\end{corollary}
\begin{proof}
Use the fixed oriented intersection of the two zero sections in $T^*Y$. The canonical and the $\lambda=1/3$ boundary modules have the same local isomorphism classes and classical supports, and their pairing differentials square to zero. Their global pairing cohomologies differ by \cref{prop:kummer-obstruction}: one has the two nonzero groups in \eqref{eq:kummer-cohom}, whereas the other is zero. Therefore these listed data cannot imply an untwisted global comparison. This does not contradict \cref{prop:conditional}, whose first assumption fixes the global canonical modules rather than only their local isomorphism classes.
\end{proof}

\begin{remark}[Properness and numerical invariants]\label{rem:proper-twist}
Properness does not remove this coefficient issue. Let $E$ be an elliptic curve, $S$ a projective K3 surface, and $Y'=E\times S$, with its chosen trivialization of the canonical bundle. The degree-one ideal-sheaf moduli space is $\operatorname{Hilb}^1(Y')=Y'$. With the standard smooth critical orientation its DT sheaf is $\Q_{Y'}[3]$. Choose a nonzero holomorphic one-form on $E$ and rescale it so that the connection $d+\alpha$ has nontrivial monodromy on at least one generator of $\pi_1(E)$. This gives an algebraic flat line bundle with a nontrivial horizontal local system $\mathscr L$, and hence flat boundary modules as above on $T^*Y'$.

To check the cohomology, the cellular cochain complex of the two-torus with character $(t_1,t_2)$ is
\[
 \C\xrightarrow{a\mapsto((t_1-1)a,(t_2-1)a)}\C^2
 \xrightarrow{(b,c)\mapsto-(t_2-1)b+(t_1-1)c}\C.
\]
If $t_1\ne1$, the first map is injective, the last is surjective, and an element of the middle kernel satisfies $c=(t_2-1)b/(t_1-1)$, so lies in the image of the first map. If only $t_2\ne1$, exchange the two generators. Thus $R\Gamma(E,\mathscr L)=0$. The Kunneth formula gives $R\Gamma(Y',\mathscr L\boxtimes\C_S[3])=0$, whereas the untwisted DT cohomology is nonzero since $H^0(Y',\C)\ne0$. Here Calabi--Yau means a chosen trivial canonical bundle, as in the rest of the paper; no vanishing of $H^1(\cO_{Y'})$ is assumed.

Rank-one local-system twisting preserves stalk Euler characteristics and hence the numerical constructible Euler integral. In both examples the untwisted numerical Euler characteristic is zero, since $\chi(\C^*)=\chi(E)=0$. The obstruction concerns the cohomological state and its global coefficient data, not a claimed new numerical DT invariant.
\end{remark}

\section{Comparison with field-theoretic quantum gluing}\label{sec:global}

The oriented derived intersection carries a global DT sheaf. A field-theoretic BV--BFV quantization assigns boundary state complexes, residual semidensities, a quantum boundary operator, and quantum pushforwards. A comparison must identify these assignments with the canonical geometric quantizations considered above.

In a common convention, a perturbative BV--BFV state $Z$ satisfies the modified quantum master equation
\begin{equation}\label{eq:mqme}
 (\widehat\Omega^\partial+\h^2\Delta_{\mathrm{res}})Z=0.
\end{equation}
Factors of $\mathrm i$ change with the convention for the exponential of the action. Equation \eqref{eq:mqme} is a cohomological condition on a formal state. It does not select its normalization, a stability condition, or a proper algebraic moduli space.

\begin{conjecture}[Quantum boundary gluing and DT states]\label{conj:gluing}
Let a classical BV--BFV theory have reduced boundary data $\mL_0,\mL_1\to\mB$, with oriented, quasi-smooth, finite-type derived intersection
$\mZ=\mL_0\timesR_{\mB}\mL_1$ and $M=t_0(\mZ)$. Fix the global boundary coefficient data to be those of the prescribed canonical oriented quantizations; in particular, no additional relative flat local system is allowed. Suppose there is a compatible anomaly-free field-theoretic quantization of both boundary data and a well-defined glued state complex, equipped with a formal microlocal or support prescription agreeing with the critical-chart comparison. The normalization, stability sector, and support prescription are fixed parts of the quantization data.

Then the glued quantum state complex admits a comparison quasi-isomorphism with
\begin{equation}\label{eq:global-comparison}
 \RG(M,\cP_M)\otimes_\Q\C((\h)),
\end{equation}
or with its compactly supported version when the quantum construction uses that support prescription. The comparison is compatible with composition of boundary correspondences, changes of local polarization, and auxiliary-field elimination.
\end{conjecture}

The global coefficient requirement is essential: \cref{cor:no-untwisted} shows that it cannot be replaced by local agreement with canonical boundary modules. If additional flat coefficients are intentionally included, the expected target is the correspondingly coefficient-twisted DT sheaf, as in \cref{prop:flat-dq}. This qualification does not establish the remaining field-theoretic comparison.

The Tyurin unions of \cref{sec:tyurin} give reduced boundary data of the kind considered in the conjecture, whose derived intersection is the moduli stack of perfect complexes on an actual singular threefold (\cref{thm:tyurin-gluing}). On the open parts described in \cref{prop:hilb-dcrit}, the degree-zero numerical shadow of the expected gluing holds by \cref{thm:degree-zero}, and for toric degenerations its equivariant curve-class shadow holds by \cref{thm:toric-gluing}. These results do not address the field-theoretic part of the conjecture.

\subsection{A precise conditional reduction in the smooth boundary case}
The word ``compatible'' in \cref{conj:gluing} must be replaced, for a chosen field theory, by concrete comparison data. The following conditional statement records exactly what is sufficient in the smooth holomorphic setting. It is a consequence of \cref{thm:gs}, not a new global quantization theorem.

\begin{proposition}[Reduction to canonical boundary quantization]\label{prop:conditional}
Let $B,L_0,L_1,M$ satisfy the hypotheses of \cref{thm:gs}, in the finite-type algebraic setting of \cref{cor:dq-dt} (properness is needed only for the last assertion). Let $\mathcal K$ be a constructible sheaf complex of localized quantum states for a specified BV--BFV theory on $M$. Suppose:
\begin{enumerate}
\item its quantized boundary algebra is identified with $\widehat{\mathcal W}_B$, and its right and left boundary state modules are identified with the canonical oriented modules $\mathcal M_0^{\mathrm r},\mathcal M_1^{\mathrm l}$;
\item its gluing map supplies a quasi-isomorphism of sheaf complexes
\[
 \mathcal K\simeq\mathcal M_0^{\mathrm r}
       \tensorR_{\widehat{\mathcal W}_B}\mathcal M_1^{\mathrm l},
\]
with the same support prescription, half-form conventions, and normalizations;
\item these identifications are global, or are given locally together with homotopy-coherent descent data. For a monodromic assertion, they also preserve the differential structures in $\h$.
\end{enumerate}
Then $\mathcal K$ is identified with the formal Riemann--Hilbert model of the DT sheaf. In particular
\[
 R\Gamma_c(M,\mathcal K)\simeq
 R\Gamma_c(M,\cP_M)\otimes_\Q\C((\h))
\]
as complexes after forgetting the differential structure. For proper $M$, its Euler characteristic is the virtual degree in \cref{cor:dq-dt}.
\end{proposition}
\begin{proof}
The first two assumptions identify $\mathcal K$ with the left side of \eqref{eq:gs-pairing}. Apply \cref{thm:gs} to obtain its differential-perverse DT model. Assumption 3 ensures that the local identifications, if used, descend to this global identification; pairwise agreement of stalk ranks would not suffice. After forgetting the differential structure, that model is the coefficient extension of the complex DT sheaf. Applying the derived compact-support functor preserves the isomorphism. On a finite constructible stratification, extension of coefficients from $\Q$ to the field $\C((\h))$ is flat and commutes with the finite constructible cohomology computation. This gives the displayed formula. In the proper case compact supports equal ordinary supports, and \cref{cor:dq-dt} supplies the Euler-characteristic assertion.
\end{proof}

\begin{remark}[What is proved and what remains]
In a graph chart the explicit module resolution above verifies the local algebraic pairing, and \cref{thm:gaussian} verifies normalized removal of a split Gaussian sector. Neither supplies Assumptions 1--3 for an arbitrary off-shell field theory. The outstanding problem is to construct these identifications for one specified theory, including its regularization, residual fields, orientations, monodromy factors, and changes of polarization, and prove their coherent compatibility with gluing. Singular boundary moduli stacks require an additional extension beyond the smooth-Lagrangian theorem used in \cref{prop:conditional}.

An anomaly-free quantum master equation by itself cannot supply those data. Even for a point with zero differential, every scalar state $c(\h)$ satisfies the equation, so it selects neither a normalized state nor its interpretation as a numerical DT invariant. Likewise an equality of the ranks of two complexes gives no canonical quasi-isomorphism or monodromy identification. The general conjecture is therefore not proved by the local rank formula or by declaring the geometric quantization to be the field-theoretic state.
\end{remark}

The oriented-stack BV comparison in \cite{SW} motivates this formulation. The derived-DM quantization comparison of \cite{PridhamExact} and the smooth holomorphic boundary-module theorem \cref{thm:gs} already establish substantial parts of the geometric quantization picture. The extra assertion here is their compatibility with field-theoretic BV--BFV quantum pushforwards and their choices. Related gluing and relative sheaf functoriality are also addressed by \cite{HHR1,HHR2,KKPS}. Their existence makes it especially important to specify the additional field-theoretic identification being sought, rather than describe geometric DT descent itself as new.

\subsection{Boundary algebras and pushforwards}
A proof for a chosen field theory would identify its quantum boundary algebra and states with the canonical deformation-quantization algebroid and Lagrangian modules, and would compare its BV pushforward with their derived pairing. The comparison must respect the field theory's polarizations, residual modes, and support prescription. On the geometric side, orientation descent and monodromic comparison are supplied in the settings of \cite{PridhamExact,GS}; the local elimination theorem checks the removal of nonsingular modes. These results do not by themselves identify a given regularized field-theoretic integral with those constructions. Proposition~\ref{prop:conditional} isolates the required identification in the smooth boundary case, and Corollary~\ref{cor:finite-gluing} proves the split finite-dimensional calculation.

Once such a comparison is available for a proper stable sheaf moduli scheme with its DT obstruction theory, the Euler characteristic of the compared state complex is its DT invariant. An absolute equality between a particular normalized path integral and a DT generating series would still need a specification of observables, charge sectors, and normalization.

\subsection{Orientations and anomalies}
The determinant calculation \eqref{eq:orientation-square} is the local source of the DT orientation line. An orientation permits vanishing-cycle descent. A quantum anomaly is an obstruction to constructing the relevant quantum differential or satisfying a quantum master equation. They can be related in particular theories, but choosing a square root of the determinant line alone does not prove anomaly cancellation. Similarly, a local solution of the QME alone does not choose a global DT orientation.

\begin{table}[ht]
\centering
\small
\begin{tabularx}{\textwidth}{@{}>{\raggedright\arraybackslash}X>{\raggedright\arraybackslash}X>{\raggedright\arraybackslash}X@{}}
\toprule
BV--BFV structure & DT / derived structure & Required setting\\
\midrule
Odd bulk pairing & $(-1)$-shifted symplectic form & Calabi--Yau threefold deformation problem\\
Reduced boundary phase space & $0$-shifted symplectic $\mM_D$ & Chosen anticanonical surface orientation\\
Reduced bulk solutions & Lagrangian restriction $\mM_X\to\mM_D$ & Relative Calabi--Yau / boundary structure\\
Classical boundary matching & Derived Lagrangian intersection & Lagrangian structures retained\\
Glued spacetime $X_0\cup_DX_1$ & $\mM_{Y_0}\simeq\mM_{X_0}\timesR_{\mM_D}\mM_{X_1}$ & Transversal union; perfect complexes (\cref{thm:tyurin-gluing})\\
Glued degree-zero partition function & $M(-q)^{\chi(X_0)+\chi(X_1)-2\chi(D)}$ & Perfect zero-dimensional subschemes (\cref{thm:degree-zero})\\
Glued equivariant curve-class partition function & $\sum_\xi q^{-\ell(\xi)}e(T_\xi\Hilb D)$ $\times\,Z^\pitchfork(X_0,D;\xi)\,Z^\pitchfork(X_1,D;\xi)$ & Toric degeneration; torus-fixed perfect subschemes (\cref{thm:toric-gluing})\\
Residual action & Critical-chart potential $W$ & Smooth exact chart, or local Darboux model\\
Local orientation-valued quantum complex & $\h\dd+\dd W\wedge$ & Critical chart and specified completion\\
Quantized holomorphic boundary pairing & Derived module tensor product equals DT sheaf & Smooth Lagrangians; chosen orientations\\
Categorified count & $\mathbb H_c(M,\cP_M)$ & Orientation and finite type\\
Numerical DT invariant & $\chi_c(M,\nu_M)$ & Proper stable moduli with DT obstruction theory\\
Field-theoretic BV quantum pushforward & Canonical quantized boundary pairing & Conjectural compatibility for the chosen theory\\
\bottomrule
\end{tabularx}
\caption{Geometric data and hypotheses in the BV--BFV/DT comparison.}
\label{tab:dictionary}
\end{table}

\section{Discussion}

The gluing theorem shows that gluing the relative moduli problems along an anticanonical surface, in the sense of classical BV--BFV gluing, produces the moduli problem of the glued singular threefold. Its degree-zero consequence is a quantitative gluing identity. The Behrend-weighted counts of perfect points on $X_0\cup_DX_1$ factor into the two bulk series and reproduce the DT series of every semistable smoothing, although the perfect Hilbert schemes are not proper. The boundary sector contributes trivially because of a torus symmetry normal to $D$. For toric degenerations, Theorem C extends the identity to all curve classes, equivariantly: torus-fixed limits are perfect, the non-perfect torus-fixed subschemes are isolated in the fixed locus over the base, and the glued partition function factors through the fixed points of $\Hilb(D)$ without expanded degenerations. Without a torus, non-perfect limits occur after ramified base change (\cref{rem:toric-scope}); controlling them is what the expanded degenerations of \cite{LW} are designed for, and whether the Behrend-weighted counts of perfect subschemes agree with the DT invariants of the smoothing in positive degree remains open.

The local comparison identifies three descriptions of the same critical chart: exact Lagrangian boundary matching, the orientation-valued BV complex, and normalized DT vanishing cycles. Nondegenerate auxiliary variables can be eliminated compatibly with the derived symplectic structure and the chosen orientation. For an isolated critical point, the resulting quantum module has rank equal to its Behrend weight.

The flat-coefficient calculation identifies a concrete limitation of an untwisted global conjecture: local quantum equivalence and anomaly cancellation do not fix boundary holonomy. The framed-quiver example gives an explicit global contraction when this holonomy is nontrivial, while the untwisted DT state remains nonzero. The proper example shows that compactness does not resolve this issue. Once the coefficient data are fixed, the main field-theoretic compatibility problem is still open in this manuscript.

The normalized Gaussian map strengthens the isolated rank comparison to a quasi-isomorphism for split auxiliary sectors, including nonisolated residual critical loci. Its factorization gives a finite-dimensional quantum gluing identity; the quadratic connection factor explains why an underlying-complex comparison alone does not settle monodromy. These Gaussian statements are explicit local calculations; the global counting statements of this paper are \cref{thm:degree-zero,thm:toric-gluing}. The global geometric comparisons of \cite{PridhamExact,GS} provide the further descent and monodromic information in their stated settings. To obtain a field-theoretic DT interpretation, one must identify the boundary algebra, states, and quantum pushforwards of a specified BV--BFV theory with those geometric constructions. 

\section*{Use of generative AI}
The manuscript was prepared in \LaTeX{} and compiled with pdf-\LaTeX{}.
Generative AI tools assisted with the formulation and editing of the prose,
LaTeX typesetting, exploratory calculations, the development of mathematical
arguments, and the identification of relevant references. The author takes
responsibility for the content of the manuscript.


\begin{thebibliography}{99}

\bibitem{Artin}
M.~Artin, \emph{Algebraic approximation of structures over complete local rings}, Publ. Math. Inst. Hautes \'Etudes Sci. \textbf{36} (1969), 23--58.

\bibitem{Behrend}
K.~Behrend, \emph{Donaldson--Thomas type invariants via microlocal geometry}, Ann. of Math. (2) \textbf{170} (2009), 1307--1338.
\href{https://arxiv.org/abs/math/0507523}{arXiv:math/0507523}.

\bibitem{BB}
K.~Behrend and J.~Bryan, \emph{Super-rigid Donaldson--Thomas invariants}, Math. Res. Lett. \textbf{14} (2007), 559--571.
\href{https://arxiv.org/abs/math/0601203}{arXiv:math/0601203}.

\bibitem{BBS}
K.~Behrend, J.~Bryan, and B.~Szendr\H{o}i, \emph{Motivic degree zero Donaldson--Thomas invariants}, Invent. Math. \textbf{192} (2013), 111--160.
\href{https://arxiv.org/abs/0909.5088}{arXiv:0909.5088}.

\bibitem{BFHilb}
K.~Behrend and B.~Fantechi, \emph{Symmetric obstruction theories and Hilbert schemes of points on threefolds}, Algebra Number Theory \textbf{2} (2008), 313--345.
\href{https://arxiv.org/abs/math/0512556}{arXiv:math/0512556}.

\bibitem{BF}
K.~Behrend and B.~Fantechi, \emph{Gerstenhaber and Batalin--Vilkovisky structures on Lagrangian intersections}, in \emph{Algebra, Arithmetic, and Geometry: In Honor of Yu.~I.~Manin}, Vol.~I, Progress in Mathematics \textbf{269}, Birkh\"auser, 2009, 1--47.
\href{https://doi.org/10.1007/978-0-8176-4745-2_1}{doi:10.1007/978-0-8176-4745-2\_1}.

\bibitem{BBBBJ}
O.~Ben-Bassat, C.~Brav, V.~Bussi, and D.~Joyce, \emph{A `Darboux theorem' for shifted symplectic structures on derived Artin stacks, with applications}, Geom. Topol. \textbf{19} (2015), 1287--1359.
\href{https://arxiv.org/abs/1312.0090}{arXiv:1312.0090}.

\bibitem{BBDJS}
C.~Brav, V.~Bussi, D.~Dupont, D.~Joyce, and B.~Szendr\H{o}i, \emph{Symmetries and stabilization for sheaves of vanishing cycles}, with an appendix by J.~Sch\"urmann, J. Singul. \textbf{11} (2015), 85--151.
\href{https://arxiv.org/abs/1211.3259}{arXiv:1211.3259}.

\bibitem{BBJ}
C.~Brav, V.~Bussi, and D.~Joyce, \emph{A Darboux theorem for derived schemes with shifted symplectic structure}, J. Amer. Math. Soc. \textbf{32} (2019), 399--443.
\href{https://arxiv.org/abs/1305.6302}{arXiv:1305.6302}.

\bibitem{BD}
C.~Brav and T.~Dyckerhoff, \emph{Relative Calabi--Yau structures II: shifted Lagrangians in the moduli of objects}, Selecta Math. (N.S.) \textbf{27} (2021), Paper No.~63.
\href{https://arxiv.org/abs/1812.11913}{arXiv:1812.11913}.

\bibitem{Calaque}
D.~Calaque, \emph{Lagrangian structures on mapping stacks and semi-classical TFTs}, in \emph{Stacks and Categories in Geometry, Topology, and Algebra}, Contemporary Mathematics \textbf{643}, American Mathematical Society, 2015, 1--23.
\href{https://arxiv.org/abs/1306.3235}{arXiv:1306.3235}.

\bibitem{CMPush}
A.~S.~Cattaneo and P.~Mnev, \emph{BV pushforward as a quasi-isomorphism}, preprint.
\href{https://arxiv.org/abs/2605.30558}{arXiv:2605.30558}.

\bibitem{CMRclassical}
A.~S.~Cattaneo, P.~Mnev, and N.~Reshetikhin, \emph{Classical BV theories on manifolds with boundary}, Comm. Math. Phys. \textbf{332} (2014), 535--603.
\href{https://arxiv.org/abs/1201.0290}{arXiv:1201.0290}.

\bibitem{CMRquantum}
A.~S.~Cattaneo, P.~Mnev, and N.~Reshetikhin, \emph{Perturbative quantum gauge theories on manifolds with boundary}, Comm. Math. Phys. \textbf{357} (2018), 631--730.
\href{https://arxiv.org/abs/1507.01221}{arXiv:1507.01221}.

\bibitem{CMintro}
A.~S.~Cattaneo and N.~Moshayedi, \emph{Introduction to the BV--BFV formalism}, Rev. Math. Phys. \textbf{32} (2020), 2030006.
\href{https://arxiv.org/abs/1905.08047}{arXiv:1905.08047}.

\bibitem{Cheah}
J.~Cheah, \emph{On the cohomology of Hilbert schemes of points}, J. Algebraic Geom. \textbf{5} (1996), 479--511.

\bibitem{Chough}
C.-Y.~Chough, \emph{Spectral excision and descent for almost perfect complexes}, preprint.
\href{https://arxiv.org/abs/2210.13679v2}{arXiv:2210.13679}, version 2, 27 December 2023.

\bibitem{CGP}
B.~Conrad, O.~Gabber, and G.~Prasad, \emph{Pseudo-reductive Groups}, 2nd ed., New Mathematical Monographs \textbf{26}, Cambridge University Press, 2015.

\bibitem{CLS}
D.~A.~Cox, J.~B.~Little, and H.~K.~Schenck, \emph{Toric Varieties}, Graduate Studies in Mathematics \textbf{124}, American Mathematical Society, 2011.

\bibitem{GS}
S.~Gunningham and P.~Safronov, \emph{Deformation quantization and perverse sheaves}, Duke Math. J. \textbf{175} (2026), 1067--1161.
\href{https://arxiv.org/abs/2312.07595}{arXiv:2312.07595}, version 3, 13 June 2026.

\bibitem{HHR1}
B.~Hennion, J.~Holstein, and M.~Robalo, \emph{Gluing invariants of Donaldson--Thomas type---Part I: the Darboux stack}, preprint.
\href{https://arxiv.org/abs/2407.08471}{arXiv:2407.08471}.

\bibitem{HHR2}
B.~Hennion, J.~Holstein, and M.~Robalo, \emph{Gluing invariants of Donaldson--Thomas type---Part II: Matrix factorizations}, preprint.
\href{https://arxiv.org/abs/2503.15198}{arXiv:2503.15198}.

\bibitem{Joyce}
D.~Joyce, \emph{A classical model for derived critical loci}, J. Differential Geom. \textbf{101} (2015), 289--367.
\href{https://arxiv.org/abs/1304.4508}{arXiv:1304.4508}.

\bibitem{JU}
D.~Joyce and M.~Upmeier, \emph{Orientation data for moduli spaces of coherent sheaves over Calabi--Yau 3-folds}, Adv. Math. \textbf{381} (2021), 107627.
\href{https://arxiv.org/abs/2001.00113}{arXiv:2001.00113}.

\bibitem{KKPS}
A.~A.~Khan, T.~Kinjo, H.~Park, and P.~Safronov, \emph{Perverse pullbacks}, preprint.
\href{https://arxiv.org/abs/2510.16563}{arXiv:2510.16563}.

\bibitem{KrS}
J.~Kryczka and A.~Sheshmani, \emph{Degeneration of derived Quot schemes, Lagrangian foliations, and categorical Donaldson--Thomas invariants}, preprint.
\href{https://arxiv.org/abs/2510.20325v3}{arXiv:2510.20325}, version 3, 29 October 2026; version 1 (2025) was titled \emph{Tyurin degenerations, derived Lagrangians and categorification of DT invariants}.

\bibitem{Lee}
N.-H.~Lee, \emph{Calabi--Yau construction by smoothing normal crossing varieties}, preprint.
\href{https://arxiv.org/abs/math/0604596}{arXiv:math/0604596}.

\bibitem{LP}
M.~Levine and R.~Pandharipande, \emph{Algebraic cobordism revisited}, Invent. Math. \textbf{176} (2009), 63--130.
\href{https://arxiv.org/abs/math/0605196}{arXiv:math/0605196}.

\bibitem{Li06}
J.~Li, \emph{Zero dimensional Donaldson--Thomas invariants of threefolds}, Geom. Topol. \textbf{10} (2006), 2117--2171.
\href{https://arxiv.org/abs/math/0604490}{arXiv:math/0604490}.

\bibitem{LW}
J.~Li and B.~Wu, \emph{Good degeneration of Quot-schemes and coherent systems}, Comm. Anal. Geom. \textbf{23} (2015), 841--921.
\href{https://arxiv.org/abs/1110.0390}{arXiv:1110.0390}.

\bibitem{SAG}
J.~Lurie, \emph{Spectral algebraic geometry}, book manuscript, version of February 2018.
\url{https://www.math.ias.edu/~lurie/papers/SAG-rootfile.pdf}.

\bibitem{MNOP1}
D.~Maulik, N.~Nekrasov, A.~Okounkov, and R.~Pandharipande, \emph{Gromov--Witten theory and Donaldson--Thomas theory, I}, Compos. Math. \textbf{142} (2006), 1263--1285.
\href{https://arxiv.org/abs/math/0312059}{arXiv:math/0312059}.

\bibitem{MNOP2}
D.~Maulik, N.~Nekrasov, A.~Okounkov, and R.~Pandharipande, \emph{Gromov--Witten theory and Donaldson--Thomas theory, II}, Compos. Math. \textbf{142} (2006), 1286--1304.
\href{https://arxiv.org/abs/math/0406092}{arXiv:math/0406092}.

\bibitem{Milnor}
J.~Milnor, \emph{Singular Points of Complex Hypersurfaces}, Annals of Mathematics Studies \textbf{61}, Princeton University Press, 1968.

\bibitem{Moshayedi}
N.~Moshayedi, \emph{4-Manifold topology, Donaldson--Witten theory, Floer homology and higher gauge theory methods in the BV--BFV formalism}, Rev. Math. Phys. \textbf{34} (2022), 2250029.
\href{https://arxiv.org/abs/2107.00304}{arXiv:2107.00304}.

\bibitem{PTVV}
T.~Pantev, B.~To\"en, M.~Vaqui\'e, and G.~Vezzosi, \emph{Shifted symplectic structures}, Publ. Math. Inst. Hautes \'Etudes Sci. \textbf{117} (2013), 271--328.
\href{https://arxiv.org/abs/1111.3209}{arXiv:1111.3209}.

\bibitem{Pridham}
J.~P.~Pridham, \emph{Deformation quantisation for $(-1)$-shifted symplectic structures and vanishing cycles}, Algebr. Geom. \textbf{6} (2019), 747--779.
\href{https://arxiv.org/abs/1508.07936}{arXiv:1508.07936}.

\bibitem{PridhamExact}
J.~P.~Pridham, \emph{Deformation quantisation of exact shifted symplectic structures, with an application to vanishing cycles}, preprint.
\href{https://arxiv.org/abs/2511.07602}{arXiv:2511.07602}, version 2, 16 January 2026.

\bibitem{SS}
C.~Sabbah and M.~Saito, \emph{Kontsevich's conjecture on an algebraic formula for vanishing cycles of local systems}, Algebr. Geom. \textbf{1} (2014), 107--130.
\href{https://arxiv.org/abs/1212.0436}{arXiv:1212.0436}.

\bibitem{SW}
P.~Safronov and B.~R.~Williams, \emph{Batalin--Vilkovisky quantization and supersymmetric twists}, Comm. Math. Phys. \textbf{402} (2023), 35--77.
\href{https://arxiv.org/abs/2107.07218}{arXiv:2107.07218}.

\enlargethispage{3\baselineskip}

\bibitem{Thomas}
R.~P.~Thomas, \emph{A holomorphic Casson invariant for Calabi--Yau 3-folds, and bundles on K3 fibrations}, J. Differential Geom. \textbf{54} (2000), 367--438.
\href{https://arxiv.org/abs/math/9806111}{arXiv:math/9806111}.

\bibitem{TV}
B.~To\"en and M.~Vaqui\'e, \emph{Moduli of objects in dg-categories}, Ann. Sci. \'Ec. Norm. Sup\'er. (4) \textbf{40} (2007), 387--444.
\href{https://arxiv.org/abs/math/0503269}{arXiv:math/0503269}.

\bibitem{Tyurin}
A.~N.~Tyurin, \emph{Fano versus Calabi--Yau}, in \emph{The Fano Conference}, Univ. Torino, 2004, 701--734.
\href{https://arxiv.org/abs/math/0302101}{arXiv:math/0302101}.

\end{thebibliography}
\end{document}